\documentclass[submission,Phys]{SciPost}
\usepackage{booktabs}
\usepackage{microtype}
\usepackage{needspace}
\usepackage[T1]{fontenc}
\usepackage{lmodern}
\usepackage{amsmath,amssymb,mathtools}
\usepackage{mathrsfs}
\usepackage{graphicx}
\usepackage{tikz}
\usetikzlibrary{arrows.meta,positioning,fit}
\hypersetup{colorlinks=true,linkcolor=scipostdeepblue,citecolor=scipostdeepblue,urlcolor=scipostdeepblue}
\numberwithin{equation}{section}
\allowdisplaybreaks[1]
\newcommand{\K}{\mathcal K}
\newcommand{\D}{\hat{\mathcal D}}

\newcommand{\dd}{\mathrm d}
\newcommand{\ii}{\mathrm i}
\newcommand{\bra}[1]{\langle #1|}
\newcommand{\ket}[1]{|#1\rangle}

\newcommand{\F}{\mathcal F}
\usepackage{xcolor}
\begin{document}
\begin{center}
{\Large\bfseries\color{scipostdeepblue}
Emptiness formation in the XXZ spin chain: \\ a hydrodynamic solution}
\end{center}

\begin{center}
Charles Jordan\textsuperscript{1,*},
Alexander G. Abanov\textsuperscript{1}
\end{center}

\begin{center}
{\bf 1} Department of Physics and Astronomy, Stony Brook University,
Stony Brook, NY 11794, USA
\\
\textsuperscript{*}\href{mailto:charles.jordan@stonybrook.edu}
{charles.jordan@stonybrook.edu}
\end{center}

\section*{\color{scipostdeepblue}Abstract}

The emptiness formation probability (EFP) is the ground-state probability
of finding all spins up in a prescribed interval. For a long interval
in the gapless XXZ chain at zero magnetic field, we construct the full
hydrodynamic instanton describing this rare fluctuation. We determine
the down-spin density and imaginary-time current throughout spacetime
and derive new explicit boundaries of the frozen regions fully polarized
up or down in interacting XXZ. This extends a hydrodynamic method for
Galilean-invariant fluids~\cite{khanikati-abanov-hydro} to the
non-Galilean XXZ chain. The instanton action reproduces the known leading
EFP rate~\cite{kitanine2002,korepin2003}.

\setcounter{tocdepth}{1}
{\small\setlength{\cftbeforesecskip}{1pt}\tableofcontents}
\clearpage

\section{Introduction}\label{sec:introduction}
Macroscopic quantum fluctuations allow a large region of a system to
look very different from its average, even in the ground state.
A measurement on a spin chain with zero magnetization can find every
spin pointing up in a prescribed long interval. The emptiness formation
probability (EFP) measures how unlikely this event is. Beyond its
probability, we seek the collective rearrangement of the surrounding
spins that accompanies the polarized interval.

We study this fluctuation in the gapless spin-$1/2$ XXZ chain at zero
magnetic field. The EFP was introduced for the one-dimensional Bose
gas in Ref.~\cite{its1990}; see also the monograph~\cite{korepin1993book}.
In the spin chain, counting down spins as particles and up spins as
empty sites makes a fully up-polarized interval an empty
one~\cite{AbanovKorepin2002}. The zero-magnetization background then
corresponds to half filling. We use spin and particle terminology
interchangeably below.

The leading EFP rate is already known: the negative logarithm of the
probability grows quadratically with interval length, with a
coefficient obtained by two groups working independently of each
other~\cite{kitanine2002,korepin2003}. A saddle-point derivation from
microscopic multiple integrals is given in Ref.~\cite{kitanine2002}.
Reference~\cite{korepin2003} reports extensive numerical checks and
conjectures the exponent of the power-law prefactor. For the
free-fermion XX chain, corresponding to zero XXZ anisotropy
$\Delta=0$, earlier work established a Toeplitz determinant
representation and explicit EFP
asymptotics~\cite{Shiroishi2001EFP,kitanine2002free}.
Related methods also treat the anisotropic XY chain, which need not
conserve particle number~\cite{AbanovFranchini2003,FranchiniAbanov2005}.

The hydrodynamic instanton method describes the fluctuation as a
saddle point of a fluid action in imaginary
time~\cite{abanov2005,yeh2022polytropic,abanovgangardt2025}.
It gives access to the density and current around the empty interval,
as well as the action governing its probability. Solving the nonlinear
fluid equations with the emptiness constraint is nontrivial.
For the Lieb--Liniger gas, the auxiliary-kernel method of
Ref.~\cite{khanikati-abanov-hydro} uses microscopic scattering data to
solve this problem, giving the vacuum boundary and the rate conjectured
in Ref.~\cite{khanikati2026efp}. The same leading rate is also
obtained from a microscopic Fredholm-determinant
analysis~\cite{huangzhu2026quantumcost}.

Here we extend this method to XXZ. The main challenge is the absence
of Galilean invariance: the energy of a flowing state cannot be inferred
from the zero-current equation of state alone. Hydrodynamic instantons for
free lattice fermions can already be constructed for arbitrary
dispersion~\cite[Sec.~8]{abanov2005}. For interacting XXZ, we obtain
the energy and current of locally uniform states from the Bethe ansatz,
as in Bethe hydrodynamics~\cite{bertini2016,castroalvaredo2016}, and use
this input to solve the instanton equations.

Within the hydrodynamic approximation, we construct the full instanton:
the conditioned density and associated imaginary-time current throughout
space and imaginary time. The density profiles we obtain are illustrated
in Fig.~\ref{fig:spacetime_densities}. Although emptiness is imposed at
one time, the empty region extends over a finite range of imaginary
time. Regions fully polarized in the opposite direction form near the
interval endpoints; in the particle picture these are fully occupied,
or saturated. Both kinds of polarized region are called frozen because
their densities are pinned. We determine their interfaces with the
surrounding fluid explicitly.

These frozen regions are also called arctic regions; see
Ref.~\cite{stephan2014efp} for discussion and numerical illustrations
in a free dimer model. Free-fermion arctic geometries admit
inhomogeneous field-theory descriptions~\cite{allegra2016arctic}, and
the density and both frozen boundaries of the free lattice-fermion EFP
are known explicitly~\cite{pallister2025}. Interacting XXZ arctic
curves are also known for imaginary-time evolution from a domain-wall
state~\cite{stephan2017domainwall,stephan2022domainwall}, whose boundary
conditions differ from the ground-state EFP constraint. Our new explicit
boundaries extend the EFP geometry to interacting XXZ and determine its
dependence on anisotropy.

Evaluating the action of this instanton reproduces the known leading
EFP rate, providing a check on the construction. Subleading terms in
the probability exponent lie beyond the present hydrodynamic
approximation.

Sections~\ref{sec:problem} and~\ref{sec:main-results} define the model
and observables and summarize the results.
Sections~\ref{sec:hodograph} and~\ref{sec:one-Q} develop the
hydrodynamic formulation and its Bethe-ansatz input.
Sections~\ref{sec:boundary-data} and~\ref{sec:xxz-response} formulate
the EFP boundary problem and determine its boundary response from XXZ scattering.
Sections~\ref{sec:frozen}--\ref{sec:bulk-reconstruct} derive the frozen
interfaces, instanton action, and density and current profiles.
Section~\ref{sec:discussion} discusses the results and further directions.
The appendices give technical derivations and numerical checks, and
formulate the extension to nonzero background magnetization.

\section{Emptiness formation and its hydrodynamic limit}\label{sec:problem}

\subsection{Microscopic model and spin occupations}

We consider an infinite spin-$1/2$ chain. At each site $n$,
$S_n^\alpha=\sigma_n^\alpha/2$, where $\sigma_n^\alpha$ are Pauli
matrices and $\alpha=x,y,z$. The XXZ Hamiltonian is
\begin{equation}\label{eq:problem-hamiltonian}
 \begin{gathered}
 \widehat{\mathcal H}
 =J\sum_n\left[S_n^xS_{n+1}^x+S_n^yS_{n+1}^y
 +\Delta\left(S_n^zS_{n+1}^z-\frac14\right)\right]
 -h_z\sum_n S_n^z,\\
 J>0,\qquad \Delta=\cos\gamma,\qquad 0<\gamma<\pi.
 \end{gathered}
\end{equation}
Here $J$ sets the exchange energy scale, $\Delta$ is the spin
anisotropy, and $h_z$ is a longitudinal magnetic field. We set the
lattice spacing and $\hbar$ to one. The constant term makes the
exchange energy of either fully polarized state zero.
We work at $h_z=0$ in the gapless regime $0<\gamma<\pi$, or
$-1<\Delta<1$, where the ground state has zero longitudinal
magnetization. The finite-field problem is formulated
in Appendix~\ref{app:finite-density}.

We count down spins as particles and up spins as holes, a labeling of
the local spin states that does not require a fermionic representation.
The occupation operator and its ground-state mean are
\begin{equation}
 \widehat\rho_n=\frac12-S_n^z,\qquad
 \rho_0=\langle\Psi_0|\widehat\rho_n|\Psi_0\rangle,
\end{equation}
where $|\Psi_0\rangle$ is the translation-invariant ground state.
The eigenvalues of $\widehat\rho_n$ are zero and one, so the
coarse-grained particle density satisfies $0\leq\rho\leq1$.
The values $\rho=0$ and $\rho=1$ correspond to full polarization
up and down, respectively.
Zero ground-state magnetization corresponds to half filling, $\rho_0=1/2$.

The Jordan--Wigner transformation realizes these occupations as spinless
lattice fermions. The transverse exchange gives nearest-neighbor hopping,
and the longitudinal exchange gives a nearest-neighbor density interaction
of strength $J\Delta$. The fermions are free at $\Delta=0$.

\subsection{Emptiness probability and conditioned profiles}

Let $I_R$ be a segment of $2R$ consecutive sites centered at the
origin, with $2R$ an integer. Its particle number and the projector
onto its empty configuration are
\begin{equation}\label{eq:problem-projector}
 \widehat N_R=\sum_{n\in I_R}\widehat\rho_n,\qquad
 \widehat\Pi_R=\prod_{n\in I_R}(1-\widehat\rho_n)
 =\prod_{n\in I_R}\left(\frac12+S_n^z\right)
 =\lim_{\alpha\to+\infty}e^{-\alpha\widehat N_R}.
\end{equation}
The projector selects configurations in which all spins in $I_R$
point up. The emptiness formation probability is
\begin{equation}\label{eq:problem-efp}
 P_{\rm EFP}(2R)=\langle\Psi_0|\widehat\Pi_R|\Psi_0\rangle.
\end{equation}
Spin reversal makes the all-up and all-down probabilities equal at
zero magnetic field.

\begin{figure}[t]
    \centering
    \includegraphics[width=\linewidth]{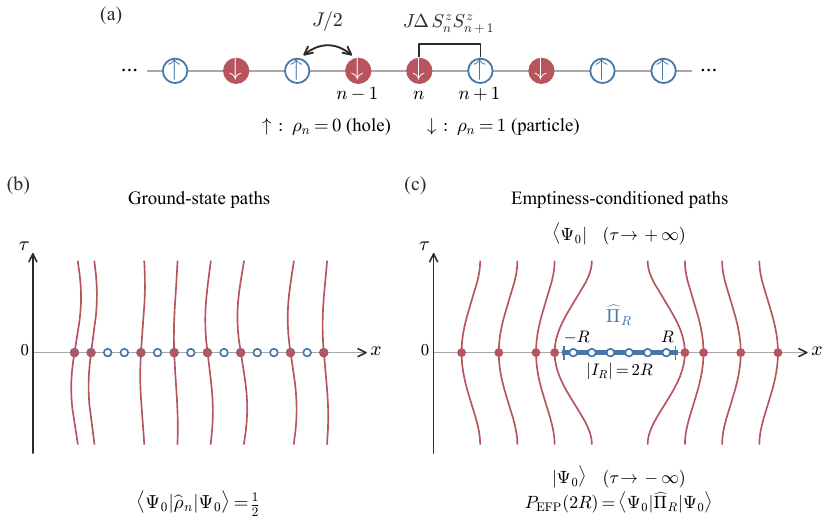}
    \caption{Microscopic XXZ chain and the imaginary-time emptiness constraint.
    (a) Up spins (blue open circles) are holes and down spins (red filled
    circles) are particles, with $\widehat\rho_n=\tfrac12-S_n^z$. The arrow indicates the nearest-neighbor exchange, which moves a particle into an adjacent hole with amplitude $J/2$, while the bracket indicates the longitudinal interaction, with strength $J\Delta$.
    (b) One possible occupation configuration in spacetime that contributes to the ground-state path integral, with schematic imaginary-time worldlines of particles given in red.
    Ground-state expectation values are weighted averages over such histories.
    (c) The projector $\widehat\Pi_R$ selects histories in which no particle worldline crosses $I_R$ at $\tau=0$. Their fraction of the total ground-state weight gives $P_{\rm EFP}(2R)$. The ground state supplies the asymptotic spacetime behavior.}
    \label{fig:efp_schematic}
\end{figure}

To describe the density around this rare event, insert the projector
at imaginary time $\tau=0$ and define
\begin{equation}\label{eq:problem-conditioned-density}
 \begin{aligned}
 \widehat\rho_n(\tau)&=e^{\tau\widehat{\mathcal H}}
 \widehat\rho_n e^{-\tau\widehat{\mathcal H}},\\
 \rho_{\rm EFP}(n,\tau)&=
 \frac{\langle\Psi_0|\mathcal T_\tau
 [\widehat\rho_n(\tau)\widehat\Pi_R]|\Psi_0\rangle}
 {P_{\rm EFP}(2R)}.
 \end{aligned}
\end{equation}
Here $\mathcal T_\tau$ orders operators in imaginary time. At
$\tau=0$, the density is conditioned on observing $I_R$ to be empty:
$\rho_{\rm EFP}(n,0)=0$ for $n\in I_R$. Outside the interval, it
describes the accompanying redistribution of particles. Since the
occupation operator commutes with $\widehat\Pi_R$ and
$\widehat\Pi_R^2=\widehat\Pi_R$, the same density at $\tau=0$
is obtained in the normalized projected state
$\widehat\Pi_R|\Psi_0\rangle/\sqrt{P_{\rm EFP}(2R)}$.
At nonzero $\tau$, Eq.~\eqref{eq:problem-conditioned-density} is an
imaginary-time correlation with the emptiness constraint imposed only
at the observation slice. Figure~\ref{fig:efp_schematic} illustrates
this setup.
The corresponding longitudinal magnetization is
$1/2-\rho_{\rm EFP}(n,\tau)$.

The real-time particle current directed from site $n$ to $n+1$ is
\[
 \widehat j_{{\rm R},n+1/2}
 =J\bigl(S_n^yS_{n+1}^x-S_n^xS_{n+1}^y\bigr).
\]
Its sign is fixed by the lattice continuity equation,
\[
 \partial_t\widehat\rho_n+
 \widehat j_{{\rm R},n+1/2}-\widehat j_{{\rm R},n-1/2}=0.
\]
We define the conditioned Euclidean current by replacing
$\widehat\rho_n(\tau)$ in \eqref{eq:problem-conditioned-density} with
$-\ii\widehat j_{{\rm R},n+1/2}(\tau)$.
The factor $-\ii$ follows from $t=-\ii\tau$ and gives
the continuity equation \eqref{eq:continuity} after coarse graining.
Since $S_n^z=1/2-\widehat\rho_n$, the corresponding longitudinal
spin current is the negative of the particle current.
At the constraint slice we distinguish the limits $\tau\to0^+$
and $\tau\to0^-$, with the current inserted just after or just
before the projector, respectively. These limits can differ on the
bonds crossing the ends of $I_R$, where the current need not commute
with $\widehat\Pi_R$.

\subsection{Macroscopic limit and observables}

We take $R\to\infty$ at fixed $J$ and fixed $0<\gamma<\pi$.
For an interval of length $2R$, define the leading EFP rate by
\begin{equation}\label{eq:problem-rate}
 -\log P_{\rm EFP}(2R)=4R^2\F(\gamma)+o(R^2).
\end{equation}
The factor of four follows from our convention of taking the interval length as $2R$. The
coefficient $\F(\gamma)$ is already known from microscopic
calculations~\cite{kitanine2002,korepin2003}. Here we seek its
hydrodynamic derivation and the associated density and Euclidean
current profiles.
At zero field, the ground-state wave function, and hence the equal-time
EFP, is independent of the overall positive energy scale $J$.

Using the sound velocity $v_F$ of the uniform half-filled background,
also called the Fermi velocity, we introduce dimensionless coordinates
\begin{equation}
 \xi=\frac{x}{R},\qquad
 \theta=\frac{v_F\tau}{R},\qquad
 v_F=\frac{\pi J\sin\gamma}{2\gamma}.
\end{equation}
In the figures, time is shown as $J\tau/R=(J/v_F)\theta$.
To pass from site occupations to a smooth density, we average over blocks
of $\ell$ sites, with $\ell\to\infty$ and $\ell/R\to0$ as
$R\to\infty$. The macroscopic profile is defined by
\begin{equation}\label{eq:problem-profile}
 \frac1\ell\sum_{R\xi-\ell/2\leq n<R\xi+\ell/2}
 \rho_{\rm EFP}\!\left(n,\frac{R\theta}{v_F}\right)
 \longrightarrow\rho_{\rm mac}(\xi,\theta).
\end{equation}
Here, $n$ runs over integer sites and $\ell$ is an integer. The limit
is taken away from the microscopic layers at the frozen boundaries
and the endpoints of the imposed interval. At spacetime infinity,
the density approaches the uniform half-filled background,
$\rho_{\rm mac}\to1/2$. On the observation slice $\theta=0$,
it vanishes for $|\xi|<1$.
Below, we write $\rho(x,\tau)=\rho_{\rm mac}(x/R,v_F\tau/R)$
for this leading density profile in physical coordinates.
The analogous coarse-grained limit of the conditioned bond current
defines $j(x,\tau)$, which vanishes in the uniform background.

To determine these profiles, we use the hydrodynamic instanton method
of Ref.~\cite{abanov2005}. The instanton solves the imaginary-time
fluid equations, satisfies the emptiness constraint,
and approaches the uniform state far away. It contains empty regions
with $\rho=0$, saturated regions with $\rho=1$, and liquid with
$0<\rho<1$. The fluctuation extends over distances of order $R$
and imaginary times of order $R/v_F$. The local hydrodynamic action
is therefore integrated over a spacetime area proportional to $R^2$,
giving the quadratic scaling of the leading EFP exponent in
Eq.~\eqref{eq:problem-rate}.

As in Refs.~\cite{khanikati-abanov-hydro,abanov2005}, we assume that
the hydrodynamic instanton is the dominant saddle and identify its
action with the leading EFP exponent. We also assume that spatial-gradient corrections and microscopic boundary regions contribute only at subleading order. Consequently, our hydrodynamic approximation does not determine the rounding of the interfaces or subleading terms in the EFP exponent.

\section{Main results}\label{sec:main-results}

In this work we develop a hydrodynamic formulation of the EFP in
the XXZ spin chain and reduce the instanton equations to a linear
elliptic equation with mixed boundary conditions on a strip.
We solve this problem by extending the auxiliary-kernel method of
Ref.~\cite{khanikati-abanov-hydro} to the non-Galilean-invariant XXZ
chain. The leading EFP rate
agrees exactly with the previously known microscopic
result~\cite{kitanine2002,korepin2003}, providing an important check
of the hydrodynamic construction. In addition, we obtain new explicit
formulas for the empty--liquid and saturated--liquid boundaries in
interacting XXZ, and reconstruct the density and current profiles of
the instanton.

In this section we summarize these results for an interval of length
$2R$ in the zero-field ground state, with $\Delta=\cos\gamma$ and $0<\gamma<\pi$.
The derivations are presented in
Sections~\ref{sec:hodograph}--\ref{sec:bulk-reconstruct}, with
technical details in the appendices.

\subsection{Hydrodynamic derivation of the known EFP rate}

The leading EFP rate is determined by the Euclidean action of the
XXZ fluid evaluated on the emptiness instanton. The action calculation
in Sec.~\ref{sec:contact-action} gives, with $\nu=\gamma/\pi$,
\begin{equation}\label{eq:summary-rate}
 \boxed{\begin{aligned}
 -\log P_{\rm EFP}(2R)&=4R^2\F(\gamma)+o(R^2),\\
 \F(\gamma)&=\int_0^\infty\frac{\dd u}{u}
 \frac{\sinh[(1-\nu)u]\sinh(\nu u)}{\sinh u\cosh(2\nu u)}.
 \end{aligned}}
\end{equation}
Equation~\eqref{eq:summary-rate} reproduces the rate of
Refs.~\cite{kitanine2002,korepin2003} from the hydrodynamic instanton
action. Reference~\cite{korepin2003} tested this rate using
density-matrix renormalization-group calculations and Monte Carlo
evaluation of the multiple-integral representation.
The exchange scale $J$ sets the imaginary-time unit but does not enter
this equal-time probability. Subleading terms in the probability exponent are outside
the present approximation.

\subsection{Explicit frozen boundaries for interacting XXZ}

\begin{figure}[!t]
 \centering
 \includegraphics[width=0.90\linewidth]{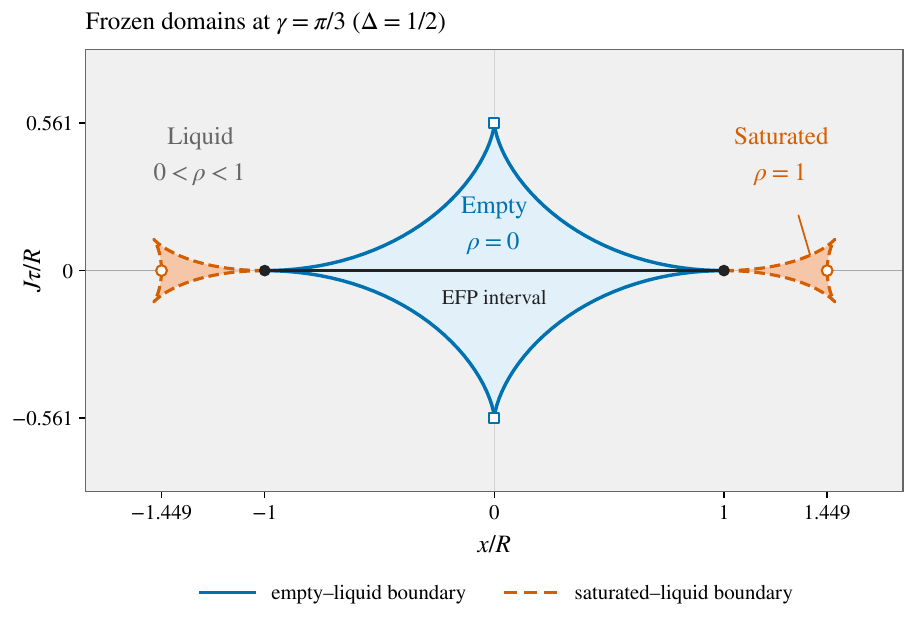}
 \caption{Frozen regions of the XXZ EFP instanton at zero magnetic field
 and $\gamma=\pi/3$ ($\Delta=1/2$), obtained from
 \eqref{eq:summary-interfaces}. Blue solid and orange dashed curves
 show the empty--liquid and saturated--liquid boundaries.
 Uniform gray shading labels the liquid phase, not its density.
 The black segment is the imposed empty interval at $\tau=0$.
 Filled circles mark its endpoints, open circles the outer saturated
 endpoints on this slice, and squares the closing points of the empty
 region. The saturated boundaries have cusps and overhangs.}
 \label{fig:interacting-boundaries}
\end{figure}

The emptiness constraint imposed on $|x|<R$ at $\tau=0$ produces an
instanton with an empty region, $\rho=0$ (all spins up), extending over a finite
range of imaginary time. Fully occupied, or saturated, regions with
$\rho=1$ (all spins down) form near the ends of the imposed empty interval.
These regions are frozen because their density is pinned at one of
its limiting values. Their interfaces with the liquid,
where $0<\rho<1$, are the frozen boundaries.
Figure~\ref{fig:interacting-boundaries} shows these regions for
$\gamma=\pi/3$ ($\Delta=1/2$).
The qualitative arrangement of these regions is similar to the
case of free lattice fermions ($\Delta=0$) studied in
Ref.~\cite{pallister2025} and
illustrated in Fig.~\ref{fig:free-fermion}(a).

Our parametric formulas determine the shapes of both frozen regions
as functions of the XXZ anisotropy, including the duration of the
empty region and the widths of the saturated intervals at $\tau=0$.
Their derivation is given in Sec.~\ref{sec:frozen}.

To state these results, we work in the quadrant $x\geq0$, $\tau\leq0$.
Spatial and imaginary-time reflection give the remaining parts of the
boundaries. It is convenient to specify each boundary through its
tangent lines. We label these tangents by the positive canonical
Euclidean momentum $p$, defined in
Sec.~\ref{sec:fluid-equations}. Subscripts $0$ and $1$ refer to the
empty and saturated edges, respectively. The tangent lines are
\begin{equation}\label{eq:summary-tangents}
 x-J\sinh p\,\tau=RY_0(p),\qquad
 x+J\sinh p\,\tau=RY_1(p).
\end{equation}
Here $RY_0(p)$ and $RY_1(p)$ are the intercepts at $\tau=0$;
the dimensionless functions $Y_0$ and $Y_1$ contain the anisotropy
dependence.

We obtain both intercept functions from a single dimensionless function
$\psi(\chi)$, given by the integral in \eqref{eq:eta-final}.
The parameter $\chi$ is analogous to the imaginary-time velocity
coordinate of a Galilean fluid; its definition in terms of Bethe
rapidities is given in Sec.~\ref{sec:one-Q}.
The empty and saturated edges correspond to $\chi=\delta(p)$ and
$\chi=\gamma-\delta(p)$, respectively, where
\begin{equation}\label{eq:summary-supports}
 \begin{aligned}
 \delta(p)&=\arctan\!\left(\tan\frac\gamma2\tanh\frac p2\right),\\
 Y_0(p)&=\frac{\dd}{\dd p}\psi(\delta(p)),\qquad
 Y_1(p)=\frac{\dd}{\dd p}\psi(\gamma-\delta(p)).
 \end{aligned}
\end{equation}
Taking the envelopes of \eqref{eq:summary-tangents}, that is, the
curves tangent to each family of lines, gives
\begin{equation}\label{eq:summary-interfaces}
 \boxed{\begin{aligned}
 \frac{J\tau_0(p)}R&=-\frac{Y_0'(p)}{\cosh p},&
 \frac{x_0(p)}R&=Y_0(p)-Y_0'(p)\tanh p
 \quad\text{(empty)},\\
 \frac{J\tau_1(p)}R&=\frac{Y_1'(p)}{\cosh p},&
 \frac{x_1(p)}R&=Y_1(p)-Y_1'(p)\tanh p
 \quad\text{(saturated)}.
 \end{aligned}}
\end{equation}
Primes denote derivatives with respect to $p$.

As $p\to\infty$, both boundaries approach the contact point $(R,0)$,
where the empty and saturated interfaces meet.
As $p\to0^+$, the empty boundary reaches $(0,\tau_c)$, where
$\tau_c<0$ is the lower closing time of the empty region, and the
saturated boundary reaches $(a(\gamma)R,0)$. These endpoints are determined by
\begin{equation}\label{eq:summary-endpoints}
 \tau_c=-\frac{R}{J}Y_0'(0),\qquad a(\gamma)=Y_1(0),
\end{equation}
with derivatives at zero understood from $p>0$.
The closing time $\tau_c$ fixes the duration $2|\tau_c|$ of the
empty region in imaginary time. The parameter $a(\gamma)$ determines
the outer edge of the saturated region at $\tau=0$: when $a>1$,
the right saturated interval is $R<x<aR$, with width $R(a-1)$.
Its outer edge is determined by the solution, whereas the inner edge
$x=R$ is fixed by the imposed empty interval.
An explicit integral for $a(\gamma)$ is given in
\eqref{eq:sat-a-integral}. Figure~\ref{fig:geometry} shows $a(\gamma)$,
the closing-time magnitude $J|\tau_c|/R$, and the rate $\F(\gamma)$.

At the free-fermion point $\gamma=\pi/2$, or $\Delta=0$, we recover
the known boundary functions~\cite{pallister2025}:
\begin{equation*}
 Y_0(p)=\sqrt{1-\operatorname{sech}p},\qquad
 Y_1(p)=\sqrt{1+\operatorname{sech}p}.
\end{equation*}
They give $\tau_c=-R/(\sqrt2J)$ and $a=\sqrt2$.

\Needspace{16\baselineskip}
\subsection{Full hydrodynamic instanton}\label{sec:summary-profiles}

We also determine the full spacetime profiles of the macroscopic
conditioned density $\rho_{\rm mac}$ defined in
\eqref{eq:problem-profile} and its associated Euclidean
particle current. This reconstruction assumes that the spacetime map is
one-to-one with nonzero Jacobian in the liquid
(Sec.~\ref{sec:bulk-map}). Here ``full'' includes both the liquid and
frozen regions.

We label each local fluid state by the Bethe-sea half-width $B$ and
imaginary center shift $\ii\chi$, defined in Sec.~\ref{sec:one-Q}.
Bethe thermodynamics determines its density $\rho(B,\chi)$ and
complex Euclidean characteristic velocity $c_-(B,\chi)$, obtained by continuing
the dressed quasiparticle velocity at the lower sea endpoint. Solving
the linear mixed boundary-value problem with the EFP conditions
determines a dimensionless hodograph potential $\phi(B,\chi)$.
With subscripts denoting partial derivatives, the spacetime coordinates
of this state satisfy Eq.~\eqref{eq:bulk-parametric}, reproduced here:
\[
 \boxed{\frac{x}{R}-c_-(B,\chi)\frac{\tau}{R}
 =\frac{\phi_B+\ii\phi_\chi}{\rho_B+\ii\rho_\chi}.}
\]
In the regular liquid, the real and imaginary parts of this equation
determine $x$ and $\tau$. The macroscopic density at that point is
$\rho(B,\chi)$, and the Euclidean current is
$j=(J\sin\gamma/2)\rho_\chi(B,\chi)$.
The current vanishes in both frozen regions.
Section~\ref{sec:bulk-map} derives this reconstruction, and
Fig.~\ref{fig:spacetime_densities} shows the density profiles for
several anisotropies.

\begin{figure}[tbp]
 \centering
 \begin{tikzpicture}[
  box/.style={draw=black!55,rounded corners=2pt,fill=black!2,
    align=center,inner sep=6pt,outer sep=0pt,font=\small,
    text width=5.2cm,minimum height=1.1cm},
  result/.style={box,minimum height=1.7cm,fill=blue!4},
  arrow/.style={-{Stealth[length=2.3mm,width=1.7mm]},
    draw=black!85,line width=0.85pt,shorten <=1pt,shorten >=1pt}]
 \node[box,minimum height=1.45cm,anchor=north] (bethe) at (-3.4,0)
  {XXZ Bethe ansatz\\Hydrodynamic equations};
 \node[box,minimum height=1.45cm,anchor=north] (efp) at (3.4,0)
  {EFP constraint\\Boundary conditions};
 \node[fit=(bethe)(efp),inner sep=0pt,outer sep=0pt] (inputs) {};
 \node[box,text width=6cm,below=8mm of inputs] (problem)
  {Linear EFP boundary-value problem};
 \node[box,below=8mm of problem,xshift=-3.4cm] (interior)
  {Interior potential $\phi(B,\chi)$};
 \node[box,below=8mm of problem,xshift=3.4cm] (response)
  {Boundary response $\psi(\chi)$};
 \node[result,below=8mm of interior] (profiles)
  {Density and current profiles\\$\rho(x,\tau)$ and $j(x,\tau)$\\
   Reconstruction by Eq.~\eqref{eq:bulk-parametric}};
 \node[result,below=8mm of response] (boundaryresults)
  {EFP rate\\Empty--liquid boundary\\Saturated--liquid boundary};
 \draw[arrow] (bethe.south)--([xshift=-1.8cm]problem.north);
 \draw[arrow] (efp.south)--([xshift=1.8cm]problem.north);
 \draw[arrow] ([xshift=-1.8cm]problem.south)--(interior.north);
 \draw[arrow] ([xshift=1.8cm]problem.south)--(response.north);
 \draw[arrow,densely dashed] (interior.east)--(response.west);
 \draw[arrow] (interior.south)--(profiles.north);
 \draw[arrow] (response.south)--(boundaryresults.north);
 \draw[arrow,densely dashed] (profiles.east)--(boundaryresults.west);
 \end{tikzpicture}
 \caption{This diagram shows how Bethe-ansatz hydrodynamics and the
 emptiness constraint determine the EFP instanton and rate.
 The full potential gives the density and current profiles.
 The right-hand route obtains the frozen boundaries and EFP rate
 from the boundary response without reconstructing the full instanton.
 Dashed arrows indicate that the boundary response can also be
 extracted from the full potential, and the frozen boundaries and rate
 from the full instanton.}
 \label{fig:construction}
\end{figure}
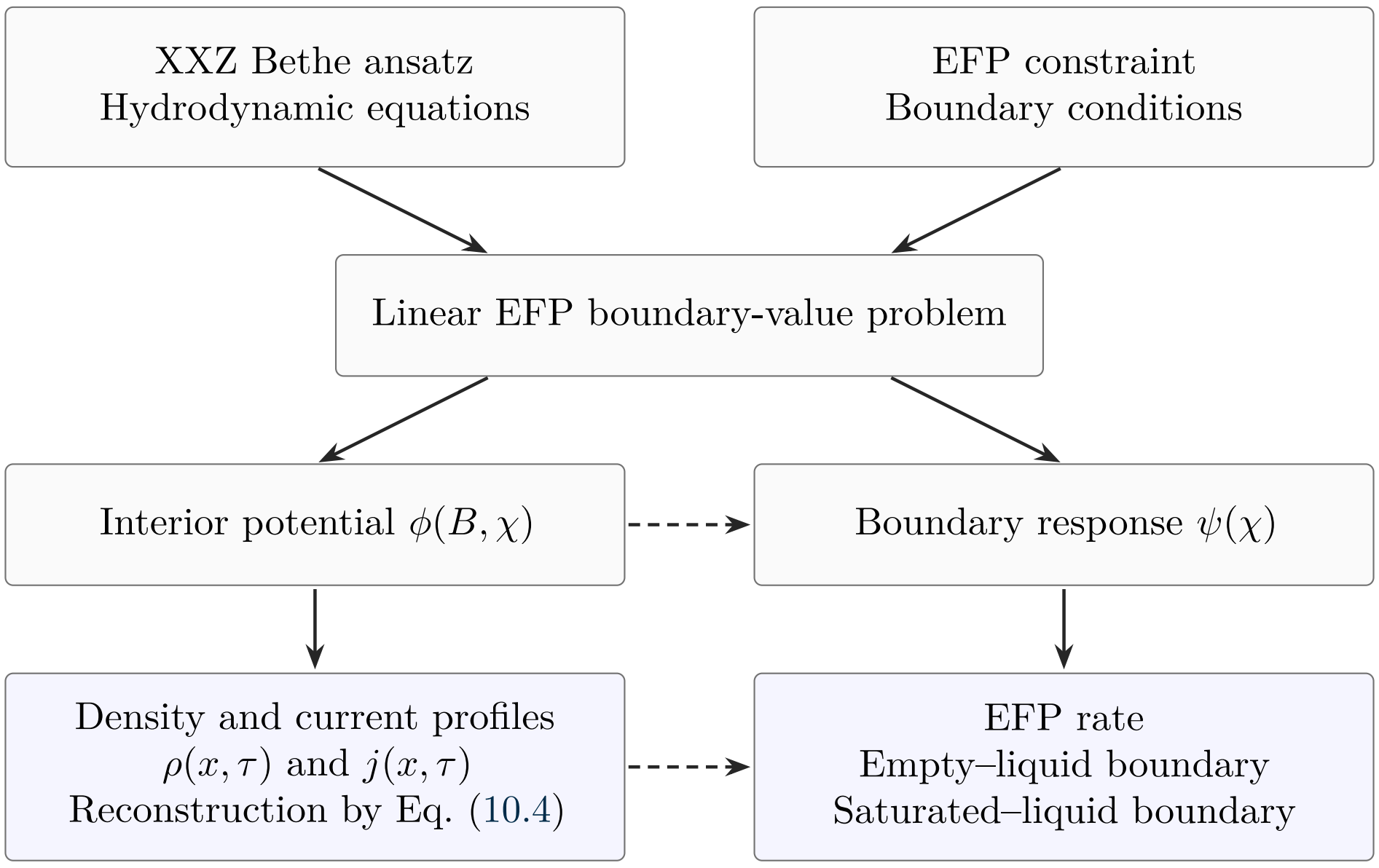

Figure~\ref{fig:construction} summarizes the calculation.

\section{Fluid equations and hodograph transformation}\label{sec:hodograph}

Starting from a general local hydrodynamic action, we use a hodograph
transformation to exchange the roles of the fluid variables and spacetime
coordinates. This reduces the nonlinear fluid equations locally to a single
linear equation for a scalar potential. On the liquid branch considered below,
the equation is elliptic but generally not separable. The reduction requires
neither Galilean invariance nor integrability. In Sec.~\ref{sec:one-Q}, we use
the XXZ Bethe ansatz to find coordinates in which the coefficients depend on
only one variable, allowing separation of variables.

\subsection{Canonical fluid equations}\label{sec:fluid-equations}

Particle conservation relates the smooth density $\rho(x,\tau)$ and
Euclidean particle current $j(x,\tau)$ through the continuity equation
\begin{equation}\label{eq:continuity}
 \rho_\tau+\partial_xj=0.
\end{equation}
We satisfy it identically by introducing a height field
$u(x,\tau)$\footnote{Our $u$ is the negative of the displacement field
$\mathcal U$ used in Ref.~\cite{khanikati-abanov-hydro}:
$u=-\mathcal U$ up to an additive constant. In physical imaginary time,
that convention reads $\rho=\mathcal U_x$ and $j=-\mathcal U_\tau$.}
such that
\[
 \rho=-u_x,\qquad j=u_\tau.
\]
The difference in height $u(a,\tau)-u(b,\tau)$ gives the number of particles between $a$ and 
$b$ at fixed imaginary time. The dynamics follow from the canonical Euclidean action
\begin{equation}\label{eq:canonical-action}
 \mathcal I[u,p]=\int\dd x\,\dd\tau\,[p\,u_\tau-H(-u_x,p)].
\end{equation}
Here $p$ is the momentum canonically conjugate to the height field $u$.
On the Euclidean saddle, $p$ is real.
The function $H(\rho,p)$ is the Euclidean Hamiltonian density.
We retain its full nonlinear dependence on the local fields but omit
terms containing spatial derivatives of density and momentum, working in the dispersionless
approximation. Subscripts denote partial derivatives.

Variation with respect to $p$ gives $j=u_\tau=H_p(\rho,p)$.
On the liquid branch with $H_{pp}>0$, this relation can be inverted
locally to express $p$ in terms of $\rho$ and $j$. Eliminating $p$ then gives
\[
 \mathcal I[u]=\int\dd x\,\dd\tau\,L(-u_x,u_\tau),\qquad
 L(\rho,j)=pj-H(\rho,p),\qquad p=L_j(\rho,j).
\]
This Legendre transform recovers the density-current formulation of the hydrodynamic EFP
action in Ref.~\cite{abanov2005}, including the general non-Galilean
form given in its Appendix~A.\footnote{A partial Legendre transform of the surface
tension gives a related canonical height-field formulation for
six-vertex limit shapes~\cite{reshetikhin2017}.}

Variation of \eqref{eq:canonical-action} with respect to $u$ gives
$p_\tau+\partial_xH_\rho=0$. Together with continuity and the current
relation, this yields
\begin{equation}\label{eq:hydro}
 \rho_\tau+\partial_xH_p=0,\qquad
 p_\tau+\partial_xH_\rho=0,\qquad j=H_p.
\end{equation}
These two conservation laws are the integrability conditions (equality
of mixed derivatives) for a pair of local spacetime potentials.
Recalling the height field $u$ and introducing a momentum potential
$\widetilde u$, with $p=-\widetilde u_x$ the canonical momentum, we write
\[
 \dd u=-\rho\,\dd x+H_p\,\dd\tau,\qquad
 \dd\widetilde u=-p\,\dd x+H_\rho\,\dd\tau.
\]

For XXZ, spatial reflection makes the action even in current, so
$p=0$ at $j=0$ on the regular liquid branch. We subtract the homogeneous
background and its linear
variation with density, choosing $L(\rho_0,0)=L_\rho(\rho_0,0)=0$.
Thus $H(\rho,0)=-L(\rho,0)$ is minus the background-subtracted static
energy density.
The reference state is $\rho=\rho_0$, $j=p=0$ at spacetime infinity.

For example, at the free-fermion point $\Delta=0$, with the
zero-magnetization background $\rho_0=1/2$, the Euclidean Hamiltonian
and current are
\begin{equation}\label{eq:free-fermion-hamiltonian}
 H(\rho,p)=\frac{J}{\pi}\bigl[\sin(\pi\rho)\cosh p-1\bigr],
 \qquad j=H_p=\frac{J}{\pi}\sin(\pi\rho)\sinh p.
\end{equation}
Here $H_{pp}=(J/\pi)\sin(\pi\rho)\cosh p>0$ for
$0<\rho<1$ and real $p$, as required on the liquid branch.

The instanton requires the full local equation of state $H(\rho,p)$
for local equilibrium states at specified density and canonical momentum,
continued to imaginary time.\footnote{For a Galilean-invariant fluid,
symmetry fixes the momentum dependence from the zero-current equation
of state and the particle mass.} The identification of
the canonical momentum with the Bethe momentum coordinate is established
in real time in Sec.~\ref{sec:bethe-coordinates} and continued in
Sec.~\ref{sec:bethe-continuation}; neither is the total lattice momentum.

\subsection{Hodograph transformation}

The fluid equations give a state $(\rho,p)$ at a specified
spacetime point $(x,\tau)$. We can instead ask where in spacetime a specified state occurs. This
exchange of dependent and independent variables is the hodograph
transformation. In a smooth liquid region where
$\det[\partial(\rho,p)/\partial(x,\tau)]\ne0$, we can write
\begin{equation}
 x=x(\rho,p),\qquad \tau=\tau(\rho,p).
\end{equation}
Derivatives with respect to $\rho$ hold $p$ fixed, and conversely.
We assume $H$ is smooth in this liquid region.
The change is useful because the unknown XXZ frozen
interfaces in spacetime correspond to the fixed density edges $\rho=0$
and $\rho=1$. Their shapes in spacetime will be recovered from the inverse map.

We now transform the two spacetime potentials into functions of
$(\rho,p)$ whose derivatives determine the hodograph map. Using the
height field $u$ and the momentum potential $\widetilde u$ introduced in
Sec.~\ref{sec:fluid-equations}, define the hodograph potential $\Phi$ and
its conjugate hodograph potential $\Psi$ on a locally invertible liquid patch:
\begin{equation}\label{eq:hodograph-potential-u}
 \Phi(\rho,p)=u+\rho x-\tau H_p,\qquad
 \Psi(\rho,p)=\widetilde u+px-\tau H_\rho,
\end{equation}
where every quantity on the right is evaluated at
$x(\rho,p),\tau(\rho,p)$. These Legendre transformations cancel
the differentials of the spacetime coordinates, giving
\begin{equation}\label{eq:hodograph}
 \begin{aligned}
 \dd\Phi&=x\,\dd\rho-\tau\,\dd H_p
 =(x-H_{\rho p}\tau)\dd\rho-H_{pp}\tau\dd p,\\
 \dd\Psi&=x\,\dd p-\tau\,\dd H_\rho
 =(x-H_{\rho p}\tau)\dd p-H_{\rho\rho}\tau\dd\rho.
 \end{aligned}
\end{equation}
Applying the exterior derivative once more, using
$\dd^2\Phi=\dd^2\Psi=0$, gives their integrability conditions:
\[
 \dd x\wedge\dd\rho-\dd\tau\wedge\dd H_p=0,\qquad
 \dd x\wedge\dd p-\dd\tau\wedge\dd H_\rho=0.
\]
Expanding the first and second conditions in $(\rho,p)$ gives,
respectively, the two hodograph equations
\begin{equation}\label{eq:inverse-hydro}
 \begin{aligned}
 x_p&=H_{\rho p}\tau_p-H_{pp}\tau_\rho,\\
 x_\rho&=H_{\rho p}\tau_\rho-H_{\rho\rho}\tau_p.
 \end{aligned}
\end{equation}
Equations~\eqref{eq:inverse-hydro} are the standard hodograph transform of
\eqref{eq:hydro}: they also follow directly by interchanging the dependent
variables $(\rho,p)$ and independent variables $(x,\tau)$ and applying the
chain rule. The derivation above introduces the potentials $\Phi$ and
$\Psi$ along the way, preparing the scalar formulation below.
These equations are linear in the unknown functions $x$ and $\tau$;
their coefficients are derivatives of $H$ evaluated at the independent
variables $(\rho,p)$.

\subsection{The scalar hodograph equation}\label{sec:hodograph-potential}

The coefficients in $\dd\Phi$ in \eqref{eq:hodograph} determine
the spacetime coordinates directly:
\begin{equation}\label{eq:hodo-reconstruction}
 \tau=-\frac{\Phi_p}{H_{pp}},\qquad
 x=\Phi_\rho-\frac{H_{\rho p}}{H_{pp}}\Phi_p.
\end{equation}
Here $H_{pp}>0$ on the liquid branch specified in
Sec.~\ref{sec:fluid-equations}.

The same reconstruction has a simple characteristic form. Introduce
local complex state coordinates $\lambda_\pm$ that diagonalize
\eqref{eq:hydro}, with characteristic velocities $c_\pm$ determined
by $H$:
\[
 \partial_\tau\lambda_\pm+c_\pm\,\partial_x\lambda_\pm=0.
\]
On the elliptic liquid branch, the velocities form a complex-conjugate
pair, $c_+=\overline{c_-}$. Expressing the continuity equation in these coordinates gives
$\partial_{\lambda_\pm}j=c_\pm\partial_{\lambda_\pm}\rho$,
where each derivative holds the other characteristic coordinate fixed.
Applying these derivatives to
$\dd\Phi=x\,\dd\rho-\tau\,\dd j$ in \eqref{eq:hodograph} yields
\begin{equation}\label{eq:characteristic-reconstruction}
 \boxed{x-c_\pm\tau
 =\frac{\partial_{\lambda_\pm}\Phi}
 {\partial_{\lambda_\pm}\rho}.}
\end{equation}
For a given Hamiltonian, these conjugate equations determine $x$ and
$\tau$ from $\Phi$ and $\rho$, giving the density and current $j=H_p$
parametrically.

To obtain a single equation for $\Phi$, compare the coefficients
of the two differentials in \eqref{eq:hodograph}. On the liquid branch with
$H_{pp}>0$ and $H_{\rho\rho}<0$, define the positive coefficient $s$ by
\begin{equation}\label{eq:ratio}
 s(\rho,p)^2=-\frac{H_{\rho\rho}}{H_{pp}},\qquad s>0.
\end{equation}
The common coefficient $x-H_{\rho p}\tau$ gives
$\Psi_p=\Phi_\rho$, while the remaining coefficients give
$\Psi_\rho=-s^2\Phi_p$. Thus the two potentials satisfy the weighted
Cauchy--Riemann relations
\begin{equation}\label{eq:weighted-cr}
 \Psi_p=\Phi_\rho,\qquad \Psi_\rho=-s^2\Phi_p,
 \qquad \dd\Psi=\Phi_\rho\,\dd p-s^2\Phi_p\,\dd\rho.
\end{equation}
These relations specify the sense in which $\Psi$ is conjugate to $\Phi$.
The integrability condition for $\Psi$,
$\partial_\rho\Psi_p=\partial_p\Psi_\rho$, is then the single linear equation
\begin{equation}\label{eq:hodo-one}
 \boxed{\Phi_{\rho\rho}+\partial_p(s^2\Phi_p)=0.}
\end{equation}
Once $\Phi$ is known, \eqref{eq:weighted-cr} determines $\Psi$ locally
up to a constant.\footnote{The integrability condition for $\Phi$ similarly gives
$\Psi_{pp}+\partial_\rho(s^{-2}\Psi_\rho)=0$, so the conjugate
potential also satisfies a linear elliptic equation.}
The mixed derivative $H_{\rho p}$ has canceled from this equation, but reconstructing
$x$ and $\tau$ through \eqref{eq:hodo-reconstruction} still requires
both $H_{\rho p}$ and $H_{pp}$. A solution of \eqref{eq:hodo-one},
together with these Hamiltonian derivatives, determines a map satisfying
the hodograph equations \eqref{eq:inverse-hydro}. Wherever this map
is locally invertible, it gives a local solution of the nonlinear fluid
equations \eqref{eq:hydro}.

At a smooth XXZ frozen edge, the current $j$ vanishes for every finite $p$.
Under the smooth matching from the liquid assumed in Sec.~\ref{sec:frozen},
$H_{pp}=\partial_pj\to0$ as well. For finite $\tau$, the relation
$\Phi_p=-H_{pp}\tau$ then gives $\Phi_p\to0$, so the time formula in
\eqref{eq:hodo-reconstruction} has a $0/0$ limit. Section~\ref{sec:frozen}
instead determines the frozen boundaries as envelopes of tangent lines.

For the free-fermion Hamiltonian \eqref{eq:free-fermion-hamiltonian},
$H_{\rho\rho}=-\pi^2H_{pp}$, so $s=\pi$ and
\eqref{eq:hodo-one} reduces to
$\Phi_{\rho\rho}+\pi^2\Phi_{pp}=0$.
For the Lieb--Liniger gas, Galilean invariance makes $s$ a function of
density alone, allowing separation of the hodograph equation~\cite{khanikati-abanov-hydro}.
For a general $H(\rho,p)$, however, $s$ depends on both state variables.
We therefore seek coordinates $(B,\chi)$ in which \eqref{eq:hodo-one} becomes
\[
 \partial_B\!\left[s(B)\Phi_B\right]+s(B)\Phi_{\chi\chi}=0,
\]
which permits separation in $\chi$. Such a reduction is not possible for
an arbitrary $H(\rho,p)$ but imposes an additional differential
compatibility condition on $H$.

For XXZ, Sec.~\ref{sec:one-Q} constructs these coordinates from the
half-width and center of a single occupied interval of Bethe rapidities.
There we show how the scattering kernel's dependence only on rapidity
differences yields $s=s(B)$.

\section{Bethe-sea coordinates and separation of variables}\label{sec:one-Q}

The remaining input in Sec.~\ref{sec:hodograph-potential} is the
current-dependent XXZ Hamiltonian. We obtain it from the energy of
real Bethe states, where the canonical action and its derivatives
can be constructed before continuation to imaginary time. This
calculation also supplies the coordinates in which the hodograph
equation separates.

\subsection{Real Bethe states and dressing}\label{sec:bethe-dressing}

We assume that each local state is described by one fully occupied
real interval of rapidities, as in the zero-temperature XXZ ground
state. This interval is called the Bethe sea. Rapidities outside it
are unoccupied, so there is no entropy from partial occupations.
Its endpoints specify the local state. Write
\[
 Q_+=C+B,\qquad Q_-=C-B,\qquad B>0,\quad C\in\mathbb R,
\]
where $B$ is the half-width and $C$ is the center of the interval.
The centered sea, $C=0$, describes equilibrium without current.

Let $\varrho(\lambda)$ be the root density, which counts the number
of occupied states per site and per unit rapidity. The bare density
of states per site and per unit rapidity is $a_1$; scattering between
particles modifies it through their two-body phase
shifts~\cite[Chap.~II]{korepin1993book}:
\begin{equation}\label{eq:bethe}
 \varrho(\lambda)+\int_{Q_-}^{Q_+}\K(\lambda-\mu)
 \varrho(\mu)\,\dd\mu=a_1(\lambda),
\end{equation}
with bare quantities
\begin{equation}\label{eq:bare}
 a_1(z)=\frac{\sin\gamma}{\pi(\cosh2z-\cos\gamma)},\qquad
 \K(z)=\frac{\sin2\gamma}{\pi(\cosh2z-\cos2\gamma)}.
\end{equation}
The particle density and energy per site are
\[
 \rho=\int_{Q_-}^{Q_+}\varrho(\lambda)\,\dd\lambda,
\]
\begin{equation}\label{eq:bethe-energy}
 \mathcal E=\int_{Q_-}^{Q_+}\varepsilon_0(\lambda)
 \varrho(\lambda)\,\dd\lambda,\qquad
 \varepsilon_0(z)=-\pi J\sin\gamma\,a_1(z).
\end{equation}
The bare energy is measured from the polarized state, with the
convention of \eqref{eq:problem-hamiltonian}.

For any bare function $f_0$, its dressed value $f_0^{\rm dr}$ solves
the integral equation \eqref{eq:bethe} with $a_1$ replaced by $f_0$.
Translating the interval to $[-B,B]$ leaves the difference kernel
unchanged and shifts the source to $f_0(\lambda+C)$. Define
\[
 [\K_Bf](\lambda)
 =\int_{-B}^{B}\K(\lambda-\mu)f(\mu)\,\dd\mu,
 \qquad \D_B=(1+\K_B)^{-1}.
\]
Thus dressing on the original interval is expressed in centered
coordinates as
$f_0^{\rm dr}(C+\lambda)=[\D_B f_0(\cdot+C)](\lambda)$.

The dressed charge is the dressing of the constant function $1$.
Its endpoint value is
\begin{equation}\label{eq:dressed-charge}
 Z(B)=[\D_B1](B)=[\D_B1](-B).
\end{equation}
The equality follows by reflection. Since the constant source is
unchanged by translation, $Z$ depends only on $B$, even for a sea
carrying current. Positivity and regularity on the centered real
sea are established in Ref.~\cite{dugave2014}. We write $K(B)=Z(B)^2$;
on the centered sea this is the Luttinger parameter characterizing
long-wavelength density fluctuations~\cite{pereira2007}.

\subsection{Counting momentum and the canonical action}\label{sec:bethe-coordinates}

A moving local state requires a momentum coordinate as well as its
density. We obtain this coordinate from the Bethe counting function,
which maps the occupied rapidities to uniformly spaced counting momenta associated with the Bethe quantum numbers. The real-time formulation in terms of these counting momenta is developed in Ref.~\cite{ruggiero2020}.

Let $k_0$ be the bare counting momentum, with $k_0'=2\pi a_1$,
and choose an odd scattering phase $\vartheta$ with
$\vartheta'=2\pi\K$. Primes on bare functions denote rapidity
derivatives. With the additive counting reference fixed, define
\begin{equation}\label{eq:counting-function}
 \mathcal P(\lambda)=k_0(\lambda)
 -\int_{Q_-}^{Q_+}\vartheta(\lambda-\mu)
 \varrho(\mu)\,\dd\mu,\qquad
 \mathcal P'(\lambda)=2\pi\varrho(\lambda).
\end{equation}
On a chain of length $L$, the logarithmic Bethe equations identify the counting momentum of an occupied rapidity with $2\pi I_j/L$, where $I_j$ is its Bethe quantum number. A fully occupied sea corresponds to consecutive quantum numbers and hence to a uniformly filled interval of counting momenta with spacing $2\pi/L$. Integrating \eqref{eq:counting-function} over the sea gives
\[
P(Q_+)-P(Q_-)=2\pi\rho.
\]
Thus, the width of the counting-momentum interval is fixed by the particle density, while its midpoint,
\begin{equation}\label{eq:counting-center}
 q_{\rm c}=\frac{\mathcal P(Q_+)+\mathcal P(Q_-)}2,
\end{equation}
measures displacement of the occupied counting interval. Its zero
is chosen on every centered sea. Note that at the free-fermion point, this reduces to the usual description of a filled momentum interval by its width and center. In the interacting case, the same description holds in counting momentum. This coordinate $q_c$ is a local momentum coordinate,
not the total lattice momentum. Wherever $(\rho,q_{\rm c})$ are
independent coordinates on the family of seas, the Bethe energy
defines a function $\mathcal E(\rho,q_{\rm c})$.

The Bethe energy specifies the Hamiltonian density, but we must also
determine the Poisson structure. The required kinematic input comes
from the long-wavelength particle--hole excitations at the two edges
of a regular real Bethe sea~\cite{ruggiero2020,vlijm2016}.
Their quantization gives the classical fluctuation brackets
\begin{equation}\label{eq:bethe-poisson}
 \{\delta\rho(x),\delta q_{\rm c}(y)\}
 =-\partial_x\delta(x-y),\qquad
 \{\delta\rho(x),\delta\rho(y)\}
 =\{\delta q_{\rm c}(x),\delta q_{\rm c}(y)\}=0.
\end{equation}
Appendix~\ref{app:canonical-sea} explains their normalization and
the matching to the Bethe counting momenta. We use these brackets
locally for slowly varying states, retaining the leading order in
spatial gradients. With $\rho=-u_x$, they identify $q_{\rm c}$ as
the momentum conjugate to the height field $u$, up to spatially
constant modes fixed by the boundary conditions. Taking the local
Bethe energy as the Hamiltonian density then gives the action
\begin{equation}\label{eq:real-canonical-action}
 S=\int\dd x\,\dd t\,
 \bigl[q_{\rm c}u_t-\mathcal E_{\rm rel}(-u_x,q_{\rm c})\bigr],
 \qquad \rho=-u_x.
\end{equation}
As in Sec.~\ref{sec:fluid-equations}, we omit terms containing
spatial derivatives of density and momentum. Let
$e(\rho)=\mathcal E(\rho,0)$ be the equilibrium energy. The background
subtraction is
$\mathcal E_{\rm rel}=\mathcal E-e(\rho_0)-\mu_0(\rho-\rho_0)$,
where $\mu_0=e'(\rho_0)=0$ at half filling.

An independent consistency check is supplied by the physical particle
current $j_{\rm R}$ in real time. Using the Bethe current
formula~\cite{bertini2016,castroalvaredo2016}, we obtain
\begin{equation}\label{eq:energy-current-identity}
 \left.\frac{\partial\mathcal E}{\partial q_{\rm c}}\right|_\rho
 =j_{\rm R}.
\end{equation}
This identity ensures that the canonical equation $u_t=\mathcal E_{q_{\rm c}}$
reproduces the microscopic current; its derivation is given in
Appendix~\ref{app:energy-current}.
The two real-time fluid equations are
\begin{equation}\label{eq:real-hydro}
 \rho_t+\partial_x\mathcal E_{q_{\rm c}}=0,\qquad
 (q_{\rm c})_t+\partial_x\mathcal E_\rho=0.
\end{equation}
The background subtraction does not affect these equations.

\subsection{Endpoint differentiation and the width-dependent weight}\label{sec:bethe-weight}

Moving a sea endpoint changes both the integration limit and the
distribution of roots throughout the interval. With
$\varrho_\pm=\varrho(Q_\pm)$ and
$\varepsilon^{\rm dr}_\pm=(\varepsilon_0^{\rm dr})(Q_\pm)$,
the resulting variations are
\begin{align}
 \dd\rho&=Z\bigl(\varrho_+\,\dd Q_+-\varrho_-\,\dd Q_-\bigr),
 \label{eq:density-endpoint-matching}\\
 \dd q_{\rm c}&=\frac\pi Z
 \bigl(\varrho_+\,\dd Q_++\varrho_-\,\dd Q_-\bigr),
 \label{eq:real-momentum-endpoint}\\
 \dd\mathcal E&=\varrho_+\varepsilon^{\rm dr}_+\,\dd Q_+
 -\varrho_-\varepsilon^{\rm dr}_-\,\dd Q_-.
 \label{eq:real-energy-endpoint}
\end{align}
Appendix~\ref{app:bethe-derivatives} derives these identities.
Combining them gives the first Hamiltonian derivatives,
\begin{equation}\label{eq:energy-first-derivatives}
 \mathcal E_\rho=\frac{\varepsilon^{\rm dr}_++\varepsilon^{\rm dr}_-}{2Z},
 \qquad
 \mathcal E_{q_{\rm c}}=\frac Z{2\pi}
 (\varepsilon^{\rm dr}_+-\varepsilon^{\rm dr}_-).
\end{equation}

Differentiating once more, the endpoint corrections to the dressed
energies cancel against the derivatives of $Z$.
Appendix~\ref{app:energy-hessian} gives the calculation.
Define the dressed endpoint velocities
\begin{equation}\label{eq:real-endpoint-velocities}
 v_\pm=
 \frac{[\D_B\varepsilon_0'(\cdot+C)](\pm B)}
 {[\D_B k_0'(\cdot+C)](\pm B)}
\end{equation}
and the positive width-dependent coefficient
\begin{equation}\label{eq:s-dressed}
 s(B)=\frac{\pi}{K(B)},\qquad K(B)=Z(B)^2.
\end{equation}
The second derivatives of the Bethe energy are then
\begin{equation}\label{eq:real-energy-hessian}
 \mathcal E_{\rho\rho}=\frac s2(v_+-v_-),\qquad
 \mathcal E_{q_{\rm c}q_{\rm c}}=\frac1{2s}(v_+-v_-),\qquad
 \mathcal E_{\rho q_{\rm c}}=\frac{v_++v_-}{2}.
\end{equation}
In particular,
\begin{equation}\label{eq:real-stiffness-ratio}
 \mathcal E_{\rho\rho}=s(B)^2\mathcal E_{q_{\rm c}q_{\rm c}}.
\end{equation}
Thus the stiffness ratio depends only on the sea width, although
the individual Hamiltonian derivatives also depend on its center.\footnote{The
free-energy Hessian also determines the local coupling and effective
metric for height fluctuations in the interacting six-vertex
model~\cite{granet2019igff}. There the fluctuation equation is posed in
physical space; our hodograph equation is posed in state space.}

On the centered sea $v_+=-v_-=v_s$, where $v_s$ is the sound
velocity at the corresponding density; at half filling, $v_s=v_F$.
Equation~\eqref{eq:real-energy-hessian} recovers the
equilibrium compressibility and current stiffness,
\begin{equation}\label{eq:equilibrium-stiffness}
 e''(\rho)=\frac{\pi v_s}{K},\qquad
 \mathcal E_{q_{\rm c}q_{\rm c}}(\rho,0)=\frac{v_sK}{\pi}.
\end{equation}
The same endpoint identities turn the canonical equations
\eqref{eq:real-hydro} into
\begin{equation}\label{eq:real-endpoint-hydro}
 \partial_tQ_\pm+v_\pm\partial_xQ_\pm=0.
\end{equation}
This agrees with the real-time evolution of a filled sea in Bethe
hydrodynamics~\cite{doyon2017,bertini2016}.

\subsection{Continuation to imaginary time}\label{sec:bethe-continuation}

We now set $t=-\ii\tau$ and continue the sea center to $C=\ii\chi$:
\begin{equation}\label{eq:Q-ansatz}
 Q_+=B+\ii\chi,\qquad Q_-=-B+\ii\chi,
 \qquad B>0,\quad B,\chi\in\mathbb R.
\end{equation}
The action $\mathcal I=-\ii S$ has kinetic term
$-\ii q_{\rm c}u_\tau$. Comparison with \eqref{eq:canonical-action}
therefore identifies the Euclidean momentum and Hamiltonian as
\begin{equation}\label{eq:canonical-counting-identification}
 p=-\ii q_{\rm c},\qquad
 H(\rho,p)=-\mathcal E_{\rm rel}(\rho,\ii p).
\end{equation}
From now on $p$ is the Euclidean momentum of Sec.~\ref{sec:fluid-equations}.
We write $\rho(B,\chi)$ for the continued density and require
both $\rho$ and $p$ to be real, with $p(B,0)=0$.

On a regular contour the density is
\begin{equation}\label{eq:densities}
 \rho(B,\chi)=\int_{-B}^{B}
 [\D_Ba_1(\cdot+\ii\chi)](\lambda)\,\dd\lambda.
\end{equation}
Continuing past poles requires retaining their residues and the
induced dressing contributions, as specified in Appendix~\ref{app:cont}.
We assume that this continued single-sea family
contains the physical EFP instanton; its global admissibility and
dominance do not follow from the local identities above.

Continuing \eqref{eq:real-stiffness-ratio} to imaginary time gives
\begin{equation}\label{eq:euclidean-stiffness-ratio}
 -H_{\rho\rho}=s(B)^2H_{pp}.
\end{equation}
On the liquid patch with $H_{pp}>0$ this identifies $s(B)$ with the
positive coefficient defined in \eqref{eq:ratio}. For a vanishing
real interval the dressing integral vanishes, so $Z(0)=1$ and $s(0)=\pi$.

The density variation \eqref{eq:density-endpoint-matching} continues
unchanged in form, while \eqref{eq:real-momentum-endpoint} gives
\begin{equation}\label{eq:canonical-endpoint-matching}
 \dd p=-\frac{\ii\pi}{Z}
 \bigl(\varrho_+\,\dd Q_++\varrho_-\,\dd Q_-\bigr).
\end{equation}
Substituting $\dd Q_\pm=\pm\dd B+\ii\,\dd\chi$ yields the stream
relations
\begin{equation}\label{eq:stream}
 p_\chi=s\rho_B,\qquad p_B=-s\rho_\chi.
\end{equation}
Equivalently, $\dd p=s(B)(\rho_B\,\dd\chi-\rho_\chi\,\dd B)$.
The integrability condition $\dd^2p=0$ then gives
\begin{equation}\label{eq:laplace}
 \partial_B(s\rho_B)+\partial_\chi(s\rho_\chi)=0,
\end{equation}
or
\begin{equation}\label{eq:bethe-rho-pde}
 \rho_{BB}+\rho_{\chi\chi}-2\frac{Z'}Z\rho_B=0,
\end{equation}
where $Z'=\dd Z/\dd B$.

\subsection{The common linear equation}

Having determined the width-dependent weight $s(B)$, we can now express the hodograph equation in Bethe-sea coordinates.
For this coordinate change, we work where $s$, $\rho$, and $p$ are smooth. The change
between the two descriptions of a local state has Jacobian
\begin{equation}\label{eq:jacobian}
 \frac{\partial(\rho,p)}{\partial(B,\chi)}
 =\rho_Bp_\chi-\rho_\chi p_B
 =s(\rho_B^2+\rho_\chi^2).
\end{equation}
Because the fields are real and $s>0$, this is positive wherever the
density gradient is nonzero. There, $(B,\chi)$ and $(\rho,p)$ are
locally interchangeable coordinates. The global state chart is discussed in Appendix~\ref{app:global}. There is also the separate hodograph inversion to be made in spacetime.

We write $\Phi(B,\chi)$ for the same potential evaluated at
$\rho(B,\chi)$ and $p(B,\chi)$. The chain rule, the stream relations
\eqref{eq:stream}, and the density equation \eqref{eq:laplace} give
\begin{equation}\label{eq:hodo-change}
 \partial_B(s\Phi_B)+\partial_\chi(s\Phi_\chi)
 =s(\rho_B^2+\rho_\chi^2)
 \left[\Phi_{\rho\rho}+\partial_p(s^2\Phi_p)\right].
\end{equation}
The derivative $\partial_p$ on the right holds $\rho$ fixed and acts
on $s^2$ as well as $\Phi_p$. The bracket vanishes by the hodograph
equation \eqref{eq:hodo-one}, so
\begin{equation}\label{eq:hodo-laplace}
 \partial_B(s\Phi_B)+\partial_\chi(s\Phi_\chi)=0.
\end{equation}
Thus density and potential obey the same linear differential equation
with different boundary data. While the density is fixed by the local Bethe states, the potential is determined by the emptiness constraint and specifies where these states occur in spacetime. Section~\ref{sec:boundary-data} specifies
the EFP boundary conditions for $\Phi$.

Since $s$ depends only on $B$, we can separate the $\chi$ dependence.
Let $k$ be the wave number along $\chi$ and $T_k(B)$ the corresponding
width-dependent amplitude. Substitution of a mode
$T_k(B)e^{\ii k\chi}$ into either equation yields
\begin{equation}\label{eq:general-radial}
 (sT_k')'-k^2sT_k=0,
\end{equation}
where primes denote derivatives with respect to $B$. The boundary 
conditions determine the allowed wave numbers and mode normalizations.

This separation allows us to extend the auxiliary-kernel method of
Ref.~\cite{khanikati-abanov-hydro} to the XXZ chain. The method uses
dressing by the XXZ scattering kernel to construct spectral solutions
of the hodograph equation. Section~\ref{sec:xxz-response} obtains the
boundary slopes $T_k'(0)$ needed for the frozen interfaces at $B=0$
and the leading EFP rate. The interior modes and spacetime reconstruction
are developed in Sec.~\ref{sec:bulk-reconstruct}.

\subsection{Boundary derivatives and the conjugate potential}\label{sec:conjugate-potential}

We now express the relation between the hodograph potential $\Phi$
and its conjugate $\Psi$ in Bethe-sea coordinates. This relation
will also let us recover the derivative of $\Phi$ into the liquid
from the variation of $\Psi$ along a frozen edge.
The weighted Cauchy--Riemann relations \eqref{eq:weighted-cr}, together
with the stream relations \eqref{eq:stream}, give
\begin{equation}\label{eq:eta-def}
 \Psi_\chi=s\Phi_B,\qquad \Psi_B=-s\Phi_\chi.
\end{equation}
Since $\Phi$ obeys \eqref{eq:hodo-laplace}, these relations determine
$\Psi$ locally up to an additive constant.

Taking the liquid-side limit at a regular point of the boundary
$B=0$ gives
\begin{equation}
 \Psi_\chi(0,\chi)=s(0)\Phi_B(0,\chi).
\end{equation}
Thus $\Psi_\chi$ is the derivative of $\Phi$ into the liquid,
multiplied by the limiting weight.

The same conjugate potential connects this construction to the
Galilean formulation of Ref.~\cite{khanikati-abanov-hydro}.
The differential \eqref{eq:hodograph} reads
\begin{equation}\label{eq:conjugate-canonical}
 \dd\Psi=(x-H_{\rho p}\tau)\,\dd p-H_{\rho\rho}\tau\,\dd\rho.
\end{equation}
For a Galilean fluid of particle mass one, $j=\rho v$ and $p=v$,
with $v$ the imaginary-time velocity. Then
$H_{\rho p}=v$ and $-H_{\rho\rho}=c_s^2/\rho$, where $c_s$ is the
local sound speed. In the acoustic density coordinate
$\dd Q=(c_s/\rho)\,\dd\rho$, with $Q(0)=0$, denote the
Galilean potential by $\Psi_{\rm Gal}$. Then
\eqref{eq:conjugate-canonical} gives
\begin{equation}\label{eq:ll-potential-bridge}
 \dd\Psi_{\rm Gal}=(x-v\tau)\,\dd v+c_s\tau\,\dd Q.
\end{equation}
This is equivalent to Eq.~(26) of Ref.~\cite{khanikati-abanov-hydro},
up to the potential shift explained in Sec.~\ref{sec:boundary-data}.
Its equation has weight $s^{-1}=K/\pi$,
with $K=\pi\rho/c_s$; the constant factor $1/\pi$ drops out.

\section{The emptiness constraint as boundary data}\label{sec:boundary-data}

We now formulate the EFP as a boundary-value problem for the
hodograph equations derived in Sec.~\ref{sec:hodograph} and
expressed in Bethe-sea coordinates in Sec.~\ref{sec:one-Q}.
The emptiness constraint $\rho(x,0)=0$ on $|x|<R$, together with
reflection symmetries and the uniform background at infinity,
must now be expressed as boundary conditions for $\Phi(B,\chi)$.
The Bethe density $\rho(B,\chi)$ obeys the same linear equation,
but its boundary values describe the local fluid states. We explain
these two sets of boundary data below, then expand the potential
in separated modes.

\subsection{Boundary conditions on the strip}

\begin{figure}[!htbp]
\centering
\definecolor{xxzempty}{HTML}{0072B2}
\definecolor{xxzsaturated}{HTML}{D55E00}
\definecolor{xxzemptyfill}{HTML}{E2F1F9}
\definecolor{xxzsaturatedfill}{HTML}{F5C6A8}
\definecolor{xxzliquidfill}{HTML}{F0F0F0}
\definecolor{xxzaxis}{HTML}{009E73}
\resizebox{\textwidth}{!}{%
\begin{tikzpicture}[x=1cm,y=1cm,>=Latex,font=\small,
 emptyedge/.style={xxzempty,line width=1.8pt},
 fulledge/.style={xxzsaturated,dashed,line width=1.8pt},
 axispart/.style={xxzaxis,line width=1.8pt},
 slicepart/.style={violet!85!black,line width=1.8pt}]
% Physical lower-right quadrant; the curves indicate topology only.
\node[font=\bfseries] at (2.35,5.15) {Physical spacetime};
\node at (2.35,4.72) {$x\geq0,\quad\tau\leq0$};
\fill[xxzliquidfill] (0,0) rectangle (5,4);
\fill[xxzemptyfill] (0,4)--(2.3,4)
 .. controls (1.7,3.85) and (.15,2.7) .. (0,1.5)--cycle;
\fill[xxzsaturatedfill] (2.3,4)
 .. controls (2.5,2.35) and (3.55,2.45) .. (3.7,4)--cycle;
\draw[->] (-.15,4)--(5.35,4) node[right] {$x$};
\draw[->] (0,-.15)--(0,4.45) node[above] {$\tau$};
\draw[emptyedge] (0,1.5)
 .. controls (.15,2.7) and (1.7,3.85) .. (2.3,4);
\draw[fulledge] (2.3,4)
 .. controls (2.5,2.35) and (3.55,2.45) .. (3.7,4);
\draw[axispart] (0,0)--(0,1.5);
\draw[slicepart] (3.7,4)--(5,4);
\draw[xxzempty,dashed] (0,4)--(2.3,4);
\draw[xxzsaturated,dashed] (2.3,4)--(3.7,4);
\node[xxzempty] at (.65,3.45) {$\rho=0$};
\node[xxzsaturated] at (3.05,3.55) {$\rho=1$};
\node at (2.25,1.1) {liquid: $0<\rho<1$};
\node[left] at (0,4) {$0$};
\node[left] at (0,1.5) {$\tau_c$};
\node[above=3pt] at (2.3,4) {$R$};
\node[above=3pt] at (3.7,4) {$aR$};
\node[xxzaxis,rotate=90] at (-.42,.7) {$x=0$};
\node[violet!85!black,below=5pt] at (4.4,4) {$\tau=0$};
\fill (2.3,4) circle (2.2pt);
\draw[->,gray] (4.3,.75)--(4.85,.2);
\node[gray,align=center] at (4.25,2.0) {spacetime\\infinity};
% Corresponding strip.
\node[font=\Large] at (6.3,2.25) {$\Longleftrightarrow$};
\begin{scope}[xshift=8cm]
\node[font=\bfseries] at (2.55,5.15) {Hodograph strip};
\node at (2.55,4.72) {$B>0,\quad0<\chi<\gamma$};
\fill[xxzliquidfill] (0,0) rectangle (5,4);
\draw[->] (0,0)--(5.45,0) node[right] {$B$};
\draw[->] (0,0)--(0,4.45) node[above] {$\chi$};
\draw[emptyedge] (0,0)--(0,2);
\draw[fulledge] (0,2)--(0,4);
\draw[axispart] (0,0)--(5,0);
\draw[slicepart] (0,4)--(5,4);
\node[left] at (0,0) {$0$};
\node[left] at (0,2) {$\gamma/2$};
\node[left] at (0,4) {$\gamma$};
\fill (0,2) circle (2.2pt);
\node[anchor=west,align=left] at (.35,2)
 {$(R,0)$ contact\\$p\to\infty$};
\node[xxzempty,anchor=west] at (.25,.8) {$\rho=0,\quad\Phi=0$};
\node[xxzsaturated,anchor=west] at (.25,3.15) {$\rho=1,\quad\Phi=R$};
\node[violet!85!black,above,align=center] at (2.6,4.04)
 {$\rho_\chi=\phi_\chi=0$};
\node[xxzaxis,below=6pt,align=center] at (2.2,0)
 {$p=0,\quad\phi=0$};
\draw[->,gray] (4.5,2)--(5.25,2);
\node[gray,above] at (4.65,2.05) {$B\to\infty$};
\node at (3.1,.45) {$\nabla\!\cdot(s(B)\nabla\Phi)=0$};
\end{scope}
\end{tikzpicture}%
}
\caption{Schematic map of the liquid region for the half-filled EFP
boundary-value problem to the hodograph strip. Thick blue solid and orange
dashed lines mark the empty--liquid and saturated--liquid interfaces;
green and violet mark liquid portions of the symmetry axis and
observation slice. The
interfaces meet at $(R,0)$, corresponding to $(B,\chi)=(0,\gamma/2)$ and
$p\to\infty$, while their outer endpoints map to $(0,0)$ and
$(0,\gamma)$. Along $\chi=0$ one has $p=0$ and $\phi=0$; along
$\chi=\gamma$ the reflection conditions give $\rho_\chi=\phi_\chi=0$.
Here $\phi=\Phi/R$. The curves are schematic; only the liquid region is mapped.}
\label{fig:xxz-spacetime-strip}
\end{figure}
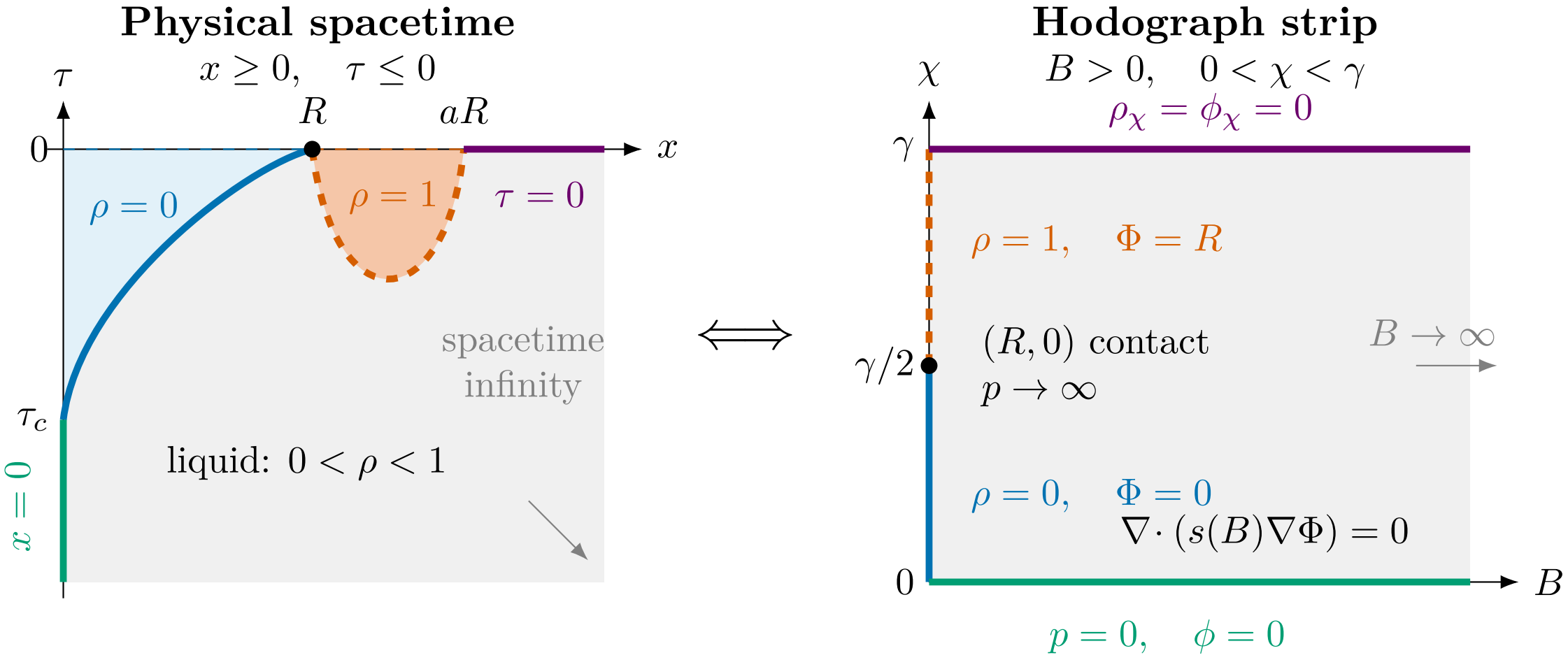

Reflection symmetry reduces the problem to $x\geq0$, $\tau\leq0$.
We assume that the instanton has the arrangement of empty, saturated,
and liquid regions shown in the physical-spacetime panel of
Fig.~\ref{fig:xxz-spacetime-strip}. The frozen boundaries constructed
in Sec.~\ref{sec:frozen} are consistent with this assumed arrangement.
The other panel shows the corresponding strip $B>0$, $0<\chi<\gamma$.
Appendix~\ref{app:global} discusses the
conditions under which the strip covers the states
$0<\rho<1$, $p>0$.

\paragraph*{Empty and saturated boundaries: $\rho=0,1$.}
At fixed $0<\chi<\gamma/2$, shrinking the Bethe sea gives
$\rho\to0$ as $B\to0$. The particle--hole reflection established
in Appendices~\ref{app:cont} and~\ref{app:reflection-explicit} reads
\[
 \rho(B,\gamma-\chi)=1-\rho(B,\chi),\qquad
 p(B,\gamma-\chi)=p(B,\chi).
\]
It therefore gives $\rho\to1$ for $\gamma/2<\chi<\gamma$.
The two parts of $B=0$ describe the empty and saturated states,
respectively. Both have zero current, but the current--momentum
relation degenerates at a frozen edge, so the limiting momentum
need not vanish.

\paragraph*{Potential jump at the contact.}
The contact point $(x,\tau)=(R,0)$, where the two frozen interfaces
meet, has hodograph coordinates $(B,\chi)=(0,\gamma/2)$.
Thus approaching this point along either frozen interface corresponds
to $B=0$, $\chi\to\gamma/2$, and $p\to\infty$.
In the empty region, $\rho=j=0$, so the height field $u$
is constant. We choose its additive constant so that $u=0$ there.
In the saturated region, $u_x=-1$ and $u_\tau=0$, so $u+x$ is
constant. Assuming continuity of $u$ at $(R,0)$ fixes this constant
to $R$, giving $u+x=R$ throughout the saturated region.
Using $H_p=j$, the definition \eqref{eq:hodograph-potential-u}
reads $\Phi=u+\rho x-\tau j$. Its limiting values at the two
frozen boundaries are therefore
\begin{equation}\label{eq:contact-jump}
 \left.\Phi\right|_{\rho=0}=0,\qquad
 \left.\Phi\right|_{\rho=1}=R.
\end{equation}
Thus the imposed interval half-length $R$ becomes the jump of the
hodograph potential.
We normalize both potentials by the imposed half-length $R$,\footnote{For
comparison with the EFP convention of Ref.~\cite{khanikati-abanov-hydro},
the Galilean potential in \eqref{eq:ll-potential-bridge} is related to
the potential $\mathcal W$ used there by
$\mathcal W=\Psi_{\rm Gal}-Rv+\mathrm{const}$.
The shift accounts for its convention $\mathcal W_v=x-R-v\tau$.}
\[
 \phi(B,\chi)=\Phi(B,\chi)/R,\qquad
 \psi(B,\chi)=\Psi(B,\chi)/R.
\]
The relations \eqref{eq:eta-def} retain their form:
$\psi_\chi=s\phi_B$ and $\psi_B=-s\phi_\chi$.
The normalized potential and density then have the same step behavior
on the left boundary,
\begin{equation}\label{eq:step-boundary}
 \begin{array}{rcl}
 B=0,\quad0<\chi<\gamma/2&:&\rho=\phi=0,\\
 B=0,\quad\gamma/2<\chi<\gamma&:&\rho=\phi=1.
 \end{array}
\end{equation}
\paragraph*{Spatial symmetry axis: $x=0$.}
Spatial reflection requires zero current, and hence $p=0$, on
the liquid part of this axis. In the assumed geometry this liquid
adjoins the empty region. We associate it with the zero-momentum
edge $\chi=0$, whose states have $0<\rho<1/2$.
The Bethe reference $p(B,0)=0$ gives $p_B=0$ there; the stream
relation $p_B=-s\rho_\chi$ then gives $\rho_\chi(B,0)=0$.
Spatial reflection also gives $H(\rho,p)=H(\rho,-p)$, so
$H_{\rho p}(\rho,0)=0$. Along this edge $x=p=0$ and $\dd p=0$,
so \eqref{eq:hodograph} implies $\dd\Phi=0$. Its value at the
empty boundary fixes the constant: $\phi(B,0)=0$.

\paragraph*{Observation slice: $\tau=0$.}
Time reflection requires $p=0$ on the regular liquid part of this
slice. In the assumed geometry this outer liquid adjoins the
saturated region. We associate it with the particle--hole-related
edge $\chi=\gamma$, whose states have $1/2<\rho<1$.
Particle--hole reflection gives
$p(B,\gamma)=p(B,0)=0$; hence $p_B=0$ and
$\rho_\chi(B,\gamma)=0$. At $\tau=0$, the potential differential
\eqref{eq:hodograph} reduces to $\dd\Phi=x\,\dd\rho$, and therefore
\[
 R\phi_\chi(B,\gamma)=\Phi_\chi(B,\gamma)
 =x\rho_\chi(B,\gamma)=0.
\]
Thus the potential is fixed on the spatial symmetry edge, while
its normal derivative vanishes on the observation-slice edge.
The zero-momentum condition applies to these liquid portions;
it does not require the limiting momentum to vanish in the
frozen regions.

\paragraph*{Uniform background at spacetime infinity.}
Far from the imposed interval in space or imaginary time, the
fluid returns to $\rho=1/2$ and $p=0$. These background values
correspond to the end $B\to\infty$ of the strip, where we select
bounded solutions. The density has a
mode independent of $\chi$, with amplitude $1/2$ fixed by the mean
of the boundary step. The condition $\phi(B,0)=0$ excludes this
mode from the potential. The bounds on $s(B)$ given in
Appendix~\ref{app:global} ensure that the remaining bounded modes
decay. The stream relation $p_\chi=s\rho_B$, with $p(B,0)=0$,
then gives $p\to0$ as well. Thus
\[
 \rho(B,\chi)\to\frac12,\qquad p(B,\chi)\to0,\qquad
 \phi(B,\chi)\to0
 \qquad(B\to\infty).
\]
The momentum limit follows from the density solution and is not
an independent boundary condition.

Collecting the conditions on the finite strip edges, with $\Theta$
the Heaviside step function, gives
\begin{equation}\label{eq:bcs}
 \begin{gathered}
 \rho(0,\chi)=\phi(0,\chi)=\Theta(\chi-\gamma/2),\\
 \rho_\chi(B,0)=\rho_\chi(B,\gamma)=0,\\
 \phi(B,0)=0,\qquad\phi_\chi(B,\gamma)=0.
 \end{gathered}
\end{equation}
The step is understood away from its discontinuity at
$\chi=\gamma/2$. The density has Neumann conditions on both
horizontal edges, while the potential has a Dirichlet condition
at $\chi=0$ and a Neumann condition at $\chi=\gamma$.

\paragraph*{Conjugate potential.}
We fix the additive constant of the conjugate potential by
$\psi(B,\gamma)=0$. This is allowed because
$\psi_B=-s\phi_\chi=0$ along that edge. With this constant fixed,
we write $\psi(\chi)\equiv\psi(0,\chi)$ for the boundary value
used in the intercepts in Sec.~\ref{sec:main-results}.
For finite magnetization,
the same weighted Laplace equations hold, but their boundary data
change as described in Appendix~\ref{app:finite-density}.

\subsection{Separated modes and boundary derivatives}

We expand $\phi$, subject to \eqref{eq:bcs}, in separated modes.
The condition $\phi(B,0)=0$ selects sine modes $\sin(k\chi)$,
while $\phi_\chi(B,\gamma)=0$ requires $\cos(k\gamma)=0$.
The allowed wave numbers and the expansion are therefore
\begin{equation}\label{eq:phi-series}
 \kappa_n=\frac{(2n+1)\pi}{2\gamma},\qquad
 \phi(B,\chi)=\sum_{n=0}^\infty
 b_n T_{\kappa_n}(B)\sin(\kappa_n\chi),
\end{equation}
where the width-dependent factor $T_k(B)$ obeys the separated
equation \eqref{eq:general-radial} obtained in
Sec.~\ref{sec:one-Q}. We select its decaying solution and normalize
its value at $B=0$ to one:
\begin{equation}\label{eq:radial}
 (sT_k')'-k^2sT_k=0,\qquad T_k(0)=1,\quad T_k(\infty)=0,
 \qquad k>0.
\end{equation}
Primes denote derivatives with respect to $B$. Because $T_k(0)=1$,
the amplitudes $b_n$ are directly the sine-series coefficients of
the boundary step in \eqref{eq:step-boundary}. Orthogonality on
$0<\chi<\gamma$ gives
\begin{equation}\label{eq:bn}
 \begin{aligned}
 b_n&=\frac2\gamma\int_{\gamma/2}^\gamma
 \sin(\kappa_n\chi)\,\dd\chi\\
 &=\frac2{\gamma\kappa_n}\cos(\kappa_n\gamma/2)
 =\frac{4}{(2n+1)\pi}\cos\frac{(2n+1)\pi}{4}.
 \end{aligned}
\end{equation}
These amplitudes are fixed by the boundary data. The remaining
model dependence enters through the functions $T_k$.

We next reconstruct the conjugate potential $\psi$ from these
modes. For a single mode $\phi_k=T_k(B)\sin(k\chi)$, integrating
the relation $\psi_\chi=s\phi_B$ gives
\begin{equation}\label{eq:eta-mode}
 \psi_k(B,\chi)=-\frac{s(B)T_k'(B)}k\cos(k\chi),
\end{equation}
up to a function of $B$. Equation~\eqref{eq:radial} makes the displayed
expression obey $\psi_B=-s\phi_\chi$, so that additional function
must be constant. For $k=\kappa_n$ the displayed mode vanishes at
$\chi=\gamma$, as required by our choice of constant. Summing with
the amplitudes $b_n$ and taking the liquid-side boundary limit gives
\begin{equation}\label{eq:dn-general}
 \psi(0,\chi)=-s(0)\sum_{n=0}^\infty
 \frac{b_n T_{\kappa_n}'(0)}{\kappa_n}\cos(\kappa_n\chi).
\end{equation}
The series is understood as the limit of the summed expansion at
$B>0$. To obtain its $\chi$ derivative, we first differentiate the
expansion at positive $B$ and only then take $B\to0^+$ at fixed
$\chi\ne\gamma/2$. At the contact itself, $\psi$ diverges
logarithmically. In this limiting sense,
$\psi_\chi(0,\chi)=s(0)\phi_B(0,\chi)$ gives the inward derivative
needed for the interface construction.

Equation~\eqref{eq:dn-general} expresses the boundary function through
the slopes $T_{\kappa_n}'(0)$. Section~\ref{sec:xxz-response} obtains
them from the XXZ scattering kernel.

\section{Boundary response from XXZ scattering}\label{sec:xxz-response}

The radial functions $T_k(B)$ determine the full hodograph potential
$\phi(B,\chi)$ through \eqref{eq:phi-series}. For the frozen interfaces
and the leading EFP rate, the required information about this solution
is contained in the conjugate boundary value $\psi(0,\chi)$.
We call the map $\phi(0,\chi)\mapsto\psi(0,\chi)$ from the imposed
boundary values to those of the conjugate potential the
\emph{boundary response}, with the other strip boundary conditions
and the normalization $\psi(0,\gamma)=0$ fixed. The relation
$\psi_\chi(0,\chi)=s(0)\phi_B(0,\chi)$ shows how this response
encodes the inward normal derivative. The slopes $T_k'(0)$ specify
the map mode by mode through \eqref{eq:dn-general}.
Our goal in this section is to obtain these slopes and the resulting
boundary function from XXZ scattering, using the auxiliary-kernel
method of Ref.~\cite{khanikati-abanov-hydro}.

\subsection{Boundary slopes from dressing}

In the free-fermion case, $\K=0$ and $s(B)=\pi$, so the normalized
decaying solution is $T_k(B)=e^{-kB}$ and its boundary slope is $-k$.
Interactions make the dressed charge depend on the sea width and
thereby modify this decay. We derive the slope for general $k>0$;
the EFP modes then use $k=\kappa_n$.

We introduce auxiliary oscillatory solutions of the same differential
operator. Since its coefficient $s(B)$ is independent of the sea
center, we can construct these functions using dressing on a
centered real Bethe interval, as defined in
Sec.~\ref{sec:bethe-dressing}. Let $\omega>0$ be the continuous wave
number of these auxiliary functions, distinct from the strip wave
number $k$. We dress the bare sine and cosine and evaluate them at
the right endpoint:
\begin{equation*}
 \begin{aligned}
 C_\omega(B)&=[\D_B\cos(\omega\,\cdot)](B),\\
 S_\omega(B)&=[\D_B\sin(\omega\,\cdot)](B).
 \end{aligned}
\end{equation*}
Without scattering, these are simply $\cos(\omega B)$ and
$\sin(\omega B)$. In the presence of scattering, changing
the width $B$ changes both the bare waves at the endpoints
and their dressing by the occupied rapidities. The calculation in
Appendix~\ref{app:dressed-waves} gives
\begin{equation*}
 \left(\frac{C_\omega}{Z}\right)'
 =-\omega\frac{S_\omega}{Z},\qquad
 (ZS_\omega)'=\omega ZC_\omega.
\end{equation*}
Combining these relations and using $s=\pi/Z^2$, we find that
$y_\omega(B)=Z(B)S_\omega(B)/\omega$ satisfies
\begin{equation*}
 (sy_\omega')'+\omega^2sy_\omega=0,\qquad
 y_\omega(0)=0,\quad y_\omega'(0)=1.
\end{equation*}
The normalization follows from dressing tending to the identity
as $B\to0^+$. This is the oscillatory counterpart of the radial
equation \eqref{eq:radial}, with $k^2$ replaced by $-\omega^2$.
The functions $y_\omega$ have zero boundary value, whereas
$T_k(0)=1$. Their role is to provide a complete family for analyzing
the decaying solution.

An additional dressing identity supplies the completeness relation.
Define the Fourier transform of the scattering kernel $\K$ in
\eqref{eq:bare} by
\[
 \widehat\K(\omega)=\int_{\mathbb R}
 e^{\ii\omega t}\K(t)\,\dd t.
\]
The dressed sine functions satisfy
\begin{equation*}
 \delta(B-B')=\frac{2}{\pi}\int_0^\infty
 [1+\widehat\K(\omega)]
 S_\omega(B)S_\omega(B')\,\dd\omega.
\end{equation*}
This is the analogue of Fourier sine completeness for the dressed
waves; its proof is given in Appendix~\ref{app:operator}.
The factor $1+\widehat\K(\omega)$ is the Fourier transform
of the identity-plus-scattering operator whose inverse defines
dressing. Although the individual dressed waves depend
nontrivially on the sea width, their spectral weight is given
directly by the Fourier transform of the bare scattering
kernel.

We first compute the weighted overlap of $T_k$ with each auxiliary
wave $y_\omega$. Multiply the radial equation \eqref{eq:radial} by
$y_\omega$ and the equation for $y_\omega$ by $T_k$, subtract, and
integrate over $0<B<\infty$. Integration by parts reduces the
derivative terms to boundary values, giving
\[
 \int_0^\infty s(B)T_k(B)y_\omega(B)\,\dd B
 =\frac{\pi}{\omega^2+k^2}.
\]
Next we relate the boundary slope to the weighted squared norm of
$T_k$. Differentiate the radial equation with respect to $k^2$,
holding $s(B)$ fixed. Multiply the differentiated equation by $T_k$
and the original equation by $\partial T_k/\partial(k^2)$.
Subtracting and integrating over $B$ in the same way gives
\[
 \frac{\dd}{\dd(k^2)}[-\pi T_k'(0)]
 =\int_0^\infty s(B)T_k(B)^2\,\dd B.
\]
Completeness evaluates this norm from the known overlaps, expressing
the derivative of the slope through $\widehat\K$. Integrating in
$k^2$, with the constant fixed by $T_k'(0)\to0$ as $k\to0^+$,
and transforming back to real rapidities gives
\begin{equation}\label{eq:slope}
 -T_k'(0)=k\left[1+
 \int_{-\infty}^{\infty}\K(t)e^{-k|t|}\,\dd t\right],
 \qquad k>0.
\end{equation}
Here $t$ is a real rapidity difference. The boundary slope is thus determined directly by the bare scattering kernel, without requiring the dressed charge or the radial solution at finite $B$.
Appendix~\ref{app:slope-extraction} derives the two relations above
in Eqs.~\eqref{eq:w1} and~\eqref{eq:w2}, evaluates the norm, and
establishes the small-$k$ limit.

\subsection{Explicit boundary response}

We now apply the boundary response obtained above to the EFP step
\eqref{eq:step-boundary}. Inserting $s(0)=\pi$ and the slopes
\eqref{eq:slope} into \eqref{eq:dn-general}, with the amplitudes $b_n$
and wave numbers $\kappa_n$ of \eqref{eq:phi-series}--\eqref{eq:bn},
gives the conjugate potential on the frozen edge:
\begin{equation}\label{eq:eta-sum}
 \psi(0,\chi)=\pi\sum_{n\ge0}b_n\cos(\kappa_n\chi)
 \left[1+\int_{\mathbb R}\K(t)e^{-\kappa_n|t|}\,\dd t\right].
\end{equation}
This expression separates into a direct contribution and a scattering
correction. Both can be written in terms of the same exponentially
damped mode sum,
\begin{equation}\label{eq:F-series}
 F_t(\chi)=\pi\sum_{n\geq0}b_n
 e^{-\kappa_n|t|}\cos(\kappa_n\chi).
\end{equation}
For $t\ne0$ this series converges absolutely. At $t=0$ we use its
limit as $|t|\to0^+$, away from the contact
$\chi=\gamma/2$, consistently with the boundary limits of
Sec.~\ref{sec:boundary-data}.

Set
\[
 q=\frac\pi{2\gamma}.
\]
Then $\kappa_n=(2n+1)q$. Substituting the coefficients $b_n$ from
\eqref{eq:bn} and using the product-to-sum identity gives
\begin{equation*}
 F_t=2\sum_{\substack{m>0\\m\ {\rm odd}}}\frac{e^{-mq|t|}}m
 [\cos m(q\chi+\pi/4)+\cos m(q\chi-\pi/4)].
\end{equation*}
For $t\ne0$, apply
$\sum_{\substack{m>0\\m\ {\rm odd}}}z^m/m=
\operatorname{arctanh}z$ with
$z=e^{-q|t|+\ii(q\chi\pm\pi/4)}$ and take the real parts. This yields
\begin{equation}\label{eq:F-closed}
 F_t(\chi)=\frac12\log
 \frac{[\cosh(qt)+\cos(q\chi+\pi/4)]
       [\cosh(qt)+\cos(q\chi-\pi/4)]}
      {[\cosh(qt)-\cos(q\chi+\pi/4)]
       [\cosh(qt)-\cos(q\chi-\pi/4)]}.
\end{equation}
The logarithm is real for $t\ne0$. The notation $F_0$ below denotes
its limiting value away from the contact. The scattering terms can
be summed under the integral: at fixed $0<\gamma<\pi$, boundedness
of the kernel gives
$\int_{\mathbb R}|\K(t)|e^{-\kappa_n|t|}\,\dd t=O(\kappa_n^{-1})$,
so $b_n=O(\kappa_n^{-1})$ makes the integrated series absolutely
convergent. Only the direct term $F_0$ requires the boundary limit
specified above. The response to the EFP boundary data is therefore
\begin{equation}\label{eq:eta-final}
 \psi(\chi)\equiv\psi(0,\chi)
 =F_0(\chi)+\int_{-\infty}^\infty\K(t)F_t(\chi)\,\dd t.
\end{equation}
Thus the mode sum has been reduced to a single explicit integral.\footnote{%
The integral in \eqref{eq:eta-final} can also be evaluated in terms
of Barnes double-gamma functions; we retain the integral representation
for the analysis below.}
Since $F_t(\gamma)=0$, this expression satisfies the normalization
$\psi(0,\gamma)=0$. At the contact point $(B,\chi)=(0,\gamma/2)$,
corresponding to $(x,\tau)=(R,0)$, the direct term
$F_0$ diverges logarithmically. The scattering correction remains
finite: the logarithmic singularity of $F_t(\gamma/2)$ at $t=0$ is
integrable against the regular XXZ kernel.

\section{Frozen--liquid interfaces}\label{sec:frozen}

We now determine the empty--liquid and saturated--liquid interfaces.
Derivatives of the boundary function
$\psi(\chi)\equiv\psi(0,\chi)$ from Sec.~\ref{sec:xxz-response}
supply the tangent intercepts, while the limiting hydrodynamic
characteristic velocities fix the tangent directions.
We work in the quadrant $x\geq0$, $\tau\leq0$; spatial and temporal
reflection give the remaining parts. We assume smooth matching of
the liquid solution to each frozen region away from contacts and cusps.

\subsection{Frozen interfaces from the boundary response}

On $B=0$, label the empty branch $0<\chi<\gamma/2$ by $\alpha=0$
and the saturated branch $\gamma/2<\chi<\gamma$ by $\alpha=1$.
We parametrize each branch by its limiting momentum $p>0$, writing
$\chi=\chi_\alpha(p)$.

Along either frozen edge, $\dd\rho=0$. Defining
$u_\alpha(p)=H_{\rho p}(\alpha,p)$, the differential of the conjugate
potential in \eqref{eq:hodograph} reduces to
\[
 \dd\Psi=(x-u_\alpha(p)\tau)\,\dd p.
\]
Dividing by $R$ and using $\Psi_p=\Phi_\rho$, we define
\begin{equation}\label{eq:boundary-support}
 Y_\alpha(p):=\frac{\dd}{\dd p}\psi(0,\chi_\alpha(p))
 =\left.\phi_\rho\right|_{\rho=\alpha}
 =\frac{\phi_B}{\rho_B}
 =\frac{\psi_\chi}{p_\chi},\qquad\alpha=0,1.
\end{equation}
The ratios are evaluated at $(B,\chi)=(0,\chi_\alpha(p))$ from
the liquid side. Since $\rho$ and $\phi$ are constant along each
branch, $\rho_\chi=\phi_\chi=0$ and
$p_B=-s\rho_\chi=0$. Varying $B$ therefore holds $p$ fixed to first
order. The relations $p_\chi=s\rho_B$ and $\psi_\chi=s\phi_B$ then
give the ratios in \eqref{eq:boundary-support}, provided
$\rho_B\ne0$, equivalently $p_\chi\ne0$.

\begin{figure}[!htbp]
 \centering
 \includegraphics[width=0.88\linewidth]{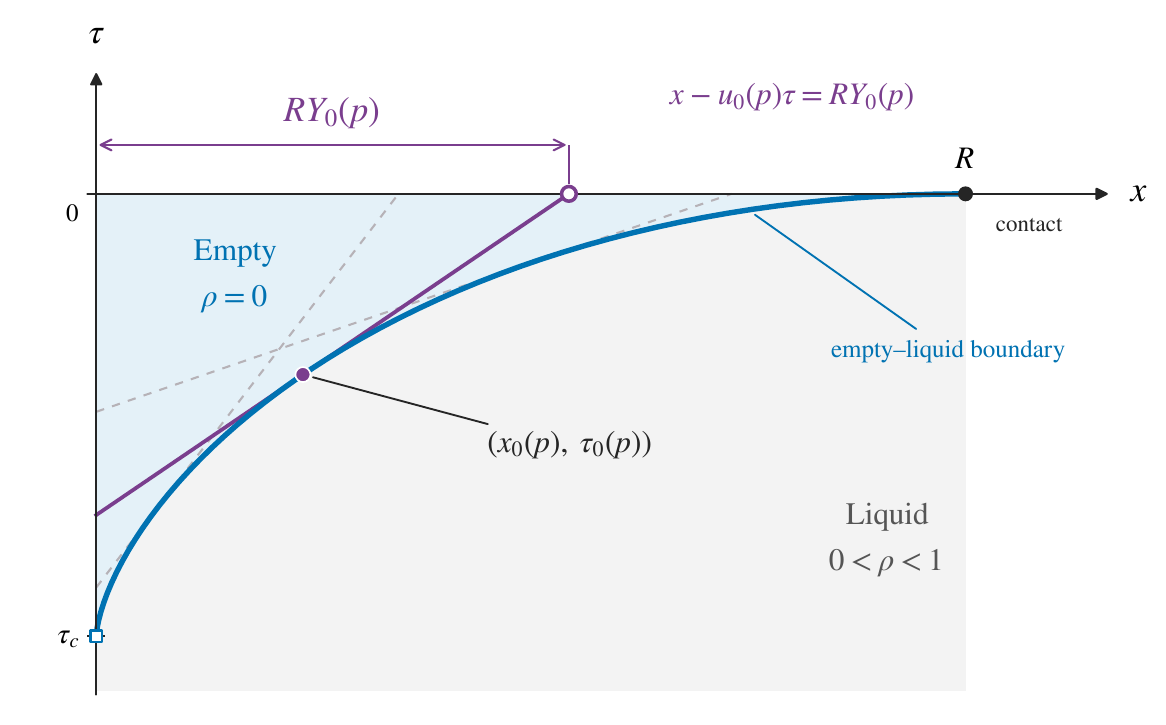}
 \caption{Tangent construction for the empty--liquid interface,
 illustrated at $\gamma=\pi/3$. The purple line touches the blue
 boundary at $(x_0(p),\tau_0(p))$ and meets $\tau=0$ at the open
 circle $x=RY_0(p)$. Its direction is $\dd x/\dd\tau=u_0(p)=J\sinh p$;
 the highlighted tangent has $p=1.1$. Gray dashed lines show neighboring
 tangents, whose envelope is the boundary. The black circle marks the
 contact $(R,0)$ and the square the closing point $(0,\tau_c)$.
 Uniform shading distinguishes the empty and liquid regions.
 The same construction applies to the saturated--liquid interface.}
 \label{fig:intercept-construction}
\end{figure}

The boundary point labeled by $p$ lies on the line
\begin{equation}\label{eq:edge-tangent}
    x-u_\alpha(p)\tau=RY_\alpha(p).
\end{equation}
Its intercept at $\tau=0$ is $RY_\alpha(p)$, as in
Sec.~\ref{sec:main-results}. Figure~\ref{fig:intercept-construction}
illustrates the intercept and the point of tangency for the empty
boundary.

To locate the boundary point on its tangent line, we take the
liquid-side limit of the time reconstruction
$\tau=-\Phi_p/H_{pp}$ in \eqref{eq:hodo-reconstruction}.
The potential $\Phi$ is constant along each frozen edge, and
$H_p=j=0$ there for every finite $p$. Hence both $\Phi_p$ and
$H_{pp}$ vanish at the edge.

Here smooth matching means that the potential and Hamiltonian
derivatives used below have regular one-sided limits and that
differentiation with respect to $p$ commutes with these limits.
It does not require bounded spacetime gradients of the density.
Primes on functions of $p$ denote derivatives with respect to $p$. For
$u_\alpha'(p)=H_{\rho pp}(\alpha,p)\ne0$, expanding numerator and
denominator to first order in $\rho-\alpha$ gives
\[
 \tau_\alpha(p)
 =-\lim_{\rho\to\alpha}\frac{\Phi_p}{H_{pp}}
 =-\frac{\Phi_{\rho p}(\alpha,p)}{H_{\rho pp}(\alpha,p)}.
\]
Since $\Phi_{\rho p}(\alpha,p)=RY_\alpha'(p)$, combining this limit
with \eqref{eq:edge-tangent} determines the interface:
\begin{equation}\label{eq:general-envelope}
 \frac{\tau_\alpha(p)}R=-\frac{Y_\alpha'(p)}{u_\alpha'(p)},\qquad
 \frac{x_\alpha(p)}R=Y_\alpha(p)
 -\frac{u_\alpha(p)}{u_\alpha'(p)}Y_\alpha'(p).
\end{equation}
Differentiating \eqref{eq:edge-tangent} along this curve and using
$u_\alpha'\tau_\alpha+RY_\alpha'=0$ yields
\[
 x_\alpha'(p)=u_\alpha(p)\tau_\alpha'(p).
\]
Thus the line has the tangent direction $\dd x/\dd\tau=u_\alpha$
at a regular point. The curve is the envelope of the line family,
as in the Galilean construction of
Ref.~\cite{khanikati-abanov-hydro}. The velocity interpretation also
follows from $H_{pp}\to0$ and
$-H_{\rho\rho}=s^2H_{pp}\to0$, since $s(0)=\pi$: the two liquid
characteristic velocities merge to $H_{\rho p}=u_\alpha$ at the edge.

The formulas extend parametrically to cusp limits; smooth matching is
used away from those points. For the spacetime reconstruction, see
Sec.~\ref{sec:bulk-map}.
Related envelope constructions give the empty--liquid boundaries of
polytropic EFP instantons~\cite{yeh2022polytropic,abanovgangardt2025}.
The tangent method likewise constructs arctic curves as envelopes of
lines, both in the six-vertex model~\cite{colomosportiello2016} and in
imaginary-time XXZ evolution from a domain-wall
state~\cite[Sec.~3.3.2]{stephan2022domainwall}. In those problems the
lines are obtained from a boundary-path construction; here they follow
from limiting hydrodynamic characteristics.

\subsection{The empty--liquid interface}

We now evaluate the two quantities specifying the empty-edge tangents
in Fig.~\ref{fig:intercept-construction}: the intercept $RY_0(p)$ and
the direction $u_0(p)$. To obtain $Y_0$ from the boundary function
$\psi(\chi)$, we first relate $\chi$ to $p$ on the empty branch
$B=0$, $0<\chi<\gamma/2$.

At fixed $\chi$ away from the contact, dressing tends to the identity
as the occupied interval shrinks. The leading density is therefore
the interval width $2B$ times the bare density of states
$a_1(\ii\chi)$: $\rho(B,\chi)=2B a_1(\ii\chi)+O(B^2)$. Thus
\begin{equation}\label{eq:rho-vac}
 \rho_B(0,\chi)=2a_1(\ii\chi)
 =\frac{2\sin\gamma}{\pi(\cos2\chi-\cos\gamma)}.
\end{equation}
With $s(0)=\pi$, the stream relation $p_\chi=\pi\rho_B$ and the
reference $p(0,0)=0$ give
\begin{equation}\label{eq:p-vac}
 p(\chi)=\log\frac{\sin(\gamma/2+\chi)}
 {\sin(\gamma/2-\chi)},\qquad
 \tan\chi=\tan(\gamma/2)\tanh(p/2).
\end{equation}
This relation is strictly increasing: $p=0$ at $\chi=0$, and
$p\to\infty$ as $\chi\to(\gamma/2)^-$. It lets us label each
point of the interface by its limiting momentum. Write the inverse
relation as $\chi=\delta(p)$, and denote its derivative by $d(p)$:
\begin{equation}\label{eq:delta-frozen}
 \delta(p)=\arctan\!\left(\tan\frac\gamma2\tanh\frac p2\right),
 \qquad
 d(p):=\delta'(p)=\frac{\cos2\delta(p)-\cos\gamma}{2\sin\gamma}.
\end{equation}
On the empty edge, $\chi_0(p)=\delta(p)$, so
\eqref{eq:boundary-support} gives $Y_0(p)=d(p)\psi_\chi(\delta(p))$.
To evaluate this derivative, we use the cosine transform of
$\partial_\chi F_t$ in the boundary response
\eqref{eq:eta-final}.\footnote{%
The identity used, valid for $0<\chi<\gamma/2$, is
\[
 \partial_\chi F_t(\chi)=\int_0^\infty\dd\omega\,
 \frac{\tanh(\gamma\omega)}{\cosh(\gamma\omega/2)}
 \sinh(\omega\chi)\cos(\omega t).
\]
For $t>0$, closing the corresponding Fourier contour in the upper
half-plane picks up the poles $\omega=\ii\kappa_n$ and reproduces
the derivative of the damped series \eqref{eq:F-series}.
Evenness in $t$ and continuity of the convergent Fourier integral
as $t\to0$ give the remaining cases.}
The direct term contributes a unit Fourier weight, while the
scattering integral contributes $\widehat\K(\omega)$. Hence
\[
 \psi_\chi(\chi)=\int_0^\infty\dd\omega\,
 [1+\widehat\K(\omega)]
 \frac{\tanh(\gamma\omega)}{\cosh(\gamma\omega/2)}
 \sinh(\omega\chi),\qquad 0<\chi<\gamma/2.
\]
For the XXZ kernel \eqref{eq:bare}, the Fourier transform defined
in Sec.~\ref{sec:xxz-response} is
\[
 \widehat\K(\omega)
 =\frac{\sinh[(\pi-2\gamma)\omega/2]}{\sinh(\pi\omega/2)}.
\]
Substituting this expression, setting $\chi=\delta(p)$, and
multiplying by $d(p)$ gives the intercept function
\begin{equation}\label{eq:main-support}
 Y_0(p)=\frac{\cos[2\delta(p)]-\cos\gamma}{\sin\gamma}
 \int_0^\infty\dd\omega\,
 \frac{\sinh[(\pi-\gamma)\omega/2]}{\sinh(\pi\omega/2)}
 \tanh(\gamma\omega)\sinh[\omega\delta(p)].
\end{equation}
For finite $p>0$, one has $\delta(p)<\gamma/2$, and the integrand
decays exponentially as $\omega\to\infty$. Differentiation with
respect to $p$ preserves this convergence, so the same integral
also determines $Y_0'(p)$ needed for the envelope.

The other ingredient is the tangent direction. In the same
zero-density limit, the characteristic velocity reduces to the
continued single-particle velocity. Let $v_0(z)$ be its real-time
value. Taking the ratio of the bare energy and momentum derivatives
with respect to rapidity $z$, then continuing to $z=\ii\chi$, gives
\begin{equation}
 \begin{aligned}
 v_0(z)&=\frac{\varepsilon_0'(z)}{2\pi a_1(z)}
 =J\sin\gamma\frac{\sinh2z}{\cosh2z-\cos\gamma},\\
 u_0(\chi)&=\left.H_{\rho p}\right|_{\rho=0}
 =-\ii v_0(\ii\chi)
 =J\sin\gamma\frac{\sin2\chi}{\cos2\chi-\cos\gamma}.
 \end{aligned}
\end{equation}
Expressing this velocity in terms of $p$ with \eqref{eq:p-vac} gives
\begin{equation}\label{eq:u-p}
 u_0(p)=J\sinh p.
\end{equation}
At fixed canonical momentum $p$, the tangent direction is independent
of anisotropy. The dependence of the interface shape on $\gamma$
remains in $Y_0(p)$.

Substituting the velocity \eqref{eq:u-p} into the general envelope formula \eqref{eq:general-envelope} gives
\begin{equation}\label{eq:frozen}
 \frac{\tau_0(p)}R=-\frac{Y_0'(p)}{J\cosh p},
 \qquad \frac{x_0(p)}R=Y_0(p)-Y_0'(p)\tanh p,
 \quad p>0.
\end{equation}
Together with \eqref{eq:main-support}, these expressions give an
explicit parametrization of the empty--liquid boundary. The limits
$p\to0^+$ and $p\to\infty$ are evaluated after the saturated
boundary has been constructed.

\begin{figure}[!t]
 \centering
 \includegraphics[width=\linewidth]{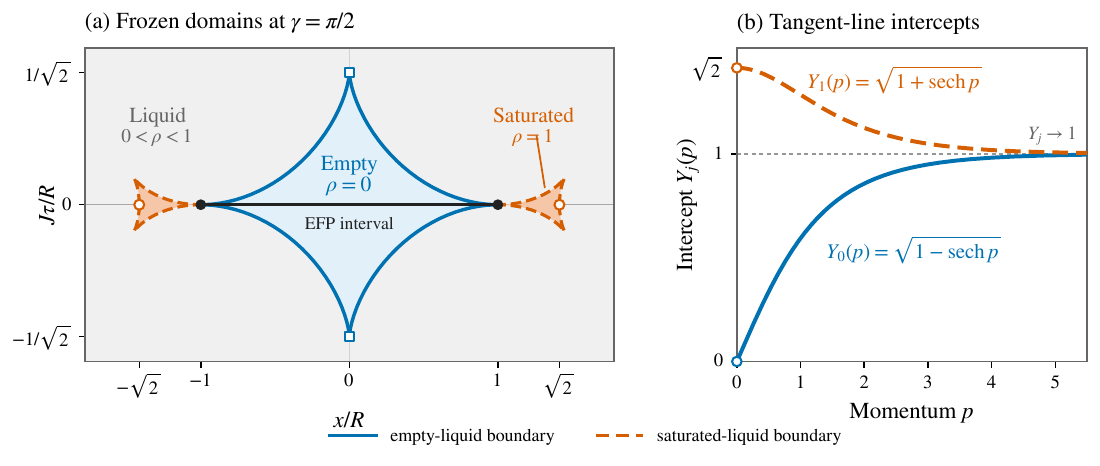}
 \caption{Known free-fermion interfaces~\cite{pallister2025},
 recovered here at $\gamma=\pi/2$.
 (a) The two interface parametrizations and their spatial and time
 reflections. Filled circles mark the contacts $x/R=\pm1$, open circles
 the observation-slice endpoints $x/R=\pm\sqrt2$, and squares the
 closing points of the empty region, $J\tau/R=\pm1/\sqrt2$.
 The saturated parametrization retains its overhangs and cusps,
 without smoothing. The uniform liquid shading labels the phase,
 not its density. (b) The intercepts of the tangent-line families
 $x/R\mp\sinh p\,(J\tau/R)=Y_{0,1}(p)$.}
 \label{fig:free-fermion}
\end{figure}

\subsection{The saturated--liquid interface}\label{sec:saturated-interface}

The same construction applies near saturation, where the liquid
contains a dilute gas of holes. Particle--hole reflection relates its limiting state
variables to those at the empty edge. The saturated edge is $B=0$,
$\gamma/2<\chi<\gamma$, where $\rho=\phi=1$. The reflection
recalled in Sec.~\ref{sec:boundary-data} and derived in
Appendices~\ref{app:cont} and~\ref{app:reflection-explicit} gives
\begin{equation}\label{eq:frozen-ph}
 \rho(B,\gamma-\delta)=1-\rho(B,\delta),\qquad
 p(B,\gamma-\delta)=p(B,\delta),
 \qquad 0<\delta<\gamma/2.
\end{equation}
Thus the same momentum parameter labels both branches. On the
saturated edge, $\chi_1(p)=\gamma-\delta(p)$ and
$\chi_1'(p)=-d(p)$: increasing $p$ moves from the outer endpoint
$\chi=\gamma$ at $p=0$ toward the contact at $p\to\infty$.

Increasing $B$ from zero at fixed $\chi$ enters the liquid. At the
saturated edge the density decreases, so its normal derivative
$\rho_B$ has the opposite sign to that at the empty edge. Reflection
and the stream relation give
\begin{equation}\label{eq:sat-normal}
 \rho_B(0,\gamma-\delta)=-\rho_B(0,\delta),\qquad
 p_\chi(0,\gamma-\delta)=-\frac1{d(p)}.
\end{equation}
The definition $Y_1(p)=\dd\psi(\chi_1(p))/\dd p$ in
\eqref{eq:boundary-support} then gives the saturated tangent intercept,
\begin{equation}\label{eq:sat-support}
    Y_1(p)=-d(p)\psi_\chi(\gamma-\delta(p)).
\end{equation}
We evaluate the same EFP response \eqref{eq:eta-final} on the upper
half of the strip, using \eqref{eq:F-closed} to compute its
derivatives. The Fourier integral used for the empty edge is
restricted to $0<\chi<\gamma/2$.
For the envelope we also need $Y_1'(p)$. Applying the chain rule
and using $d'=-(\sin2\delta/\sin\gamma)d$ gives
\begin{equation}\label{eq:sat-support-deriv}
 Y_1'(p)=d(p)^2\psi_{\chi\chi}(\gamma-\delta(p))
 +\frac{\sin[2\delta(p)]}{\sin\gamma}\,d(p)\,
 \psi_\chi(\gamma-\delta(p)).
\end{equation}

The tangent direction follows from the symmetry of the zero-field
XXZ Hamiltonian. Spin reversal combined with spatial reflection sends
$\rho\mapsto1-\rho$ while leaving $p$ unchanged, so
$H(1-\rho,p)=H(\rho,p)$ up to a constant. Differentiating with
respect to $\rho$ and $p$ gives
\begin{equation}\label{eq:sat-velocity}
 u_1(p):=\left.H_{\rho p}\right|_{\rho=1}
 =-\left.H_{\rho p}\right|_{\rho=0}
 =-J\sinh p.
\end{equation}
Thus the characteristic directions for holes next to saturation and
particles next to emptiness are reversed. This symmetry relates local
states; the EFP boundary conditions determining $\psi$ are not
particle--hole invariant, so the two interfaces need not be mirror
images.

Substituting $u_1=-J\sinh p$ and $u_1'=-J\cosh p$ into the
envelope formula \eqref{eq:general-envelope} gives
\begin{equation}\label{eq:sat-frozen}
 \frac{\tau_1(p)}R=\frac{Y_1'(p)}{J\cosh p},
 \qquad \frac{x_1(p)}R=Y_1(p)-Y_1'(p)\tanh p,
 \quad p>0.
\end{equation}
Inside the saturated region, the density is fixed at $\rho=1$ and
the particle current vanishes, but the canonical momentum can vary.
Since the current vanishes for every finite $p$ at saturation, the density
and current no longer determine the momentum. We instead determine it by continuing the canonical equations into the frozen region.
Continuing the canonical equation \eqref{eq:hydro} into this region
gives $\partial_xH_\rho=H_{\rho p}p_x=u_1(p)p_x$, and hence
$p_\tau+u_1(p)p_x=0$. Thus $p$ is constant along straight
characteristics. Matching them to the interface fixes their
intercepts through \eqref{eq:edge-tangent}, giving
$x+J\sinh p\,\tau=RY_1(p)$. This is the tangent construction
illustrated for the empty boundary in Fig.~\ref{fig:intercept-construction}.
The intersections with $\tau=0$ give the parametric relation
$x=RY_1(p)$.

\begin{figure}[!t]
 \centering
 \includegraphics[width=\linewidth]{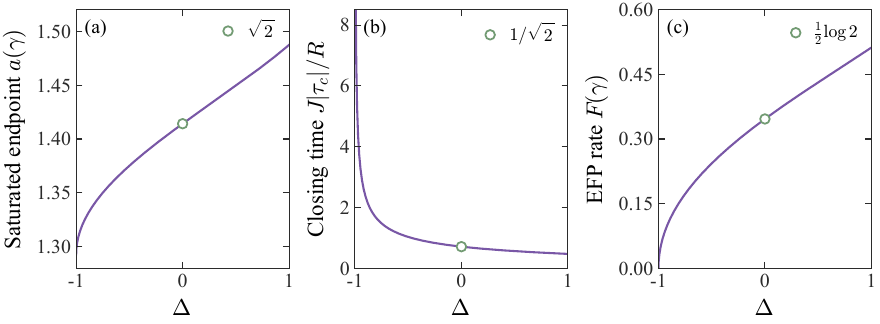}
 \caption{Geometric observables and EFP rate versus anisotropy
 $\Delta=\cos\gamma$. (a) Saturated endpoint $a(\gamma)=x_1(0)/R$ from
 \eqref{eq:sat-a-integral}. (b) Closing-time magnitude
 $J|\tau_c|/R=Y_0'(0)$ from \eqref{eq:main-support}. (c) Leading EFP
 rate $\F(\gamma)$, labeled $F(\gamma)$ on the axis, from
 \eqref{eq:F-standard} and defined by
 $-\log P_{\mathrm{EFP}}(2R)=4R^2\F(\gamma)+o(R^2)$.
 Purple curves show numerical evaluations and green circles mark the
 exact free-fermion values at $\Delta=0$.}
 \label{fig:geometry}
\end{figure}

\subsection{Endpoints and a free-fermion check}

We now extract the endpoints of both curves from the limits
$p\to0^+$ and $p\to\infty$, and check their geometry against the
known free-fermion solution.

At $p=0$, understood as a limit from $p>0$, $\delta(0)=0$ and
$d(0)=\tfrac12\tan(\gamma/2)$. The empty intercept vanishes,
$Y_0(0)=0$, so \eqref{eq:frozen} gives the lower closing point
\[
 (x_0(0),\tau_0(0))=(0,\tau_c),\qquad
 \tau_c=-\frac RJY_0'(0).
\]
Here $\tau_c<0$ is the time at which the empty boundary reaches the
spatial symmetry axis; time reflection gives the upper closing point.

For the saturated edge, differentiate the conjugacy relation
$\psi_\chi=s(B)\phi_B$ with respect to $\chi$. Since
$\phi_\chi(B,\gamma)=0$ for every $B$, its $B$ derivative also
vanishes, giving
$\psi_{\chi\chi}(0,\gamma)=s(0)\phi_{B\chi}(0,\gamma)=0$.
Together with $\delta''(0)=0$, \eqref{eq:sat-support-deriv} gives
$Y_1'(0)=0$. The envelope \eqref{eq:sat-frozen} therefore ends on
$\tau=0$, at
\begin{equation}\label{eq:sat-outer}
 (x_1(0),\tau_1(0))=(a(\gamma)R,0),\qquad
 a(\gamma)=Y_1(0)=-\frac12\tan\frac\gamma2\,\psi_\chi(\gamma).
\end{equation}
This is the outer endpoint on the observation slice, not necessarily
the largest $x$ reached by the saturated boundary at other times.
When $a>1$, the right saturated interval on that slice is
$R<x<aR$, of width $R(a-1)$. Its endpoint is determined by the
liquid response rather than imposed by the EFP constraint.
To evaluate $a(\gamma)$, we differentiate the boundary response
\eqref{eq:eta-final} at $\chi=\gamma$, using the explicit function
\eqref{eq:F-closed}. This gives
\begin{equation}\label{eq:sat-a-integral}
 a(\gamma)=\sqrt2\,q\tan\frac\gamma2
 \left[1+\frac12\int_{-\infty}^\infty\K(t)
 \frac{\cosh(q|t|)}{\cosh^2(q|t|)-1/2}\,\dd t\right],
 \qquad q=\frac\pi{2\gamma}.
\end{equation}

At the opposite end, $p\to\infty$, the saturated branch approaches
the contact point $(R,0)$, or $(B,\chi)=(0,\gamma/2)$ in the
hodograph strip. The asymptotics are
\begin{equation}\label{eq:sat-contact}
 \psi\bigl(\gamma-\delta(p)\bigr)=p+2\F(\gamma)+o(1),
 \qquad Y_1(p)\longrightarrow1,\quad Y_1'(p)\longrightarrow0.
\end{equation}
The identification of the finite term as $2\F(\gamma)$ is
established by the action calculation in Sec.~\ref{sec:contact-action}.
The empty branch likewise has $Y_0\to1$ and $Y_0'\to0$.
These derivative limits follow by differentiating the response
integral after subtracting its logarithmic contact term, not by
differentiating an unspecified $o(1)$ remainder. Substitution into
\eqref{eq:frozen} and \eqref{eq:sat-frozen} gives the same contact
point for both curves. The momentum diverges there while the
position remains finite.

At the free-fermion point $\gamma=\pi/2$, the kernel vanishes and
\begin{equation}\label{eq:ff-both-supports}
 Y_0(p)=\sqrt2\sin\delta(p)=\sqrt{1-\operatorname{sech}p},\qquad
 Y_1(p)=\sqrt2\cos\delta(p)=\sqrt{1+\operatorname{sech}p}.
\end{equation}
These intercept functions reproduce the half-filled EFP limit of
Ref.~\cite{pallister2025}, whose interval length is $2R$ in our
notation; its Eqs.~(25)--(26) give the corresponding two interfaces.
Hence $\tau_c=-R/(\sqrt2J)$ and $a=\sqrt2$; the saturated
intervals on $\tau=0$ are $R<|x|<\sqrt2R$. These results check
the velocity signs and endpoint normalization of the interface
construction.

The saturated boundary also illustrates why a parametric description
is useful. Set $z=\operatorname{sech}p$, with $0<z<1$. Then
\begin{equation}\label{eq:ff-saturated-cusp}
 \frac{x_1}{R}=\frac12(2-z)(1+z)^{3/2},\qquad
 \frac{J\tau_1}{R}=-\frac12z^2\sqrt{1-z}.
\end{equation}
Both derivatives with respect to $z$ vanish at $z=4/5$, or
$p=\log2$, giving a cusp at
$(x_1/R,J\tau_1/R)=(81/(25\sqrt5),-8/(25\sqrt5))$.
Its spatial coordinate satisfies $81/(25\sqrt5)>\sqrt2=a$:
the boundary extends beyond its observation-slice endpoint, as seen
in Fig.~\ref{fig:free-fermion}(a).
For some negative times a horizontal time slice meets this curve
twice. The parametrization retains both arcs and the cusp, whereas
a single-valued $x(\tau)$ would not. Smooth liquid-side matching
applies away from the cusp. Figure~\ref{fig:free-fermion}(b) shows
the corresponding tangent intercepts.

Finally, Fig.~\ref{fig:geometry} shows how the saturated endpoint,
the closing time of the empty region, and the leading EFP rate vary
with anisotropy. The macroscopic limit $R\to\infty$ is taken
first at fixed $-1<\Delta<1$, as specified in Sec.~\ref{sec:problem}.
Taking $\gamma\to\pi^-$, or $\Delta\to-1^+$, afterwards
in \eqref{eq:sat-a-integral} gives
$a(\gamma)\to2-1/\sqrt2$.\footnote{%
To resolve the cancellation in \eqref{eq:sat-a-integral}, set
$\epsilon=\pi-\gamma$ and use
$\int_{\mathbb R}\K(t)\,\dd t=-1+2\epsilon/\pi$.
Subtracting the value $2$ at $t=0$ from the function multiplying
$\K(t)$ leaves a convergent limiting integral:
\[
 \lim_{\gamma\to\pi^-}a(\gamma)
 =\frac{\sqrt2}{\pi}\left[2+
 \int_0^\infty\frac{2-2\cosh(t/2)/\cosh t}{\sinh^2t}\,\dd t\right]
 =2-\frac1{\sqrt2}.
\]
Integration by parts gives the integral as
$\pi\sqrt2-\pi/2-2$.}
Thus the saturated interval on each side of the observation slice
has limiting width $1-1/\sqrt2$ in units of $R$. The closing-time magnitude
diverges and the leading rate $\F(\gamma)$ tends to zero.

\section{Instanton action and emptiness probability}\label{sec:contact-action}

In Sec.~\ref{sec:frozen}, derivatives of the boundary function $\psi$
determined the frozen interfaces. We now use the same function to
compute the instanton action and hence the leading EFP exponent.
Varying the imposed interval length reduces the action calculation
to boundary data on the observation slice. We first express the rate
through the finite part of $\psi-p$ at the contact point
$(x,\tau)=(R,0)$, or $(B,\chi)=(0,\gamma/2)$ in hodograph
coordinates, and then evaluate it to recover the
EFP rate \eqref{eq:summary-rate}.

\subsection{Action variation and the EFP rate}

Let $\mathcal I_{\rm EFP}(R)$ denote the action
\eqref{eq:canonical-action} evaluated on the instanton for a given $R$.
To find this function, we first compute its derivative with respect
to $R$, keeping $J$, $\gamma$, and the background fixed. As usual in
Hamiltonian mechanics, when the fields obey the equations of motion
(on shell), the variation of the action reduces to a boundary integral.
This reduction was used for the EFP action in Ref.~\cite{abanov2005}.

Consider first the action $\mathcal I_-$ in the lower half-plane
$\tau<0$. Its variation is a boundary integral at the observation
time $\tau=0$, with the familiar $p\,\delta q$ form
\[
 \delta\mathcal I_-
 =\int_{\mathbb R}p(x,0)\,\delta u(x,0)\,\dd x,
 \qquad p(x,0)\equiv p(x,0^-).
\]
Here the height field $u$ plays the role of the coordinate $q$,
and its conjugate momentum $p$ is evaluated just below the observation
slice. We assume that contributions at infinity vanish and that
matching the liquid and frozen regions, including their singular
contact points, leaves no additional boundary terms; see
Appendix~\ref{app:physical} for details.

To evaluate this integral, choose $u=0$ on the imposed empty interval.
In the saturated segment to its right, $R<x<x_*=a(\gamma)R$,
the density is one, so $\rho=-u_x=1$ gives $u(x,0)=R-x$.
Increasing $R$ by $\delta R$ therefore changes $u$ by $\delta R$
at fixed $x$ in this segment. The empty interval contributes nothing
because $\delta u=0$, and the outer liquid contributes nothing
because $p=0$.

The right saturated segment therefore contributes
$\delta R\int_R^{x_*}p\,\dd x$. Spatial reflection reverses
both $p$ and $\delta u$, giving an equal contribution on the left.
Time reflection gives $p(x,0^+)=-p(x,0^-)$, while the orientation
of the boundary term also reverses, so the upper half contributes
the same amount as the lower half. These two factors of two give
\begin{equation}\label{eq:action-var}
 \frac{\dd \mathcal I_{\rm EFP}}{\dd R}=4\int_R^{x_*}p(x,0)\,\dd x,
 \qquad \mathcal I_{\rm EFP}(R)=4R^2\F(\gamma).
\end{equation}
Here $\F(\gamma)$ is the leading EFP rate defined in
Eq.~\eqref{eq:problem-rate}.
The quadratic scaling follows from the dispersionless rescaling at
fixed background described in Sec.~\ref{sec:problem}. We identify
$-\log P_{\rm EFP}=\mathcal I_{\rm EFP}+o(R^2)$ without differentiating the
uncontrolled remainder. This argument uses the physical normalization
of $p$, not just the linear equation for $\phi$.

The tangent characteristics of Sec.~\ref{sec:saturated-interface}
give $x=RY_1(p)$ on the saturated observation slice. We assume this profile
is single-valued, with $p$ decreasing from infinity at $x=R$ to zero
at $x=x_*$. Changing variables from $x$ to $p$, then integrating
by parts with the contact value $Y_1(\infty)=1$ subtracted, gives
\[
 \int_R^{x_*}p\,\dd x
 =-R\int_0^\infty pY_1'(p)\,\dd p
 =R\int_0^\infty[Y_1(p)-1]\,\dd p,
\]
provided $p[Y_1(p)-1]\to0$ at the contact; the outer endpoint term
vanishes because $p=0$ there. For the explicit response
\eqref{eq:eta-final}, at fixed $0<\gamma<\pi$, one has
$Y_1(p)-1=O(e^{-p})$, so the integration-by-parts endpoint term
vanishes and the remaining integral converges.\footnote{%
Write $\epsilon=\chi_1(p)-\gamma/2$. Equation~\eqref{eq:p-vac}
and reflection give $\epsilon=O(e^{-p})$ and
$\dd\epsilon/\dd p=O(e^{-p})$. After subtracting the common
logarithm in $\psi$ and $p$, the derivative of their difference
with respect to $\epsilon$ remains bounded as $\epsilon\to0^+$;
this follows by differentiating \eqref{eq:eta-final} with
\eqref{eq:F-closed}. The singular part of the differentiated
scattering integrand is proportional to
$\epsilon/(t^2+\epsilon^2)$, whose integral against the bounded
XXZ kernel remains bounded. Thus
$Y_1-1=\dd(\psi-p)/\dd p=O(e^{-p})$.}
Since \eqref{eq:action-var} gives
$\dd\mathcal I_{\rm EFP}/\dd R=8R\F(\gamma)$ at fixed $\gamma$,
comparison with its boundary integral yields
\begin{equation}\label{eq:F-Y1}
 \F(\gamma)=\frac12\int_0^\infty[Y_1(p)-1]\,\dd p.
\end{equation}
Geometrically, the integrand is the distance from $x=R$ to the tangent line's
intersection with $\tau=0$, divided by $R$.

Finally, $Y_1=\dd\psi(0,\chi_1(p))/\dd p$. At the outer end,
$p=0$, $\chi_1(0)=\gamma$, and our normalization gives $\psi=0$.
The integral therefore reduces to the finite contact limit
\begin{equation}\label{eq:F-limit}
 \F=\frac12\lim_{p\to\infty}
 [\psi(0,\chi_1(p))-p]
 =\frac12\lim_{\chi\to(\gamma/2)^+}
 [\psi(0,\chi)-p(0,\chi)],
\end{equation}
when this limit exists. It is taken along the saturated edge $B=0$,
$\chi>\gamma/2$, toward $(B,\chi)=(0,\gamma/2)$, corresponding to
$(R,0)$ in spacetime. The boundary step shared by $\phi$ and $\rho$
in \eqref{eq:step-boundary} produces a common logarithmic divergence
in $\psi$ and $p$, whose cancellation we evaluate next.

\subsection{Evaluation of the contact limit}

We evaluate \eqref{eq:F-limit} by inserting the explicit boundary
response \eqref{eq:eta-final} in the form
\[
 \psi(0,\chi)-p(0,\chi)
 =\bigl[F_0(\chi)-p(0,\chi)\bigr]
 +\int_{-\infty}^{\infty}\K(t)F_t(\chi)\,\dd t.
\]
Set $\chi=\gamma/2+\epsilon$ with $\epsilon\to0^+$.
Particle--hole reflection of \eqref{eq:p-vac} gives
\[
 p(0,\gamma/2+\epsilon)
 =\log\frac{\sin(\gamma-\epsilon)}{\sin\epsilon}.
\]
From \eqref{eq:F-closed} and the expression above, with
$q=\pi/(2\gamma)$, we obtain
\[
 F_0(\gamma/2+\epsilon)=\log\frac{2}{q\epsilon}+o(1),\qquad
 p(0,\gamma/2+\epsilon)=\log\frac{\sin\gamma}{\epsilon}+o(1).
\]
The common $-\log\epsilon$ divergence cancels when the two expressions
are subtracted at the same $\epsilon$, leaving
\begin{equation}
 \lim_{\epsilon\to0^+}
 [F_0(\gamma/2+\epsilon)-p(0,\gamma/2+\epsilon)]
 =\log\frac{4\gamma}{\pi\sin\gamma}.
\end{equation}

For the scattering contribution, \eqref{eq:F-closed} gives, at $t\ne0$,
\begin{equation}
 F_t(\gamma/2)
 =\frac12\log\frac{\cosh(q|t|)+1}{\cosh(q|t|)-1}
 =\log\coth\frac{\pi|t|}{4\gamma}.
\end{equation}
Its singularity at $t=0$ is logarithmic, hence integrable against
the XXZ kernel at fixed $\gamma$. The same integrable logarithmic
bound holds for sufficiently small $\epsilon$, so the contact limit
can be taken under the scattering integral. Combining the two
contributions yields
\begin{equation}\label{eq:F-K}
 \F(\gamma)
 =\frac12\log\frac{4\gamma}{\pi\sin\gamma}
 +\frac12\int_{-\infty}^\infty\K(t)
 \log\coth\frac{\pi|t|}{4\gamma}\,\dd t.
\end{equation}
Here $\K(t)$ is the XXZ scattering kernel defined in
Eq.~\eqref{eq:bare}.

Equation~\eqref{eq:F-K} completes the hydrodynamic evaluation of the
rate. It is instructive to rewrite it in an equivalent Fourier form
for comparison with the previously known result~\cite{kitanine2002,korepin2003}.
The transformation, derived in Appendix~\ref{app:checks}, gives
\begin{equation}\label{eq:tanh-rate}
    \F(\gamma)=\frac12\int_0^\infty\frac{\dd\omega}{\omega}[1+\widehat\K(\omega)][\tanh(\gamma\omega)-\tanh(\gamma\omega/2)].
\end{equation}
Substituting the Fourier transform of the XXZ kernel and setting
$u=\pi\omega/2$ yields the explicit expression
\begin{equation}\label{eq:F-standard}
    \F(\gamma)=\int_0^\infty\frac{\dd u}{u}\frac{\sinh[(1-\nu)u]\sinh(\nu u)}{\sinh u\cosh(2\nu u)},\qquad \nu=\frac{\gamma}{\pi}.
\end{equation}
Together with the action normalization \eqref{eq:action-var}, this
reproduces the result quoted in \eqref{eq:summary-rate}.

The special values $\F(\pi/2)=\tfrac12\log2$ and
$\F(\pi/3)=3\log2-\tfrac32\log3$ check the normalization.
The first follows by substituting the free-fermion intercept \eqref{eq:ff-both-supports} into the action formula \eqref{eq:F-Y1}, while the second agrees with the large-interval limit of the exact finite-string product at $\Delta=1/2$ presented in Ref.~\cite{kitanine2002half}.

\section[Density and current profiles of the hydrodynamic instanton]{Density and current profiles\\of the hydrodynamic instanton}\label{sec:bulk-reconstruct}

The EFP rate and frozen interfaces follow from the boundary data at
$B=0$. To reconstruct the liquid density and current, we also need the fields
inside the strip and the spacetime position of each local state.
We first obtain $\rho(B,\chi)$ and $\phi(B,\chi)$ from their mode
expansions, then use the potential derivatives and dressed
characteristic velocities to determine $x,\tau$. This gives the
hydrodynamic prediction for the macroscopic density profile
$\rho_{\rm mac}$ defined in \eqref{eq:problem-profile}.
The same density modes also determine the Euclidean current.

\subsection{Density modes and dressed endpoint velocities}

The potential $\phi=\Phi/R$ is given by the sine expansion
\eqref{eq:phi-series} once the full radial functions $T_k(B)$ are
known. For the density, Neumann conditions at $\chi=0,\gamma$
select cosine modes with wave numbers $n\pi/\gamma$, $n=0,1,\ldots$.
The boundary step at $\chi=\gamma/2$ in \eqref{eq:step-boundary}
has vanishing coefficients for all nonconstant even harmonics, leaving
\begin{equation}\label{eq:bulk-density-series}
 \rho(B,\chi)=\frac12-\frac2\pi
 \sum_{m=0}^\infty\frac{(-1)^m}{2m+1}
 T_{k_m}(B)\cos(k_m\chi),\qquad
 k_m=\frac{(2m+1)\pi}{\gamma}.
\end{equation}
The constant mode supplies the half-filled background. The different
boundary conditions for $\rho$ and $\phi$ select different wave
numbers, but both use the normalized decaying solution of the same
radial equation \eqref{eq:radial}. Its values $T_k(0)=1$ and
$T_k(\infty)=0$ reproduce the density step at $B=0$ and the uniform
background at $B\to\infty$. Appendix~\ref{app:radial-full}
constructs these functions directly from dressing. The stream
relations \eqref{eq:stream} then give the momentum, with reference
$p(B,0)=0$:
\[
 p(B,\chi)=s(B)\int_0^\chi\rho_B(B,\chi')\,\dd\chi'.
\]

The reconstruction \eqref{eq:hodo-reconstruction} requires
$H_{\rho p}$ and $H_{pp}$ at finite current. We obtain them by
continuing the Bethe-energy identities \eqref{eq:real-energy-hessian}
to imaginary time.

Recall the bare momentum $k_0$, with $k_0'(z)=2\pi a_1(z)$, and
the bare energy $\varepsilon_0(z)$ from \eqref{eq:bethe-energy}.
The bare real-time velocity is $\varepsilon_0'/k_0'$.
For a finite sea, the velocities $v_\pm$ in
\eqref{eq:real-endpoint-velocities} are obtained by dressing each
derivative separately before taking their ratio at the endpoints.

With $t=-\ii\tau$ and sea center $C=\ii\chi$, the Euclidean characteristic
velocities are $c_\pm=-\ii v_\pm$, associated with
$Q_\pm$. On the regular lower half-strip, $0<\chi<\gamma/2$, they are
\begin{equation}\label{eq:char-velocities}
 c_\pm(B,\chi)=-\ii\,
 \frac{[\D_B\,\varepsilon_0'(\cdot+\ii\chi)](\pm B)}
 {[\D_B\,k_0'(\cdot+\ii\chi)](\pm B)}.
\end{equation}
Here $\D_B$ acts on the centered interval $[-B,B]$.
At fixed $0<\chi<\gamma/2$, dressing tends to the identity as
$B\to0^+$, and the expression reduces to the bare Euclidean
velocity used in Sec.~\ref{sec:frozen}.

Continuing \eqref{eq:real-energy-hessian} with
$H(\rho,p)=-\mathcal E_{\rm rel}(\rho,\ii p)$ gives
\begin{equation}\label{eq:char-H}
 H_{\rho p}=\frac{c_++c_-}{2},\qquad
 sH_{pp}=\frac{c_--c_+}{2\ii}.
\end{equation}
These relations supply the derivatives needed for reconstruction
without an explicit expression for $H(\rho,p)$.
The corresponding real-time identification of fluid
characteristics with excitation velocities at the sea endpoints is
developed in Ref.~\cite{ruggiero2020}.

For the rest of the strip we use the same contour continuation as
for the density, including its pole and induced dressing
contributions (Appendix~\ref{app:cont}). Particle--hole reflection then gives
$c_\pm(B,\gamma-\chi)=-c_\mp(B,\chi)$.
In particular, a direct evaluation of shifted sources on an upper straight contour
does not in general reproduce these continued velocities.
Appendix~\ref{app:figure-methods} evaluates them through derivatives
of the continued density in the numerical reconstruction.

\begin{figure}[!t]
 \centering
 \includegraphics[width=\linewidth]{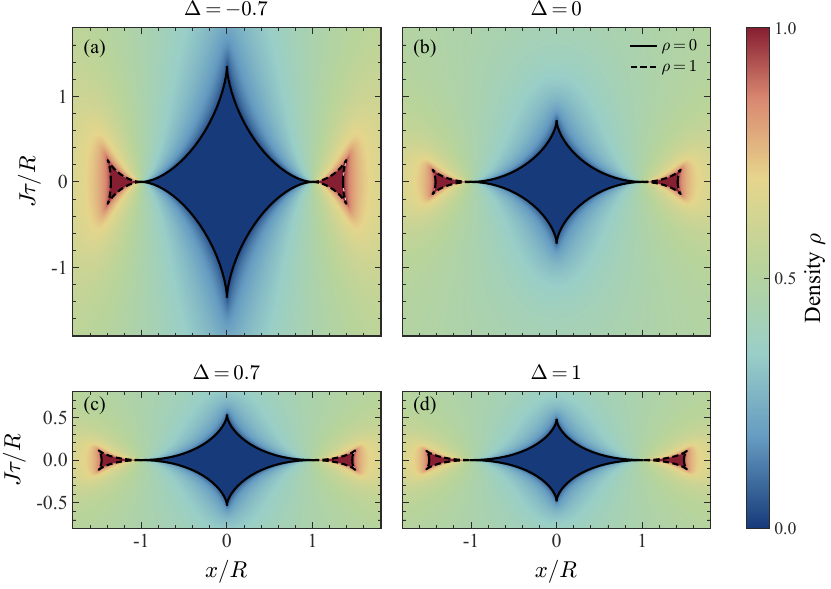}
 \caption{Hydrodynamic prediction for the macroscopic density around an
 empty segment of length $2R$ in the zero-field XXZ ground state.
 Panels (a)--(c) show $\Delta=-0.7,0,0.7$; panel (d) shows the
 isotropic limit $\Delta\to1$, evaluated with the rational kernel
 described in Appendix~\ref{app:figure-methods}.
 Panel (b) recovers the known free-fermion
 profile~\cite{pallister2025}.
 The plotted coordinates are $x/R$ and $J\tau/R$, with
 $J\tau/R=(J/v_F)\theta$ for the scaled time
 $\theta=v_F\tau/R$ of Sec.~\ref{sec:problem}.
 Colors give the particle density. The liquid density is displayed on
 the strip grid mapped into spacetime by \eqref{eq:bulk-parametric}.
 The frozen densities are assigned from the interface envelopes.
 Solid and dashed curves mark the empty--liquid and saturated--liquid
 boundaries from \eqref{eq:frozen} and \eqref{eq:sat-frozen}, with
 their isotropic limits used in (d). Numerical methods and convergence
 checks are given in Appendix~\ref{app:figure-methods}.}
 \label{fig:spacetime_densities}
\end{figure}

\subsection{Position and time from the potential}\label{sec:bulk-map}

We now apply the characteristic reconstruction
\eqref{eq:characteristic-reconstruction} to the local Bethe states.
The endpoint variations \eqref{eq:density-endpoint-matching} and
\eqref{eq:canonical-endpoint-matching} give
$\partial_{Q_\pm}p=\mp\ii s\,\partial_{Q_\pm}\rho$.
Together with \eqref{eq:char-H}, this implies
$\partial_{Q_\pm}j=c_\pm\partial_{Q_\pm}\rho$, identifying the sea
endpoints $Q_\pm$ with the characteristic coordinates of
Sec.~\ref{sec:hodograph-potential}. With $\Phi=R\phi$, the general
reconstruction becomes
\[
 \frac{x-c_\pm\tau}{R}
 =\frac{\partial_{Q_\pm}\phi}{\partial_{Q_\pm}\rho}.
\]
Each endpoint derivative holds the other endpoint fixed.
Since $Q_\pm=\pm B+\ii\chi$, we have
$-2\partial_{Q_-}=\partial_B+\ii\partial_\chi$.
The reconstruction therefore takes the compact form
\begin{equation}\label{eq:bulk-parametric}
 \boxed{\frac{x}{R}-c_-(B,\chi)\frac{\tau}{R}
 =\frac{\phi_B+\ii\phi_\chi}{\rho_B+\ii\rho_\chi}.}
\end{equation}
All derivatives on the right are evaluated at the same strip point
$(B,\chi)$. We work where $\rho_B^2+\rho_\chi^2>0$, so the
denominator and the state-coordinate Jacobian \eqref{eq:jacobian}
are nonzero. The $Q_+$ equation is the complex conjugate because
$c_+=\overline{c_-}$. Thus one complex equation determines both
real coordinates: its imaginary part fixes $\tau$, and its real
part then fixes $x$. This is possible throughout the liquid patch
with $\operatorname{Im}c_-=sH_{pp}>0$.

Equation~\eqref{eq:bulk-parametric} therefore reconstructs the instanton
through analytically continued quasiparticle characteristics. In real
time, the two sea edges evolve with the dressed velocities $v_\pm$
in \eqref{eq:real-endpoint-hydro}; their Euclidean counterparts are
$c_\pm=-\ii v_\pm$. In the liquid these velocities are complex and state dependent,
so this reconstruction does not describe motion along fixed straight
quasiparticle trajectories.
Complex saddle momenta also provide strip coordinates for free-fermion
domain-wall evolution~\cite[Appendix~C]{dubail2017inhomogeneous}.

The current requires no additional mode expansion. The bare-energy
relation $\varepsilon_0=-\pi J\sin\gamma\,a_1$ gives
$\varepsilon^{\rm dr}_\pm=-\pi J\sin\gamma\,\varrho_\pm$.
The continued current identity \eqref{eq:current-energy-endpoints}
then reads $j=-\ii Z(\varepsilon^{\rm dr}_+-\varepsilon^{\rm dr}_-)/(2\pi)$,
while \eqref{eq:density-endpoint-matching} gives
$\rho_\chi=\ii Z(\varrho_+-\varrho_-)$.
Consequently, the density and Euclidean current profiles are
given parametrically by
\begin{equation}\label{eq:bulk-profiles}
 \begin{aligned}
 \rho_{\rm mac}\!\left(\frac{x}{R},\frac{v_F\tau}{R}\right)
 &=\rho(B,\chi),\\
 j(x,\tau)&=\frac{J\sin\gamma}{2}\,\rho_\chi(B,\chi).
 \end{aligned}
\end{equation}
Here $v_F$ is the uniform-background sound velocity defined in
Sec.~\ref{sec:problem}, and $\rho_\chi$ is taken at fixed $B$.
To evaluate either profile at a prescribed $(x,\tau)$, we invert
\eqref{eq:bulk-parametric} for $B,\chi$ and then use
\eqref{eq:bulk-profiles}.

Local inversion requires a nonzero spacetime Jacobian. For a smooth
solution, the hodograph equations \eqref{eq:inverse-hydro}, the ratio
$-H_{\rho\rho}=s^2H_{pp}$, and the stream relations \eqref{eq:stream}
give
\begin{equation}\label{eq:spacetime-jacobian}
 \det\frac{\partial(x,\tau)}{\partial(B,\chi)}
 =sH_{pp}\bigl(\tau_B^2+\tau_\chi^2\bigr)\geq0
 \qquad(H_{pp}>0).
\end{equation}
Thus an orientation-reversing fold is excluded on a regular liquid
patch. This does not prove that the Jacobian is everywhere nonzero or
that the map is one-to-one.

The reconstruction assumes that the hodograph map is globally one-to-one
with nonzero Jacobian in the liquid. Preliminary analytic arguments and numerical
checks support this assumption and suggest a route to a rigorous proof.
The fluid-state coordinate chart of Sec.~\ref{sec:one-Q} does not by itself
establish this global property. The finite-resolution checks in
Appendix~\ref{app:figure-methods} also do not establish regularity up to
the frozen boundaries, where $H_{pp}\to0$.

At a smooth frozen edge, $\rho_\chi=\phi_\chi=0$ and the
characteristic speeds merge to $u_\alpha$, with $\alpha=0,1$.
Equation~\eqref{eq:bulk-parametric} then reduces to the tangent-line
relation of Sec.~\ref{sec:frozen},
\[
 \frac{x-u_\alpha\tau}{R}=\frac{\phi_B}{\rho_B}=Y_\alpha.
\]
Its envelope locates the interface. We fill the empty and saturated
regions with $\rho=0$ and $1$, respectively, and $j=0$ in both.
Spatial and time reflection complete the profiles in the other
quadrants: the density is even and the current is odd under either
reflection.
Figure~\ref{fig:spacetime_densities} shows the resulting interacting XXZ
profiles, together with the known free-fermion profile as a check.
The liquid density is displayed directly on the mapped strip grid.

\section{Discussion}\label{sec:discussion}

Within the single-sea hydrodynamic approximation, our parametric
solution gives the down-spin density and associated Euclidean current
throughout the EFP instanton for the zero-field ground state, in both
the liquid and frozen regions. The new explicit empty--liquid and
saturated--liquid boundaries extend the
known free-fermion geometry to interacting XXZ. The action on this saddle reproduces the
previously known leading EFP rate~\cite{kitanine2002,korepin2003},
checking the construction and its normalization.

This construction extends the auxiliary-kernel method developed for
Galilean-invariant fluids in Ref.~\cite{khanikati-abanov-hydro} to
XXZ, where that symmetry is absent. The Bethe energy of flowing states
supplies the momentum dependence of the Hamiltonian, while the difference kernel makes the
hodograph equation separable.

The reconstruction formula \eqref{eq:bulk-parametric} gives a
quasiparticle interpretation of the instanton: the analytically
continued dressed velocities set the local characteristic directions,
while the EFP potential determines where each fluid state occurs in
spacetime.

Figures~\ref{fig:geometry} and~\ref{fig:spacetime_densities} show how
interactions change the cost and shape of the fluctuation. Increasing
$\Delta$ raises the leading EFP rate and widens the saturated intervals
on $\tau=0$, while reducing the empty region's extent in the scaled
imaginary time $J\tau/R$. Taking $\Delta\to-1^+$ after the macroscopic
limit, the rate vanishes and the closing-time magnitude diverges,
while each saturated interval has limiting width $1-1/\sqrt2$
in units of $R$. The ground-state EFP geometry differs from
the domain-wall arctic geometries studied in the six-vertex model
and XXZ chain~\cite{colomopronko2010,stephan2017domainwall,stephan2022domainwall}.

The free-fermion limit recovers the known density profile and interfaces,
including the saturated cusps~\cite{pallister2025}. The numerical tests
in Appendix~\ref{app:figure-methods} assess convergence and internal
consistency of the analytic reconstruction. Together with preliminary
analytic arguments, they support the global-invertibility assumption of
Sec.~\ref{sec:bulk-map}; a rigorous justification remains to be completed.
The physical interpretation further assumes that the continued single-sea
instanton dominates the path integral.

Direct minimization of the hydrodynamic action would provide a separate
test of the XXZ interfaces, as it did for the Lieb--Liniger vacuum
boundary~\cite{khanikati-abanov-hydro}. Comparing the density and current
profiles with microscopic conditioned correlations would give a further
test.

Subleading probability terms and microscopic rounding of the interfaces
remain undetermined. A possible next step is to study bulk fluctuations
around the instanton using inhomogeneous field
theories~\cite{allegra2016arctic,dubail2017inhomogeneous,granet2019igff}.
Appendix~\ref{app:finite-density} formulates the modified boundary
problem at nonzero background magnetization; the rate and geometry in
this case remain to be determined within our construction.

We expect the hydrodynamic instanton to emerge from a saddle-point
analysis of the microscopic multiple-integral representation of the
EFP~\cite{kitanine2002}. Identifying its density and current profiles
and frozen boundaries within that analysis would make the
correspondence explicit.

\section*{Acknowledgements}

We thank Vladimir Korepin and Sergei Lukyanov for useful comments,
and Boris Khanikati and Dmitri Gangardt for many discussions.
We also thank ChatGPT (OpenAI) for helpful discussions and assistance with
checking intermediate calculations and improving the clarity and
organization of the manuscript.

\appendix
\section{Canonical structure and Bethe dressing identities}
\label{app:bethe-derivatives}

This appendix supplies the canonical structure and Bethe identities
used in Sec.~\ref{sec:one-Q}. After fixing the Poisson brackets,
we differentiate the dressing equation on its moving real interval
to obtain the density and momentum variations, the physical current,
and the Hamiltonian derivatives. Related endpoint identities are
derived in Refs.~\cite{korepinslavnov1998,pereira2007}.

\subsection{Canonical structure of a single Bethe sea}\label{app:canonical-sea}

Consider long-wavelength fluctuations about a homogeneous, regular
real sea, with $\hbar=1$. The Jordan--Wigner representation supplies
canonical fermions. In the effective low-energy description, introduce
chiral fields $f_\sigma(x)$ associated with the upper ($\sigma=+1$)
and lower ($\sigma=-1$) counting edges, as in
Ref.~\cite[Sec.~4]{vlijm2016}. These signs label the edges, not
their propagation velocities. Their densities
$\hat n_\sigma=\mathopen{:}f_\sigma^\dagger f_\sigma\mathclose{:}$,
normal ordered relative to the filled sea, obey
\begin{equation}\label{eq:edge-current-algebra}
 [\hat n_\sigma(x),\hat n_{\sigma'}(y)]
 =-\frac{\ii\sigma}{2\pi}\delta_{\sigma\sigma'}
 \partial_x\delta(x-y).
\end{equation}
Interactions mix the edge modes when the quadratic Hamiltonian is
diagonalized, while preserving this current algebra; its relation
to Bethe dressing is discussed in
Ref.~\cite[Supplemental Material, Secs.~II--III]{ruggiero2020}.

The counting momenta fix the normalization of the physical fields.
For a chain of length $L$, $\mathcal P_j=2\pi I_j/L$, where
$I_j$ are the Bethe quantum numbers. Adding
$N_+$ particles at the upper edge and $N_-$ at the lower edge
changes $\mathcal P_\pm=\mathcal P(Q_\pm)$ by
$\delta\mathcal P_\pm=\pm2\pi N_\pm/L$.
Since $\rho=(\mathcal P_+-\mathcal P_-)/(2\pi)$ and
$q_{\rm c}=(\mathcal P_++\mathcal P_-)/2$, the smooth fields
in the bosonized description are identified as
\begin{equation}\label{eq:edge-field-matching}
 \delta\hat\rho=\hat n_++\hat n_-,\qquad
 \delta\hat q_{\rm c}=\pi(\hat n_+-\hat n_-).
\end{equation}
The local identification is part of that description; the counting
argument fixes its spatially integrated charges. It follows that
\begin{equation}\label{eq:canonical-sea-commutator}
 [\delta\hat\rho(x),\delta\hat q_{\rm c}(y)]
 =-\ii\partial_x\delta(x-y),
\end{equation}
while both self-commutators vanish. Replacing the commutator by
$\ii$ times the Poisson bracket gives \eqref{eq:bethe-poisson}.
With $\rho=-u_x$, $u$ and $q_{\rm c}$ are therefore canonical
for nonzero spatial modes.\footnote{On a periodic interval of
length $L$, removing the spatially constant modes gives
$\{u(x),q_{\rm c}(y)\}=\delta(x-y)-1/L$. The integrated density
and counting-center charges commute. For the EFP, the background
and height reference fix the corresponding constants.}
The canonical one-form $\int q_{\rm c}\,\delta u\,\dd x$ gives
the kinetic term in \eqref{eq:real-canonical-action}. We use this
fluctuation algebra locally for slowly varying real seas at leading
order in gradients; it is not an exact lattice commutator for a
microscopic operator $q_{\rm c}$.

\subsection{Endpoint variations of density and counting momentum}
\label{app:counting-momentum}

Work on a regular real interval $[Q_-,Q_+]$ at fixed
$0<\gamma<\pi$. Assume that the dressing inverse exists, that
the derivatives and endpoint values below are well defined, and
that $Z(B)\ne0$; real-interval properties are established in
Ref.~\cite{dugave2014}. We keep the scattering kernel and bare
sources fixed as the endpoints vary. Define
\[
 [\mathcal K_Q f](\lambda)=\int_{Q_-}^{Q_+}
 \K(\lambda-\mu)f(\mu)\,\dd\mu,\qquad
 \D_Q=(1+\mathcal K_Q)^{-1}.
\]
This is the translated version of $\D_B$ in
Sec.~\ref{sec:bethe-dressing}, with $B=(Q_+-Q_-)/2$.
Let $\mathcal R_Q=\D_Q\mathcal K_Q=1-\D_Q$ be the resolvent
operator, with kernel $\mathcal R_Q(\lambda,\mu)$. The even
difference kernel makes $\D_Q$ and $\mathcal R_Q$ symmetric.

For a fixed bare function $f_0$, write $f=\D_Qf_0$ and
$f_\pm=f(Q_\pm)$. Differentiating its integral equation at
fixed interior rapidity gives
\begin{equation}\label{eq:dressed-endpoint-variations}
 \partial_{Q_+}f(\lambda)=-\mathcal R_Q(\lambda,Q_+)f_+,
 \qquad
 \partial_{Q_-}f(\lambda)=\mathcal R_Q(\lambda,Q_-)f_-.
\end{equation}
We also need the rapidity derivative at fixed endpoints.
Using $\partial_\lambda\K(\lambda-\mu)
=-\partial_\mu\K(\lambda-\mu)$ and integrating by parts gives
\begin{equation}\label{eq:rapidity-dressing-derivative}
 \partial_\lambda f(\lambda)
 =[\D_Q f_0'](\lambda)
  +\mathcal R_Q(\lambda,Q_+)f_+
  -\mathcal R_Q(\lambda,Q_-)f_-.
\end{equation}
Here $f_0'=\dd f_0/\dd\lambda$. Thus rapidity differentiation
does not commute with dressing.
A total derivative of $f_\pm$ includes both the changing
function in \eqref{eq:dressed-endpoint-variations} and the moving
evaluation point in \eqref{eq:rapidity-dressing-derivative}.

Apply these identities first to the dressed constant.
Its equal endpoint values are $Z(B)=(\D_Q1)(Q_\pm)$.
The cross-endpoint resolvent
$r(B)=\mathcal R_Q(Q_+,Q_-)=\mathcal R_Q(Q_-,Q_+)$ also
depends only on the width, by translation invariance. Combining
the two derivatives gives
\begin{equation}\label{eq:zprime}
 \partial_{Q_+}Z=-rZ,\qquad
 \partial_{Q_-}Z=rZ,\qquad Z'=-2rZ,
\end{equation}
where $Z'=\dd Z/\dd B$. For the root density
$\varrho=\D_Qa_1$, integrating
\eqref{eq:dressed-endpoint-variations} and including the moving
limits gives
\begin{equation}\label{eq:rho-first}
 \dd\rho=Z(\varrho_+\,\dd Q_+-\varrho_-\,\dd Q_-),
 \qquad \varrho_\pm=\varrho(Q_\pm).
\end{equation}
Here symmetry and the dressed-charge equation supply
$\int_{Q_-}^{Q_+}\mathcal R_Q(\lambda,Q_\pm)\,\dd\lambda=1-Z$.
Evaluating the same endpoint variations at the opposite edge gives
\begin{equation}\label{eq:rho-end}
 \partial_{Q_-}\varrho_+=r\varrho_-,\qquad
 \partial_{Q_+}\varrho_-=-r\varrho_+.
\end{equation}

For the counting function \eqref{eq:counting-function}, the variation
of the integration limit and that of the root density combine,
by symmetry of $\D_Q$, into
\[
 \partial_{Q_\pm}\mathcal P(\lambda)
 =\mp\varrho_\pm[\D_Q\vartheta(\lambda-\cdot)](Q_\pm)
 \quad\text{at fixed }\lambda.
\]
At a moving endpoint there is also the contribution from
$\mathcal P'(Q_\pm)=2\pi\varrho_\pm$.
Taking the average of the two edge values, using oddness of
$\vartheta$, and translating to $[-B,B]$ therefore gives
\[
 \begin{aligned}
 \dd q_{\rm c}&=\pi h(B)
  (\varrho_+\,\dd Q_++\varrho_-\,\dd Q_-),\\
 h(B)&=1+\frac1{2\pi}
  [\D_B\{\vartheta(\cdot-B)+\vartheta(\cdot+B)\}](B).
 \end{aligned}
\]
The common factor $h$ depends only on the width. Equality of the
mixed derivatives of $q_{\rm c}$, with \eqref{eq:rho-end}, gives
\[
 (h'-2rh)(\varrho_++\varrho_-)=0,\qquad h'=\dd h/\dd B.
\]
On the centered real sea the density sum is positive, so
\eqref{eq:zprime} implies $(hZ)'=0$. On the regular real branch
connected to $B=0$, dressing tends to the identity as $B\to0^+$,
fixing $h(0)=Z(0)=1$ and hence $h=1/Z$. We obtain
\begin{equation}\label{eq:counting-endpoint-identity}
 \dd q_{\rm c}=\frac\pi Z
 (\varrho_+\,\dd Q_++\varrho_-\,\dd Q_-).
\end{equation}
This is the inverse-dressed-charge identity of
Ref.~\cite{korepinslavnov1998}, in our conventions.
Its continuation, together with \eqref{eq:rho-first}, gives the
stream relations and density equation in
Sec.~\ref{sec:bethe-continuation}. That step retains the pole
residues and induced dressing contributions of Appendix~\ref{app:cont}.

\subsection{Energy variation and the physical current}\label{app:energy-current}

We next show that the Bethe energy generates the physical current.
Let $\varepsilon^{\rm dr}=\D_Q\varepsilon_0$ and
$\varepsilon^{\rm dr}_\pm=\varepsilon^{\rm dr}(Q_\pm)$,
with the bare energy of \eqref{eq:bethe-energy}.
Varying $\mathcal E=\int_{Q_-}^{Q_+}\varepsilon_0\varrho\,\dd\lambda$
includes the moving limits and the change of $\varrho$ in
\eqref{eq:dressed-endpoint-variations}. Symmetry of the resolvent
and $\mathcal R_Q\varepsilon_0=\varepsilon_0-\varepsilon^{\rm dr}$
give
\begin{equation}\label{eq:energy-endpoint-variation}
 \dd\mathcal E
 =\varrho_+\varepsilon^{\rm dr}_+\,\dd Q_+
  -\varrho_-\varepsilon^{\rm dr}_-\,\dd Q_-.
\end{equation}
Combining this with \eqref{eq:rho-first} and
\eqref{eq:counting-endpoint-identity} yields
\begin{equation}\label{eq:energy-counting-differential}
 \dd\mathcal E
 =\frac{\varepsilon^{\rm dr}_++\varepsilon^{\rm dr}_-}{2Z}\,\dd\rho
 +\frac Z{2\pi}
  (\varepsilon^{\rm dr}_+-\varepsilon^{\rm dr}_-)\,\dd q_{\rm c}.
\end{equation}

Independently, the particle current of the filled sea is obtained
from its effective velocity~\cite{bertini2016,castroalvaredo2016}:
\begin{equation}\label{eq:real-sea-current}
 j_{\rm R}=\int_{Q_-}^{Q_+}\varrho v^{\rm eff}\,\dd\lambda
 =\frac1{2\pi}\int_{Q_-}^{Q_+}\D_Q\varepsilon'_0\,\dd\lambda,
 \qquad
 v^{\rm eff}=\frac{\D_Q\varepsilon'_0}{\D_Q k'_0}.
\end{equation}
We used $\D_Q k'_0=2\pi\varrho$. Applying
\eqref{eq:rapidity-dressing-derivative} to the dressed energy and
integrating, the ordinary derivative gives
$\varepsilon^{\rm dr}_+-\varepsilon^{\rm dr}_-$, while each
resolvent column integrates to $1-Z$. Consequently
\[
 \int_{Q_-}^{Q_+}\D_Q\varepsilon'_0\,\dd\lambda
 =Z(\varepsilon^{\rm dr}_+-\varepsilon^{\rm dr}_-).
\]
Comparison with \eqref{eq:energy-counting-differential} establishes
\begin{equation}\label{eq:current-energy-endpoints}
 j_{\rm R}
 =\frac Z{2\pi}(\varepsilon^{\rm dr}_+-\varepsilon^{\rm dr}_-)
 =\left.\frac{\partial\mathcal E}{\partial q_{\rm c}}\right|_\rho.
\end{equation}
The background and magnetic-field subtractions depend only on
$\rho$ and do not affect this derivative. This calculation checks
the current normalization of the canonical action; its Poisson
structure is supplied separately by Appendix~\ref{app:canonical-sea}.

\subsection{Hamiltonian derivatives and endpoint dynamics}\label{app:energy-hessian}

The second derivatives determine the hydrodynamic weight and
characteristic velocities. Define
\[
 g_\pm=(\D_Q\varepsilon'_0)(Q_\pm)
       =2\pi\varrho_\pm v_\pm,
\]
where $v_\pm$ are given in \eqref{eq:real-endpoint-velocities}.
The bare energy is differentiated before dressing; in general
$g_\pm\ne(\varepsilon^{\rm dr})'(Q_\pm)$.
Combining the moving evaluation point with the changing interval,
as in \eqref{eq:dressed-endpoint-variations}--\eqref{eq:rapidity-dressing-derivative}, gives
\begin{equation}\label{eq:energy-edge-derivatives}
 \begin{aligned}
 \partial_{Q_+}\varepsilon^{\rm dr}_+
   &=g_+-r\varepsilon^{\rm dr}_-,&
 \partial_{Q_+}\varepsilon^{\rm dr}_-
   &=-r\varepsilon^{\rm dr}_+,\\
 \partial_{Q_-}\varepsilon^{\rm dr}_+
   &=r\varepsilon^{\rm dr}_-,&
 \partial_{Q_-}\varepsilon^{\rm dr}_-
   &=g_-+r\varepsilon^{\rm dr}_+.
 \end{aligned}
\end{equation}
Differentiate the two coefficients of $\dd\mathcal E$ in
\eqref{eq:energy-counting-differential}, using
$\partial_{Q_+}Z=-rZ$ and $\partial_{Q_-}Z=rZ$.
All terms proportional to $r$ cancel, leaving
\begin{equation}\label{eq:energy-gradient-differentials}
 \dd\mathcal E_\rho
 =\frac{g_+\,\dd Q_++g_-\,\dd Q_-}{2Z},\qquad
 \dd\mathcal E_{q_{\rm c}}
 =\frac Z{2\pi}(g_+\,\dd Q_+-g_-\,\dd Q_-).
\end{equation}
Where $\varrho_+\varrho_-\ne0$, density and counting momentum
are independent coordinates. Inverting their endpoint variations gives
\[
 \varrho_\pm\,\dd Q_\pm
 =\frac Z{2\pi}\,\dd q_{\rm c}\pm\frac1{2Z}\,\dd\rho.
\]
Substitution then yields
\begin{equation}\label{eq:energy-hessian-differentials}
 \begin{aligned}
 \dd\mathcal E_\rho
 &=\frac{s}{2}(v_+-v_-)\,\dd\rho
   +\frac{v_++v_-}{2}\,\dd q_{\rm c},\\
 \dd\mathcal E_{q_{\rm c}}
 &=\frac{v_++v_-}{2}\,\dd\rho
   +\frac{v_+-v_-}{2s}\,\dd q_{\rm c},
 \qquad s=\frac\pi{Z^2}.
 \end{aligned}
\end{equation}
These are the Hamiltonian derivatives in
\eqref{eq:real-energy-hessian}. They establish
$\mathcal E_{\rho\rho}=s(B)^2\mathcal E_{q_{\rm c}q_{\rm c}}$
without dividing by a stiffness that may vanish at an edge.

The same differentials establish the endpoint evolution. Write
$\mathcal A_\pm=\varrho_\pm[(Q_\pm)_t+v_\pm(Q_\pm)_x]$.
Equations~\eqref{eq:rho-first}, \eqref{eq:counting-endpoint-identity},
and \eqref{eq:energy-gradient-differentials} give
\[
 \rho_t+\partial_x\mathcal E_{q_{\rm c}}
   =Z(\mathcal A_+-\mathcal A_-),\qquad
 (q_{\rm c})_t+\partial_x\mathcal E_\rho
   =\frac\pi Z(\mathcal A_++\mathcal A_-).
\]
For nonzero $Z$ and $\varrho_\pm$, the canonical equations are
therefore equivalent to $(Q_\pm)_t+v_\pm(Q_\pm)_x=0$.
Their continuation to imaginary time is performed in
Sec.~\ref{sec:bethe-continuation}, with the residue prescription
of Appendix~\ref{app:cont}.

\section{The boundary slope from the dressing operator}
\label{app:operator}

We derive the boundary-slope formula \eqref{eq:slope},
\[
 -T_k'(0)=k\left[1+\int_{\mathbb R}
 \K(t)e^{-k|t|}\,\dd t\right],\qquad k>0,
\]
for the radial solution \eqref{eq:radial} with $T_k(0)=1$ and $T_k(\infty)=0$.
Oscillatory dressed waves and their completeness relation determine
this slope without constructing $T_k(B)$.
We keep $0<\gamma<\pi$ fixed, use the regularity assumptions of
Appendix~\ref{app:counting-momentum}, and take
$s(B)=\pi/Z(B)^2$ smooth and bounded above and below by positive
constants. Primes on functions of $B$ denote $B$ derivatives.

\subsection{Oscillatory modes from dressed waves}\label{app:dressed-waves}

For a real wave number $\omega>0$, define the dressed endpoint values
\[
 C_\omega(B)=[\D_B\cos(\omega\,\cdot)](B),\qquad
 S_\omega(B)=[\D_B\sin(\omega\,\cdot)](B).
\]
Both ends of the centered interval move when $B$ changes. For
$f(\lambda;B)=[\D_Bf_0](\lambda)$, the endpoint identities
\eqref{eq:dressed-endpoint-variations}--\eqref{eq:rapidity-dressing-derivative} give
\[
 \frac{\dd}{\dd B}f(B;B)
 =[\D_B f_0'](B)-2r(B)f(-B;B),
\]
where $r(B)$ is the cross-endpoint resolvent of Appendix~\ref{app:counting-momentum}.
Dressing preserves parity, so the even and odd waves satisfy
\begin{equation}\label{eq:wave-pair}
 C_\omega'=-\omega S_\omega-2rC_\omega,\qquad
 S_\omega'=\omega C_\omega+2rS_\omega.
\end{equation}
These are the real, symmetric-interval form of Krein's system for
convolution resolvents~\cite{krein1956,alpay2009}.
Using $Z'=-2rZ$ and setting $y_\omega=ZS_\omega/\omega$ gives
$y_\omega'=ZC_\omega$ and then
\begin{equation}\label{eq:dressed-wave-ode}
 (sy_\omega')'+\omega^2sy_\omega=0,\qquad
 y_\omega(0)=0,\quad y_\omega'(0)=1.
\end{equation}
The normalization follows from $Z(0)=C_\omega(0)=1$ and
$S_\omega(0)=0$, since regular dressing tends to the identity as
$B\to0^+$. Continuing $\omega\to\ii k$ gives the radial equation,
but $y_{\ii k}(0)=0$. The decaying mode with $T_k(0)=1$ is
constructed separately in Appendix~\ref{app:radial-full}.

\subsection{Completeness of the dressed waves}\label{app:wave-resolution}

Define the spectral weight
\[
 w(\omega)=1+\widehat\K(\omega),\qquad
 \widehat\K(\omega)=\int_{\mathbb R}e^{\ii\omega t}\K(t)\,\dd t.
\]
It is real, even, positive, and bounded for the XXZ kernel at fixed
$\gamma$. We will prove the dressed analogue of Fourier sine completeness,
\begin{equation}\label{eq:sine-resolution}
 \delta(B-B')=\frac2\pi\int_0^\infty
 w(\omega)S_\omega(B)S_\omega(B')\,\dd\omega,
\end{equation}
as a distribution for positive widths $B,B'>0$.

The key step is cancellation of dressing on nested intervals.
Let $\hat A_{BB'}$ map functions on $[-B',B']$ to $[-B,B]$
with kernel
\[
 A_{BB'}(\lambda,\mu)=\delta(\lambda-\mu)+\K(\lambda-\mu).
\]
For $B>B'$, extend a function $f$ by zero to $[-B,B]$, denoting
the extension by $\widetilde f$. Directly from this kernel,
$\hat A_{BB'}f=(1+\K_B)\widetilde f$, hence
\begin{equation}\label{eq:cross-cancellation}
 \D_B\hat A_{BB'}f=\widetilde f.
\end{equation}
The result vanishes at the outer endpoints $\lambda=\pm B$.
This also holds for point sources at $\pm B'$, which lie strictly
inside the larger interval.

Let $\bra{e_B}f\rangle=f(B)-f(-B)$ and let $\ket{e_B}$ be
the corresponding difference of endpoint point sources, each with
full unit weight. Define
\[
 \mathcal Q(B,B')=\frac14
 \bra{e_B}\D_B\hat A_{BB'}\D_{B'}\ket{e_{B'}}.
\]
Equation~\eqref{eq:cross-cancellation} makes this zero for $B>B'$;
symmetry gives the same result for $B<B'$.
To determine the diagonal contribution, expand
$\D_B=1-\mathcal R_B$, where $\mathcal R_B$ is the regular
resolvent on $[-B,B]$. Terms containing a resolvent integrate any
delta kernel against a regular kernel and are locally integrable
near $B=B'>0$. The bare scattering term is regular as well.
Only the bare delta kernel contributes a singularity: equal endpoints
give two copies of $\delta(B-B')$, while opposite endpoints give
$\delta(B+B')$, with no support for positive widths.
The locally integrable remainder vanishes off the diagonal, so
\begin{equation}\label{eq:contact}
 \mathcal Q(B,B')=\tfrac14[2\delta(B-B')]
 =\tfrac12\delta(B-B').
\end{equation}

Fourier inversion of the kernel gives
\[
 \hat A_{BB'}=\int_{\mathbb R}\frac{\dd\omega}{2\pi}
 w(\omega)\ket{\omega;B}\bra{\omega;B'},\qquad
 \ket{\omega;B}:\lambda\mapsto e^{\ii\omega\lambda}
 \quad (|\lambda|\leq B).
\]
The endpoint difference selects the odd wave:
$\bra{e_B}\D_B\ket{\omega;B}=2\ii S_\omega(B)$.
The factor from the other side is its complex conjugate.
Substituting in \eqref{eq:contact} and combining positive and
negative frequencies proves \eqref{eq:sine-resolution}.

With $y_\omega=ZS_\omega/\omega$ and $s=\pi/Z^2$, the same
identity becomes
\begin{equation}\label{eq:resolution}
 \frac{\delta(B-B')}{s(B')}
 =\frac2{\pi^2}\int_0^\infty\omega^2w(\omega)
 y_\omega(B)y_\omega(B')\,\dd\omega.
\end{equation}
Multiplication by $s(B')f(B')$ and integration over $B'>0$
reproduce $f(B)$. This weighted completeness relation will evaluate
the norm of $T_k$ from its overlaps with the oscillatory modes.

\subsection{Extracting the boundary slope}\label{app:slope-extraction}

The equations for $T_k$ and $y_\omega$ give the first Green identity,
\[
 \left[s(T_ky_\omega'-T_k'y_\omega)\right]'
 =-(\omega^2+k^2)sT_ky_\omega.
\]
The bracket equals $s(0)=\pi$ at zero and vanishes at infinity:
$T_k,T_k'$ decay exponentially, while $y_\omega,y_\omega'$
are bounded at fixed $\omega>0$. The latter follows from the
dressed-wave formulas and the uniform inverse bound implied by
$\int_{\mathbb R}|\K(t)|\,\dd t=|1-2\gamma/\pi|<1$.
Integration gives the overlap
\begin{equation}\label{eq:w1}
 \int_0^\infty sT_ky_\omega\,\dd B
 =\frac\pi{\omega^2+k^2}.
\end{equation}

For the second identity, hold $s(B)$ fixed and set
$U(B)=\partial T_k(B)/\partial(k^2)$. Differentiating the radial
equation and $T_k(0)=1$ gives
\[
 (sU')'-k^2sU=sT_k,\qquad U(0)=0,
\]
and hence $[s(T_kU'-T_k'U)]'=sT_k^2$.
At fixed $k>0$, $U$ and $U'$ also decay exponentially. The bracket
therefore vanishes at infinity and equals $\pi U'(0)$ at zero,
which yields
\begin{equation}\label{eq:w2}
 \frac{\dd}{\dd(k^2)}[-\pi T_k'(0)]
 =\int_0^\infty sT_k^2\,\dd B.
\end{equation}
Applying \eqref{eq:resolution} to this norm and inserting the
overlap \eqref{eq:w1} gives
\begin{equation}\label{eq:lambda-derivative}
 \frac{\dd}{\dd(k^2)}[-\pi T_k'(0)]
 =2\int_0^\infty
 \frac{\omega^2w(\omega)}{(\omega^2+k^2)^2}\,\dd\omega.
\end{equation}

To fix the integration constant, multiply the radial equation by
$T_k$ and integrate by parts. The resulting positive functional is
minimized by $T_k$ for the prescribed boundary values; comparison
with the trial function $e^{-kB}$ gives
\[
 0\leq-\pi T_k'(0)
 =\int_0^\infty s\bigl[(T_k')^2+k^2T_k^2\bigr]\,\dd B
 \leq k\sup_{B\geq0}s(B).
\]
Thus $T_k'(0)\to0$ as $k\to0^+$. Integrating
\eqref{eq:lambda-derivative} from $0$ to $k^2$ fixes the slope:
\[
 -\pi T_k'(0)=2k^2\int_0^\infty
 \frac{1+\widehat\K(\omega)}{\omega^2+k^2}\,\dd\omega.
\]
Finally, the cosine-transform identity
\[
 \int_0^\infty\frac{\cos(\omega t)}{\omega^2+k^2}\,\dd\omega
 =\frac\pi{2k}e^{-k|t|},
\]
together with evenness of $\K$, gives the announced
boundary-slope formula \eqref{eq:slope}.

\section{Continuation of the single Bethe sea}\label{app:cont}

We explain how to continue the density of a real Bethe sea to an
imaginary sea center, as required in Sec.~\ref{sec:bethe-continuation}.
This continuation gives the empty and saturated boundary values
used in Sec.~\ref{sec:boundary-data}.

\subsection{Pole contributions and particle--hole reflection}

Our starting point is the density of a real sea with endpoints
$Q_\pm=C\pm B$. We hold $B>0$ and $\gamma$ fixed and initially take
$C\in\mathbb R$. If $z$ is the original rapidity, the centered
variable $\lambda=z-C$ runs over $[-B,B]$. Integrating the root
density obtained from the Bethe equation \eqref{eq:bethe} gives
\[
 \rho(B,C)=\int_{-B}^{B}
 [\D_Ba_1(\cdot+C)](\lambda)\,\dd\lambda.
\]
Here $a_1$ is the bare source in \eqref{eq:bare} and
$\D_B=(1+\K_B)^{-1}$ is the dressing operator of
Sec.~\ref{sec:bethe-dressing}. Because the kernel depends only on
rapidity differences, translating the sea leaves $\D_B$ unchanged:
all dependence on $C$ is in the shifted source $a_1(\lambda+C)$.

To make the pole contributions explicit, we use the symmetry of
$\D_B$ to rewrite the same density as
\[
 \rho(B,C)=\int_{-B}^{B}
 \mathscr Z(\lambda;B)a_1(\lambda+C)\,\dd\lambda,
 \qquad \mathscr Z(\lambda;B)=[\D_B1](\lambda).
\]
Thus $\mathscr Z$ is the full dressed-charge function on the real
interval; $Z(B)$ in \eqref{eq:dressed-charge} is its endpoint value,
$Z(B)=\mathscr Z(B;B)$.

We now continue $C$ from zero to $\ii\chi$, so that the sea endpoints
become $Q_\pm=\pm B+\ii\chi$. In centered coordinates the integration
endpoints remain $\pm B$. Before a pole reaches the real segment,
we can simply substitute $C=\ii\chi$ in the preceding integral:
\[
 \rho_{\rm str}(B,\chi)=\int_{-B}^{B}
 \mathscr Z(\lambda;B)a_1(\lambda+\ii\chi)\,\dd\lambda.
\]
We use the subscript ``str'' to specify integration along the straight
real segment. For $0<\chi<\gamma/2$, this is the continued density
$\rho(B,\chi)$ of \eqref{eq:densities}.

The first obstruction is the pole of $a_1(z)$ at $z=\ii\gamma/2$.
In the centered variable its position is
$\lambda=\ii(\gamma/2-\chi)$, so it moves downward and crosses the
real segment at $\chi=\gamma/2$. To continue the density through
this crossing, we deform the integration path below the pole,
keeping the pole on its original side of the path. We assume a
regular dressing inverse and no endpoint pinch that would prevent
this deformation. The continued density is then given by the deformed
path, rather than by $\rho_{\rm str}$ alone. Expressing the deformed
integral in terms of the straight one adds a positive residue;
for the bare source,
\begin{equation}\label{eq:source-jump}
 2\pi\ii\operatorname{Res}_{z=\ii\gamma/2}a_1(z)=1.
\end{equation}

For a simple example, take $0<\gamma<\pi/2$ and
$\chi=\gamma/2+\delta$, with $0<\delta<\gamma/2$.
No additional source or kernel poles are encountered in this range.
The residue of the density integrand is the bare residue multiplied
by the dressed charge at the pole $\lambda=-\ii\delta$.
Let $\mathcal Z_B(\delta)$ denote the continuation of the full function
$\mathscr Z(\lambda;B)$ to $\lambda=\ii\delta$.
Evenness gives the same value at $-\ii\delta$, hence
\[
 \rho(B,\gamma/2+\delta)
 =\rho_{\rm str}(B,\gamma/2+\delta)+\mathcal Z_B(\delta).
\]
At fixed $\delta$ in this range, $\rho_{\rm str}\to0$ and
$\mathcal Z_B(\delta)\to1$ as $B\to0$. Thus the residue is essential:
it gives the saturated density $\rho\to1$, which would be missed
by evaluating only the straight-contour integral.
Figure~\ref{fig:source-pole-continuation} illustrates the deformation.

\begin{figure}[!htbp]
 \centering
 \begin{tikzpicture}[x=1cm,y=1cm,font=\small,
  axis/.style={draw=black!40,line width=0.4pt,
    -{Stealth[length=1.4mm,width=1.0mm]}},
  contour/.style={draw=blue!70!black,line width=1.1pt},
  direction/.style={-{Stealth[length=2.2mm,width=1.7mm]}},
  pole/.style={draw=red!75!black,line width=1.1pt}]
 \begin{scope}
  \node[anchor=west] at (-2.6,1.65)
   {\textbf{(a)} Before crossing: $\chi<\gamma/2$};
  \draw[axis] (-2.6,0)--(-2.15,0);
  \draw[axis] (2.15,0)--(2.8,0);
  \node[anchor=south east,text=black!65] at (2.8,0.1)
   {$\operatorname{Re}\lambda$};
  \draw[axis,densely dotted] (0,-1.15)--(0,1.2);
  \node[anchor=west,text=black!65] at (0.13,1.12)
   {$\operatorname{Im}\lambda$};
  \draw[contour] (-2.15,0)--(2.15,0);
  \draw[contour,direction] (-1.65,0)--(-1.05,0);
  \draw[contour,direction] (1.05,0)--(1.65,0);
  \fill[blue!70!black] (-2.15,0) circle (1.5pt);
  \fill[blue!70!black] (2.15,0) circle (1.5pt);
  \node[below=4pt] at (-2.15,0) {$-B$};
  \node[below=4pt] at (2.15,0) {$B$};
  \draw[pole] (-0.065,0.585)--(0.065,0.715)
              (-0.065,0.715)--(0.065,0.585);
  \node[anchor=west,text=red!75!black] at (0.18,0.65)
   {$\ii(\gamma/2-\chi)$};
  \draw[red!75!black,direction,line width=0.7pt]
   (-0.4,0.95)--(-0.4,0.2);
 \end{scope}
 \begin{scope}[xshift=6.7cm]
  \node[anchor=west] at (-2.6,1.65)
   {\textbf{(b)} After crossing: $\chi=\gamma/2+\delta$};
  \draw[axis] (-2.6,0)--(-2.15,0);
  \draw[axis] (2.15,0)--(2.8,0);
  \node[anchor=south east,text=black!65] at (2.8,0.1)
   {$\operatorname{Re}\lambda$};
  \draw[axis,densely dotted] (0,-1.35)--(0,1.2);
  \node[anchor=west,text=black!65] at (0.13,1.12)
   {$\operatorname{Im}\lambda$};
  \draw[black!55,dashed,line width=0.7pt] (-2.15,0)--(2.15,0);
  \draw[black!55,line width=0.7pt,
   -{Stealth[length=1.5mm,width=1.1mm]}] (-0.2,0)--(0.18,0);
  \draw[contour] (-2.15,0)--(-0.38,0)
   .. controls (-0.28,0) and (-0.24,-0.04) .. (-0.24,-0.14)
   --(-0.24,-0.45)
   arc[start angle=180,end angle=360,radius=0.24cm]
   --(0.24,-0.14)
   .. controls (0.24,-0.04) and (0.28,0) .. (0.38,0)
   --(2.15,0);
  \draw[contour,direction] (-1.65,0)--(-1.05,0);
  \draw[contour,direction] (1.05,0)--(1.65,0);
  \draw[contour,-{Stealth[length=1.7mm,width=1.3mm]}]
   (-0.12,-0.657846) arc[start angle=240,end angle=300,radius=0.24cm];
  \fill[blue!70!black] (-2.15,0) circle (1.5pt);
  \fill[blue!70!black] (2.15,0) circle (1.5pt);
  \node[below=4pt] at (-2.15,0) {$-B$};
  \node[below=4pt] at (2.15,0) {$B$};
  \draw[pole] (-0.065,-0.515)--(0.065,-0.385)
              (-0.065,-0.385)--(0.065,-0.515);
  \node[anchor=west,text=red!75!black] at (0.43,-0.45) {$-\ii\delta$};
 \end{scope}
 \end{tikzpicture}
 \caption{Continuation past the first source pole in the centered
 $\lambda$-plane, for $0<\gamma<\pi/2$.
 (a) As $\chi$ increases, the pole moves downward toward the real interval.
 (b) After crossing, the blue contour passes below the pole at $-\ii\delta$;
 the dashed line is the straight contour used in $\rho_{\rm str}$.
 Both paths run from $-B$ to $B$. The deformed path minus the straight
 path encloses the pole counterclockwise, giving a positive residue
 contribution. The bare contribution is one, whereas the dressed
 contribution to the density is $\mathcal Z_B(\delta)$.}
 \label{fig:source-pole-continuation}
\end{figure}
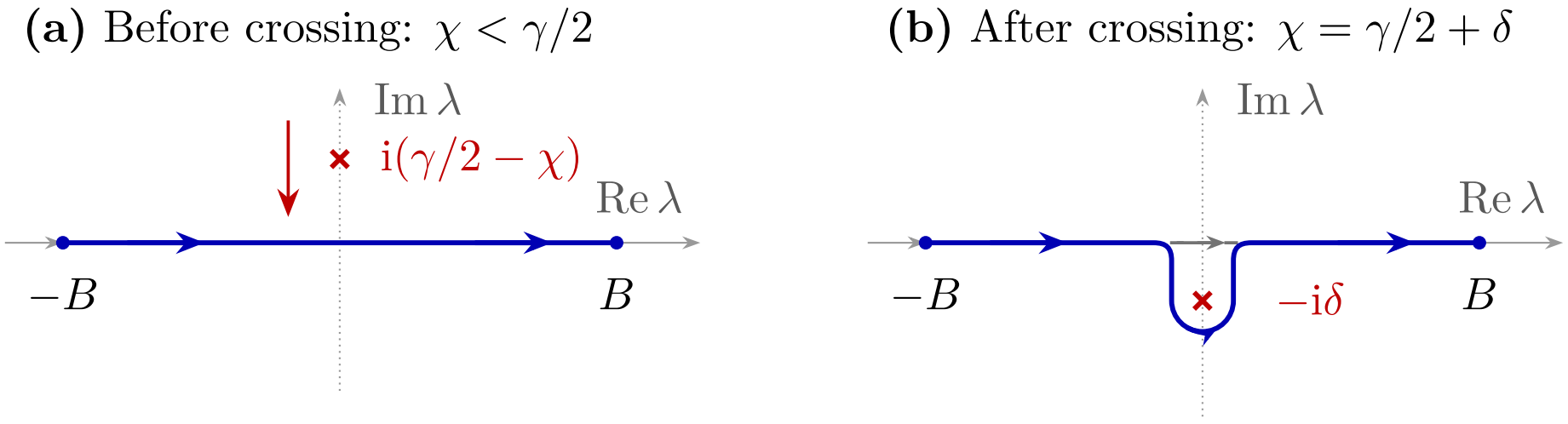

For general $0<\gamma<\pi$, continuing the charge to
$\lambda=\ii\delta$ can also encounter the pole of $\K$ at
argument $\ii(\pi-\gamma)$. This occurs when $\delta$ passes $\pi-\gamma$,
which lies in the required range $0<\delta<\gamma/2$ only for
$\gamma>2\pi/3$.
The second pole of $a_1(z)$, at $z=\ii(\pi-\gamma/2)$, is crossed
before $\chi=\gamma$ at the same threshold.
Appendix~\ref{app:reflection-explicit} retains these
residues and their induced dressing contributions and derives the
density reflection. Together with the stream relations, it gives
\[
 \rho(B,\gamma-\chi)=1-\rho(B,\chi),\qquad
 p(B,\gamma-\chi)=p(B,\chi).
\]
Indeed, the stream relations \eqref{eq:stream} give
$p(B,\gamma-\chi)$ and $p(B,\chi)$ the same derivatives with
respect to $B$ and $\chi$. They agree at $\chi=\gamma/2$, fixing
the integration constant.
Hence $p(B,0)=0$ also implies $p(B,\gamma)=0$.

At fixed $0<\chi<\gamma/2$, the shifted source stays regular and
dressing tends to the identity as $B\to0$. The integral over
$[-B,B]$ therefore gives $\rho(B,\chi)=O(B)$. Reflection then
gives the collapsed-sea boundary values:
\[
 \rho(0,\chi)=\begin{cases}
 0,&0<\chi<\gamma/2,\\
 1,&\gamma/2<\chi<\gamma.
 \end{cases}
\]
These are the empty and saturated boundary values of
Sec.~\ref{sec:boundary-data}. The contact
$(B,\chi)=(0,\gamma/2)$ remains singular.

\subsection{Continuation in anisotropy and physical assumptions}

We next consider varying the anisotropy $\gamma$. The centered
real-interval dressing problem remains regular throughout
$0<\gamma<\pi$, including at the free-fermion point $\gamma=\pi/2$.
Writing $\K_\gamma$ for the kernel \eqref{eq:bare}, the bound
already used in Appendix~\ref{app:operator} gives
\[
 \|\K_B\|_{L^\infty\to L^\infty}
 \leq\int_{\mathbb R}|\K_\gamma(t)|\,\dd t
 =\left|1-\frac{2\gamma}{\pi}\right|<1.
\]
The Neumann series for $(1+\K_B)^{-1}$ therefore converges
uniformly in $B$ and locally uniformly in $0<\gamma<\pi$.
For finite $B$, the resolvent and dressed charge vary smoothly
with $\gamma$. The endpoint identity \eqref{eq:zprime}, together
with $Z(0)=1$, keeps $Z$ positive.
Thus $s=\pi/Z^2$ is smooth and positive. Bounds on the
real-interval dressed charge are given in Ref.~\cite{dugave2014}.
This regularity does not remove the residue contributions needed
for the continued density.

To compare the strip problems at different anisotropies, set
$y=\chi/\gamma$, so $0<y<1$ and the contact stays at
$(B,y)=(0,1/2)$. Both $f(B,y)=\rho(B,\gamma y)$ and
$f(B,y)=\phi(B,\gamma y)$ obey
\[
 \partial_B(s\,\partial_B f)
 +\frac1{\gamma^2}\partial_y(s\,\partial_y f)=0,
\]
with their respective boundary data \eqref{eq:bcs} on this fixed
strip. The coefficient $s(B)$ also depends on $\gamma$.
We assume that the bounded strip problem is well posed and
that its large-$B$ limits, specified in Sec.~\ref{sec:boundary-data},
are controlled uniformly for $\gamma$ in compact subintervals of
$(0,\pi)$. Under these assumptions, the smooth coefficients allow
continuation in $\gamma$ locally away from the contact.

We use this family throughout the gapless regime, retaining
particle--hole reflection and $0\leq\rho\leq1$.
The canonical identification established on real seas in
Sec.~\ref{sec:bethe-coordinates} is continued as in
Sec.~\ref{sec:bethe-continuation}. Using this family for the EFP
assumes that the continued single-sea solution is globally admissible
and gives the dominant saddle. Agreement with the known
EFP rate~\cite{kitanine2002,korepin2003} is a consistency check,
not a proof of these physical assumptions.

\section{Fourier representation of the EFP rate}
\label{app:checks}

We transform the rate \eqref{eq:F-K} directly into the equivalent
expressions \eqref{eq:tanh-rate} and \eqref{eq:F-standard}, for
$0<\gamma<\pi$. With the convention
$\widehat f(\omega)=\int_{\mathbb R}e^{\ii\omega t}f(t)\,\dd t$,
the XXZ kernel \eqref{eq:bare} has Fourier transform
\[
 \widehat\K(\omega)
 =\frac{\sinh[(\pi-2\gamma)\omega/2]}{\sinh(\pi\omega/2)}.
\]
The logarithm in \eqref{eq:F-K} has the transform
\begin{equation}\label{eq:rate-log-transform}
 \int_{\mathbb R}e^{\ii\omega t}
 \log\coth\frac{\pi|t|}{4\gamma}\,\dd t
 =\frac{\pi}{\omega}\tanh(\gamma\omega),
\end{equation}
with the value at $\omega=0$ understood by continuity. This follows
by integrating the convergent exponential expansion
$\log\coth z=2\sum_{n=0}^\infty
 e^{-2(2n+1)z}/(2n+1)$, valid for $z>0$.
Using evenness and Parseval's identity, \eqref{eq:F-K} becomes
\begin{equation}\label{eq:rate-fourier-direct}
 2\F(\gamma)=\log\frac{4\gamma}{\pi\sin\gamma}
 +\int_0^\infty\frac{\dd\omega}{\omega}\,
 \widehat\K(\omega)\tanh(\gamma\omega).
\end{equation}

To express the explicit logarithm in \eqref{eq:rate-fourier-direct}
as an integral, we evaluate
\[
 I(\gamma)=\int_0^\infty\frac{\dd\omega}{\omega}\,
 \widehat\K(\omega)\tanh(\gamma\omega/2).
\]
Differentiating the product, including the $\gamma$ dependence of
the kernel, gives the identity
\[
 \partial_\gamma\!\left[
 \widehat\K(\omega)\tanh\frac{\gamma\omega}{2}\right]
 =\omega\left[\widehat\K(\omega)
 -\frac12\operatorname{sech}^2\frac{\gamma\omega}{2}\right].
\]
Integrating this identity with measure $\dd\omega/\omega$ and
using Fourier inversion at $t=0$, we find
\[
 I'(\gamma)=\pi\K(0)-\frac1\gamma
 =\cot\gamma-\frac1\gamma.
\]
Differentiation under the integral is valid locally in
$0<\gamma<\pi$: the differentiated integrand is bounded at
$\omega=0$ and decays exponentially at infinity.
Since $I(\pi/2)=0$, we obtain
\begin{equation}\label{eq:rate-log-identity}
 I(\gamma)=\log\frac{\pi\sin\gamma}{2\gamma}.
\end{equation}
Thus the explicit logarithm in \eqref{eq:rate-fourier-direct} is
$\log2-I(\gamma)$, and
\[
 \begin{aligned}
 2\F(\gamma)
 &=-I(\gamma)+\log2
 +\int_0^\infty\frac{\dd\omega}{\omega}\,
 \widehat\K(\omega)\tanh(\gamma\omega)\\
 &=\log2+\int_0^\infty\frac{\dd\omega}{\omega}\,
 \widehat\K(\omega)
 \bigl[\tanh(\gamma\omega)-\tanh(\gamma\omega/2)\bigr].
 \end{aligned}
\]
Frullani's identity now expresses the remaining constant as
\[
 \log2=\int_0^\infty\frac{\dd\omega}{\omega}
 [\tanh(\gamma\omega)-\tanh(\gamma\omega/2)].
\]
Combining these integrals gives
\[
 \F(\gamma)=\frac12\int_0^\infty\frac{\dd\omega}{\omega}\,
 [1+\widehat\K(\omega)]
 \bigl[\tanh(\gamma\omega)-\tanh(\gamma\omega/2)\bigr],
\]
which is \eqref{eq:tanh-rate}.
All integrals in this conversion converge for fixed
$0<\gamma<\pi$.

To obtain the explicit expression \eqref{eq:F-standard}, use
\[
 1+\widehat\K(\omega)
 =\frac{2\sinh[(\pi-\gamma)\omega/2]\cosh(\gamma\omega/2)}
 {\sinh(\pi\omega/2)}
\]
and $\tanh(2a)-\tanh a=\sinh a/[\cosh a\cosh(2a)]$
with $a=\gamma\omega/2$. The $\cosh a$ factors cancel.
The substitution $u=\pi\omega/2$, with $\nu=\gamma/\pi$,
then gives \eqref{eq:F-standard}.

\section{Action variation and normalization}\label{app:physical}

Starting from the canonical action \eqref{eq:canonical-action}, we
derive the action variation \eqref{eq:action-var} under the boundary
and matching assumptions stated below. We also check its sign and
the factor of four from spacetime reflections.

Recall $\rho=-u_x$ and $j=u_\tau$. On the lower imaginary-time
half-plane the background-subtracted canonical action is
\begin{equation}\label{eq:half-action}
 \mathcal I_-=\int_{\tau<0}\dd x\,\dd\tau\,
 [p\,u_\tau-H(-u_x,p)].
\end{equation}
For smooth fields, variation and integration by parts give
\[
 \begin{aligned}
 \delta \mathcal I_-={}&\int_{\tau<0}\dd x\,\dd\tau\,
 \big[(u_\tau-H_p)\delta p
 -(p_\tau+\partial_xH_\rho)\delta u\big]\\
 &+\int_{\mathbb R}[p\,\delta u]_{\tau=-\infty}^{0^-}\,\dd x
 +\int_{-\infty}^{0}[H_\rho\,\delta u]_{x=-\infty}^{\infty}\,\dd\tau.
 \end{aligned}
\]
The bulk terms vanish on a fluid solution. We assume sufficient
decay for the boundary integrals at past and spatial infinity to
vanish. The spatial term uses $H_\rho(\rho_0,0)=0$, ensured by
background subtraction.

At the liquid--frozen interfaces, we assume that the boundary
terms from adjoining regions cancel. At the singular contacts
$(x,\tau)=(\pm R,0)$, we remove small neighborhoods and assume
that their boundary contributions vanish as the neighborhoods shrink.
Under these assumptions, the on-shell variation is
\begin{equation}\label{eq:half-action-variation}
 \delta \mathcal I_-\big|_{\rm on\ shell}
 =\int_{\mathbb R}p(x,0^-)\,\delta u(x,0)\,\dd x.
\end{equation}
For the upper-half action, the boundary orientation is reversed:
\[
 \delta\mathcal I_+
 =-\int_{\mathbb R}p(x,0^+)\,\delta u(x,0)\,\dd x
 =\delta\mathcal I_-,
\]
where time reflection leaves $u$ unchanged and reverses $p$.
Together with spatial reflection and the change $\delta u=\delta R$
on the right saturated segment derived in
Sec.~\ref{sec:contact-action}, this gives the factor of four in
\eqref{eq:action-var}. The endpoint convergence and quadratic
scaling in $R$ are also discussed there.

\section{Explicit contour continuation and reflection}
\label{app:reflection-explicit}

At fixed $B>0$ and $0<\gamma<\pi$, we prove the density reflection
\[
 \rho(B,\gamma-\chi)=1-\rho(B,\chi),\qquad 0<\chi<\gamma.
\]
We first relate the two straight-contour density integrals, then
restore the source residues. We use a regular real-interval dressing
inverse and the contour prescription of Appendix~\ref{app:cont},
assuming that no endpoint pinch occurs.

\subsection{Dressed charge and the relevant poles}

All rapidities in this appendix are unscaled. On the original real
interval, define the full dressed-charge function by
\[
 \mathscr Z(\lambda;B)=[\D_B1](\lambda),\qquad
 \D_B=(1+\K_B)^{-1}.
\]
Its endpoint value is $Z(B)=\mathscr Z(B;B)$; its values away
from the interval are obtained by continuing its integral equation.
The real function $\mathscr Z(\lambda;B)$ is even because the
kernel is even and the source is constant.

The bare source and kernel \eqref{eq:bare} obey the meromorphic
identity
\begin{equation}\label{new:shift-source}
 a_1(z+\ii\gamma/2)+a_1(z-\ii\gamma/2)=\K(z).
\end{equation}
The two source poles in $0<\operatorname{Im}z<\pi$ have residues
\begin{equation}\label{new:source-residues}
 \operatorname{Res}_{z=\ii\gamma/2}a_1(z)=\frac1{2\pi\ii},\qquad
 \operatorname{Res}_{z=\ii(\pi-\gamma/2)}a_1(z)=-\frac1{2\pi\ii}.
\end{equation}
For the off-real charge values needed below, write $z=\ii y$
with $0<y<\gamma/2$, and set
\begin{equation}\label{eq:alpha}
 \alpha=\pi-\gamma>0.
\end{equation}
The kernel pole at $z=\ii\gamma$ is outside this evaluation strip.
The other pole, $z=\ii\alpha$, enters it precisely when
$\alpha<\gamma/2$, or $\gamma>2\pi/3$. Its residue is
\begin{equation}\label{eq:kernel-residue}
 \operatorname{Res}_{z=\ii\alpha}\K(z)=-\frac1{2\pi\ii}
 \qquad (\gamma>2\pi/3).
\end{equation}
At $\gamma=\pi/2$ the kernel vanishes identically and has no
kernel-pole contribution.

\subsection{Continuing the charge through kernel poles}

Let $\mathcal Z_B(y)$ denote the continued dressed charge at
$z=\ii y$, starting from the real-interval solution. Before a
kernel pole is crossed, its expression is
\[
 \mathcal Z_B(y)=1-\int_{-B}^{B}
 \K(\ii y-\lambda)\mathscr Z(\lambda;B)\,\dd\lambda.
\]
For $0<\gamma\leq2\pi/3$, no kernel pole crosses the contour in
the required range $0<y<\gamma/2$, and this formula suffices.
For $\gamma>2\pi/3$, a residue must be included once $y>\alpha$.
To determine its sign, inspect the integration variable $\lambda$.
The moving pole is
$\lambda=\ii(y-\alpha)$: it starts below the real contour and
moves upward. We keep it below the contour by deforming the
left-to-right path above it. The residue in this integration variable
has the opposite sign to \eqref{eq:kernel-residue}:
\[
 \operatorname{Res}_{\lambda=\ii(y-\alpha)}
 \K(\ii y-\lambda)=\frac1{2\pi\ii}.
\]
The deformed path minus the straight path makes a clockwise loop,
so its kernel integral differs by $-\mathcal Z_B(y-\alpha)$.
The minus sign preceding that integral in the charge equation
therefore produces a positive correction.

Let $\Theta(t)$ be the Heaviside function, equal to zero for $t<0$
and one for $t>0$. Both cases are described by the continued equation
\begin{equation}\label{eq:continued-dressed-charge}
 \mathcal Z_B(y)
 =1-\int_{-B}^{B}\K(\ii y-\lambda)
 \mathscr Z(\lambda;B)\,\dd\lambda
 +\Theta(y-\alpha)\mathcal Z_B(y-\alpha).
\end{equation}
All $\mathcal Z_B$ values below use this continuation, including
the one in the last term of \eqref{eq:continued-dressed-charge}.
Each substitution lowers the argument by $\alpha$ until it is below
the first crossing. Only finitely many steps are needed for fixed
$\gamma<\pi$ and $0<y<\gamma/2$.
The thresholds $y=n\alpha$ for positive integers $n$ arise from
this iteration; they are not additional bare kernel poles.

At a threshold, the equation means the limit of the complete
expression along the deformed contour. At the first crossing, the
straight-contour expression jumps by $-\mathscr Z(0;B)$, while
the newly retained residue adds $\mathscr Z(0;B)$. The recursive
terms repeat this cancellation at subsequent thresholds. Hence no
separate choice of $\Theta(0)$ is required. We use reflected contours
in the lower half-plane, so evenness of the charge continues as
$\mathcal Z_B(-y)=\mathcal Z_B(y)$.

\subsection{Source residues and density reflection}

Parameterize the two sides of the first source pole by their
displacement $\delta$:
\begin{equation}\label{eq:reflection-parametrization}
 \chi_- =\frac\gamma2-\delta,\qquad
 \chi_+ =\frac\gamma2+\delta=\gamma-\chi_-,\qquad
 0<\delta<\frac\gamma2.
\end{equation}
For values away from a pole on the straight contour, define the two
straight-contour density integrals
\begin{equation}\label{eq:Ipm}
 I_\pm=\int_{-B}^{B}\mathscr Z(\lambda;B)
 a_1(\lambda+\ii\chi_\pm)\,\dd\lambda.
\end{equation}
They are the straight-contour quantities of Appendix~\ref{app:cont},
with no retained source residues. In $I_+$ change variables
$\lambda\mapsto-\lambda$. Evenness of both $\mathscr Z$ and
$a_1$, followed by \eqref{new:shift-source}, gives
\begin{align}
 I_-+I_+
 &=\int_{-B}^{B}\mathscr Z(\lambda;B)
 \bigl[a_1(\lambda-\ii\delta+\ii\gamma/2)
       +a_1(\lambda-\ii\delta-\ii\gamma/2)\bigr]\,\dd\lambda
 \nonumber\\
 &=\int_{-B}^{B}\mathscr Z(\lambda;B)
 \K(\lambda-\ii\delta)\,\dd\lambda.
 \label{eq:I-sum-kernel}
\end{align}
Since $\K$ is even, the last integral is the kernel integral in
\eqref{eq:continued-dressed-charge} at $y=\delta$. Consequently
\begin{equation}\label{eq:I-sum-Z}
 I_-+I_+=1-\mathcal Z_B(\delta)
 +\Theta(\delta-\alpha)\mathcal Z_B(\delta-\alpha).
\end{equation}

The lower branch has crossed no source pole, so
\begin{equation}\label{eq:rho-lower-branch}
 \rho(B,\chi_-)=I_-.
\end{equation}
To reach the upper branch, the first source pole moves to
$\lambda=-\ii\delta$. It crosses downward through the real
contour; keeping it above the contour requires a lower detour,
as illustrated in Fig.~\ref{fig:source-pole-continuation}.
The deformed left-to-right path minus the straight path now has
counterclockwise winding. Its residue contribution is
$+\mathcal Z_B(\delta)$, using the even continuation of the charge.

The second source pole reaches
$\lambda=-\ii(\delta-\alpha)$ and crosses when $\delta>\alpha$.
The same winding and its negative bare residue give
$-\mathcal Z_B(\delta-\alpha)$. With the charge values prescribed
by \eqref{eq:continued-dressed-charge}, the continued density is
\begin{equation}\label{eq:rho-upper-branch}
 \rho(B,\chi_+)=I_+ +\mathcal Z_B(\delta)
 -\Theta(\delta-\alpha)\mathcal Z_B(\delta-\alpha).
\end{equation}
The source corrections in \eqref{eq:rho-upper-branch} cancel the
charge terms in \eqref{eq:I-sum-Z}. Adding the two densities gives
\begin{equation}\label{eq:reflection-centered}
 \begin{aligned}
 \rho(B,\chi_-)+\rho(B,\chi_+)
 &=I_-+I_++\mathcal Z_B(\delta)
 -\Theta(\delta-\alpha)\mathcal Z_B(\delta-\alpha)\\
 &=1.
 \end{aligned}
\end{equation}
The cancellation includes all contributions generated by the charge
recursion. At a crossing, the equality is understood as the limit
of the complete expressions. Using $\chi_+=\gamma-\chi_-$, we obtain
\begin{equation}\label{eq:density-reflection}
 \rho(B,\gamma-\chi)=1-\rho(B,\chi),\qquad
 0<\chi<\gamma,\quad0<\gamma<\pi.
\end{equation}
Identifying this continuation with the dominant physical EFP saddle
uses the assumptions stated in Appendix~\ref{app:cont}.

\section{Invertibility of the Bethe state coordinates}\label{app:global}
The positive Jacobian in \eqref{eq:jacobian} gives a local change of
fluid variables wherever the density gradient is nonzero. Here we
give conditions under which the entire strip $B>0$, $0<\chi<\gamma$
describes every state $0<\rho<1$, $p>0$ exactly once. This concerns
the map $(B,\chi)\mapsto(\rho,p)$, rather than the subsequent map to
physical spacetime.

The proof has two steps. We first establish $\rho_\chi>0$ and
$\rho_B>0$ in the lower half-strip $0<\chi<\gamma/2$. We then
follow curves of fixed density and show that $p$ increases from
zero to infinity along each curve.

Fix $0<\gamma<\pi$. Assume that $s(B)$ is smooth, positive and
bounded above and away from zero, with $s(0)=\pi$. For the real XXZ
dressing operator, the required bounds on $s$ follow from the
dressed-charge bounds in Ref.~\cite{dugave2014}. Let $\rho$ be
the real, bounded solution of the density equation
\eqref{eq:laplace}, with the boundary step and zero normal
derivatives in \eqref{eq:bcs}. Define the momentum $p$ by the stream
relations \eqref{eq:stream}, with reference $p(B,0)=0$. We use
particle--hole reflection on the prescribed continuation
(Appendices~\ref{app:cont} and~\ref{app:reflection-explicit}):
\begin{equation}
 \rho(B,\gamma-\chi)=1-\rho(B,\chi),\qquad
 p(B,\gamma-\chi)=p(B,\chi).
\end{equation}
Assume smooth boundary traces away from the singular contact
$(B,\chi)=(0,\gamma/2)$ and
the uniform large-$B$ limits
\begin{equation}
 \rho\longrightarrow\tfrac12,\qquad
 s\rho_B\longrightarrow0,\qquad \rho_\chi\longrightarrow0.
\end{equation}
Uniformity is in $0\leq\chi\leq\gamma$ and allows the maximum
principle to be applied on successively longer strips. These
assumptions concern the continued state coordinates, not additional
boundary conditions for the EFP potential $\phi$. The limit $p\to0$
follows uniformly by integrating $p_\chi=s\rho_B$ from $p(B,0)=0$
over the bounded $\chi$ interval.

The contact also needs separate control. Put
$\zeta=\chi-\gamma/2$ and $r_c^2=B^2+\zeta^2$. The local step
problem has the leading form
\begin{equation}
 \rho=\frac12+\frac1\pi\arctan\frac{\zeta}{B}+o(1),\qquad
 p=-\log r_c+O(1).
\end{equation}
For the derivative arguments below, we assume the stronger contact
estimates
\begin{equation}
 \rho_\chi=\frac{B}{\pi r_c^2}[1+o(1)],\qquad
 p_\chi=-\frac{\zeta}{r_c^2}[1+o(1)]
 \quad(B>0,\ \zeta<0).
\end{equation}
Here the relative remainders are uniform on small quarter-circles
around the contact in the lower half-strip. Where a leading factor
vanishes at an endpoint, the corresponding zero trace is understood
by continuity. These bounds give the signs
needed when a small neighborhood of the contact is removed in the
maximum-principle argument. They do not follow merely by
differentiating the displayed $o(1)$ and $O(1)$ value estimates.

We first establish the derivative signs in $0<\chi<\gamma/2$.
Reflection fixes $\rho(B,\gamma/2)=1/2$, while the vertical edge has
$\rho(0,\chi)=0$. Even reflection across the Neumann edge $\chi=0$
and the maximum principle therefore give $0<\rho<1/2$. The Hopf
lemma at the upper edge gives $\rho_\chi(B,\gamma/2)>0$.
Since $s$ has no $\chi$ dependence, $\rho_\chi$ obeys the same
equation as $\rho$. Its values are zero on $B=0$ away from the
contact and on $\chi=0$, positive on $\chi=\gamma/2$, and tend to
zero at infinity. The contact estimates control the remaining
excision boundary. The maximum principle then gives
$\rho_\chi>0$ throughout the lower half-strip.

To determine the sign of $\rho_B$, use $w=p_\chi=s\rho_B$.
This combination allows us to apply the maximum principle directly;
differentiating the density equation in $B$ would introduce
additional coefficient derivatives.
The stream relations imply
\begin{equation}
 \nabla\cdot(s^{-1}\nabla p)=0,\qquad
 \nabla\cdot(s^{-1}\nabla w)=0,
 \qquad \nabla=(\partial_B,\partial_\chi).
\end{equation}
The second equation follows by differentiating the first in $\chi$.
At $B=0$, the density attains its minimum $0$. The Hopf lemma
therefore gives $\rho_B(0,\chi)>0$ for $0<\chi<\gamma/2$, so
$w>0$ there. On the other boundaries,
\begin{equation}
 w(B,\gamma/2)=0,\qquad w_\chi(B,0)=0,\qquad
 w\longrightarrow0\quad(B\to\infty).
\end{equation}
The first identity follows because the center-line density is
constant in $B$; the second follows by differentiating
$\rho_\chi(B,0)=0$ in $B$. Even reflection across $\chi=0$,
together with the contact estimates and the maximum principle,
gives $w>0$, hence $\rho_B>0$. This strict inequality also holds
on $\chi=0$ after reflection.

We now follow a curve of fixed density $0<\rho_*<1/2$.
For each $0\leq\chi<\gamma/2$, the density increases strictly
from $0$ to $1/2$ as $B$ increases, fixing a unique $B(\chi)$
with $\rho(B(\chi),\chi)=\rho_*$. Along this curve, $B$ decreases
while $p$ increases: for $0<\chi<\gamma/2$,
\begin{equation}
 \frac{\dd B}{\dd\chi}=-\frac{\rho_\chi}{\rho_B}<0,\qquad
 \left.\frac{\dd p}{\dd\chi}\right|_\rho
 =s\frac{\rho_B^2+\rho_\chi^2}{\rho_B}>0.
\end{equation}
The curve starts at a unique point on $\chi=0$, where $p=0$.
As $\chi\to\gamma/2$, its decreasing width must tend to zero:
a positive limiting width would instead give $\rho=1/2$ by
continuity. It therefore ends at the contact, where
$p=-\log r_c+O(1)\to\infty$. Since $p$ is continuous and
strictly increasing along the curve, each $p>0$ occurs exactly
once at this fixed density.

Particle--hole reflection gives the same conclusion for
$1/2<\rho<1$. On the center line, where $\rho=1/2$, the Hopf
inequality and the stream relation give
$p_B=-s\rho_\chi<0$. There $p$ decreases from infinity at the
contact to zero at $B\to\infty$, so it also takes each positive
value exactly once. The full open strip therefore maps bijectively
to $0<\rho<1$, $p>0$, with positive Jacobian
\eqref{eq:jacobian}. This proves invertibility of the fluid-state
coordinates under the stated assumptions. It does not establish
global invertibility of the spacetime map or the physical
admissibility and dominance of the saddle.

\section{Full radial modes and bulk reconstruction}\label{app:radial-full}
The EFP rate and frozen interfaces require only the mode slopes at
$B=0$, whereas the liquid profile in Sec.~\ref{sec:bulk-reconstruct}
requires the full radial functions $T_k(B)$. The dressed-wave
construction of Appendix~\ref{app:dressed-waves}~\cite{alpay2009}
provides a growing solution $P_k$. Reduction of order then gives
the mode with $T_k(0)=1$ and $T_k(\infty)=0$.

Fix $0<\gamma<\pi$ and $k>0$. We use the real-interval dressing
inverse $\D_B=(1+\K_B)^{-1}$ with the regularity assumptions of
Appendix~\ref{app:counting-momentum}. As in Appendix~\ref{app:operator},
assume that $s=\pi/Z^2$ is smooth and satisfies
$0<s_{\min}\leq s(B)\leq s_{\max}<\infty$.
Continue the wave number in \eqref{eq:dressed-wave-ode} from
$\omega$ to $\ii k$, keeping $B$ and the rapidity interval real.
The dressing operator is independent of $\omega$, and its wave
sources are entire functions of $\omega$ on every finite interval;
no rapidity-contour deformation is involved. With
$\bar V_k(B)=[\D_B\sinh(k\,\cdot)](B)$, the continued solution is
\begin{equation}
 P_k(B)=2y_{\ii k}(B)=\frac{2Z(B)\bar V_k(B)}{k}.
\end{equation}
It therefore obeys
\begin{equation}
 (sP_k')'=k^2sP_k,\qquad P_k(0)=0,\qquad P_k'(0)=2,
\end{equation}
where primes denote derivatives in $B$.

An equivalent representation uses the dressed charge
$\mathscr Z(\lambda;B)=[\D_B1](\lambda)$:
\begin{equation}
 P_k(B)=\int_{-B}^B\mathscr Z(\lambda;B)
 \cosh(k\lambda)\,\dd\lambda.
\end{equation}
By self-adjointness of $\D_B$, this integral equals
$\int_{-B}^B[\D_B\cosh(k\,\cdot)](\lambda)\,\dd\lambda$.
Including both moving endpoints, the identities
\eqref{eq:dressed-endpoint-variations} give its total derivative as
$2ZC_{\ii k}$, where $C_{\ii k}=[\D_B\cosh(k\,\cdot)](B)$.
This is also the derivative of $2y_{\ii k}$, and both expressions
vanish at $B=0$.

The initial values and $(sP_k')'=k^2sP_k$ keep $P_k$ and $P_k'$
positive for $B>0$. We can therefore divide by $P_k$: for a second
solution $T_k$, the radial equation becomes
\begin{equation}
 \left[sP_k^2\left(\frac{T_k}{P_k}\right)'\right]'=0.
\end{equation}
Choosing the integral from $B$ to infinity selects the decaying
solution and gives
\begin{equation}\label{new:radial-full}
 \begin{aligned}
 T_k(B)&=2P_k(B)\int_B^\infty
 \frac{Z(\beta)^2}{P_k(\beta)^2}\,\dd\beta\\
 &=kZ(B)\bar V_k(B)\int_B^\infty
 \frac{\dd\beta}{\bar V_k(\beta)^2}.
 \end{aligned}
\end{equation}
Since $Z\to1$ and $P_k\sim2B$ at zero, the first integral behaves
as $1/(4B)$; the factor of two fixes $T_k(0)=1$. The second form
uses $kP_k=2Z\bar V_k$.

To verify convergence and decay, compare the first-order equations
for $P_k$ and $sP_k'$ using the bounds on $s$. For $t\geq0$,
\[
 P_k(B+t)\geq P_k(B)
 \cosh\!\left(k\sqrt{\frac{s_{\min}}{s_{\max}}}\,t\right).
\]
This growth makes the integral in \eqref{new:radial-full} converge
and bounds $T_k(B)$ by a constant times $1/P_k(B)$, so
$T_k(B)\to0$. Adding a nonzero multiple of $P_k$ would spoil that
decay; the normalized solution is therefore unique. As a check,
at the free-fermion point $\K=0$ one has $Z=1$,
$P_k=2\sinh(kB)/k$, and \eqref{new:radial-full} gives
$T_k=e^{-kB}$.

These modes enter the potential and density series
\eqref{eq:phi-series} and \eqref{eq:bulk-density-series}; the
constant density mode $1/2$ is separate from the $k>0$ construction.
Section~\ref{sec:bulk-reconstruct} then reconstructs the momentum,
current, and spacetime coordinates. For the numerical evaluation in
Appendix~\ref{app:figure-methods}, these modes are approximated by
solving the radial boundary-value equation directly,
with a finite-width approximation to the decay condition.

\section{Finite magnetization as a boundary integral equation}\label{app:finite-density}
We formulate the EFP problem for a ground state with positive
longitudinal magnetization, or particle density $0<\rho_0<1/2$, as an
integral equation for one unknown function on the strip boundary.
A positive magnetic field selects this density.
The field and background subtraction add only constant and linear
terms in $\rho$ to the local Hamiltonian, leaving its second
derivatives and the weight $s(B)$ unchanged. The Bethe-state
coordinates $\rho(B,\chi),p(B,\chi)$ also remain unchanged under
the same single-sea and continuation assumptions. The new input
is the boundary data for the normalized hodograph potential
$\phi=\Phi/R$.

\subsection{Boundary conditions}\label{app:finite-boundary-data}

Let $B_0$ be the background rapidity half-width, fixed by
\begin{equation}
 \rho(B_0,0)=\rho_0,\qquad p(B_0,0)=0.
\end{equation}
The monotonicity of the real-sea density discussed in
Appendix~\ref{app:global} makes $B_0$ unique. The background reached
at spacetime infinity now corresponds to the finite strip point
$(B_0,0)$. We assume an EFP geometry in which the lower edge
$\chi=0$ describes the symmetry axis $x=0$ for $B<B_0$ and the
observation slice $\tau=0$ for $B>B_0$. The upper edge
$\chi=\gamma$ describes the remaining liquid part of that slice,
adjoining the saturated region. As in Sec.~\ref{sec:boundary-data},
spatial symmetry fixes the potential, while time reflection fixes
its normal derivative. Thus
\begin{equation}
 \begin{gathered}
 \phi(B,0)=0\quad(0<B<B_0),\qquad
 \phi_\chi(B,0)=0\quad(B>B_0),\\
 \phi_\chi(B,\gamma)=0,\qquad
 \phi(0,\chi)=\Theta(\chi-\gamma/2).
 \end{gathered}
\end{equation}
The step is understood away from the singular contact, as before.
Appendix~\ref{app:finite-infinity} checks that the junction at
$(B_0,0)$ locally maps to spacetime infinity. The strip end
$B\to\infty$ still has $(\rho,p)\to(1/2,0)$. Both horizontal
potential conditions are now Neumann for $B>B_0$, allowing a
constant angular mode. We require boundedness at this end; its
constant potential limit is determined by the mixed boundary
problem.

\subsection{Boundary integral equation}\label{app:finite-bie}

The function $\rho(B,\chi)$ is already known from the Bethe-state
construction. It obeys the same equation as $\phi$ and has the same
step at $B=0$. Subtracting it removes this prescribed step and
isolates the unknown lower-edge data. Define
\begin{equation}
 \delta\phi=\phi-\rho,\qquad
 \mathcal L=\nabla\cdot(s\nabla),\qquad
 \nabla=(\partial_B,\partial_\chi).
\end{equation}
Their difference satisfies
\begin{equation}
 \begin{gathered}
 \mathcal L(\delta\phi)=0,\qquad \delta\phi(0,\chi)=0,\qquad
 (\delta\phi)_\chi(B,\gamma)=0,\\
 \delta\phi(B,0)=-\rho(B,0)\quad(0<B<B_0),\qquad
 (\delta\phi)_\chi(B,0)=0\quad(B>B_0).
 \end{gathered}
\end{equation}
Here $\rho_\chi=0$ on both horizontal edges. The common leading
contact behavior cancels; we select the regular difference there
and a bounded solution at $B\to\infty$.

The unknown function is the weighted inward derivative on the lower
edge,
\begin{equation}
 q_{\rm bd}(B)=s(B)(\delta\phi)_\chi(B,0)
             =s(B)\phi_\chi(B,0).
\end{equation}
It vanishes for $B>B_0$. The inward normal at $\chi=0$ points in
the positive $\chi$ direction. The subscript distinguishes this
flux from the wave-number scale $q=\pi/(2\gamma)$ in the main text.

For a source at $B'>0$ on that edge, define the boundary Green
kernel $\mathcal G(B,\chi;B')$ by
\begin{equation}
 \begin{gathered}
 \mathcal L\mathcal G=0\quad(B>0,\ 0<\chi<\gamma),\qquad
 \mathcal G(0,\chi;B')=0,\\
 \mathcal G_\chi(B,\gamma;B')=0,\qquad
 s(B)\mathcal G_\chi(B,0;B')=-\delta(B-B').
 \end{gathered}
\end{equation}
Here $\delta$ is the Dirac delta in $B$. We retain the uniform
positive bounds on $s$ of Appendix~\ref{app:radial-full} and select
the kernel bounded at infinity.

This kernel can be constructed from the radial functions of
Appendix~\ref{app:radial-full}. Their constant Wronskian is
$s(P_k'T_k-P_kT_k')=2\pi$, fixed by $s(0)=\pi$, $P_k'(0)=2$,
and $T_k(0)=1$. Let $B_<=\min(B,B')$, $B_>=\max(B,B')$, and
$k_n=n\pi/\gamma$ for $n\geq1$. Expansion in the Neumann cosine
modes gives
\begin{equation}\label{eq:finite-green-modes}
 \begin{aligned}
 \mathcal G(B,\chi;B')
 &=\frac1\gamma\int_0^{B_<}\frac{\dd\beta}{s(\beta)}\\
 &\quad+\frac1{\pi\gamma}\sum_{n=1}^\infty
 P_{k_n}(B_<)T_{k_n}(B_>)\cos(k_n\chi).
 \end{aligned}
\end{equation}
The source condition at $\chi=0$ is understood as a distributional
boundary limit of the summed kernel. The first term is the
constant angular mode. The other modes decay as $B\to\infty$, so
\begin{equation}
 \lim_{B\to\infty}\mathcal G(B,\chi;B')
 =\frac1\gamma\int_0^{B'}\frac{\dd\beta}{s(\beta)}.
\end{equation}
This nonzero constant tail must be retained in the finite-field
problem.

The difference field is represented by
\begin{equation}
 \delta\phi(B,\chi)=-\int_0^{B_0}
 \mathcal G(B,\chi;B')q_{\rm bd}(B')\,\dd B'.
\end{equation}
Taking its weighted inward derivative at $\chi=0$ returns
$q_{\rm bd}$, fixing the minus sign. Imposing the remaining
Dirichlet data $\delta\phi(B,0)=-\rho(B,0)$ gives the single integral
equation
\begin{equation}\label{new:finite-integral}
 \int_0^{B_0}\mathcal G(B,0;B')q_{\rm bd}(B')\,\dd B'
 =\rho(B,0),\qquad 0<B<B_0.
\end{equation}
Once this flux is found, the representation determines
$\phi=\rho+\delta\phi$ throughout the strip. The boundary kernel has a
locally integrable logarithmic singularity at $B=B'$. The integrals
also allow the integrable endpoint singularity of the flux described
next.

\subsection{The junction representing infinity}\label{app:finite-infinity}

The local behavior at $(B_0,0)$ explains both its identification
with spacetime infinity and the endpoint singularity of the
unknown flux. Set $z=(B-B_0)+\ii\chi$. The boundary condition
changes from Dirichlet on the left to Neumann on the right, and
admits a square-root mode with real amplitude $A_0$:
\begin{equation}
 \phi=A_0\operatorname{Re}\sqrt z+o(|z|^{1/2}),
 \qquad 0\leq\arg z\leq\pi.
\end{equation}
The square root vanishes in real part on $B<B_0$, while its normal
derivative vanishes on $B>B_0$, as the two boundary conditions
require. We assume $A_0>0$ and the corresponding differentiated
expansion. Then $\phi_B$ diverges on the $B>B_0$ side and
$\phi_\chi$ diverges on the $B<B_0$ side.
On $\chi=0$, the stream and inverse hodograph relations give
\[
 \frac{x}{R}=\frac{\phi_B}{\rho_B},\qquad
 \frac{\tau}{R}=-\frac{\phi_\chi}{s\rho_BH_{pp}(\rho,0)}.
\]
Here $H_{\rho p}(\rho,0)=0$ by momentum reflection. Since
$\rho_B(B_0,0)>0$ and $H_{pp}(\rho_0,0)>0$ is finite, the two
derivative divergences give respectively $x\to+\infty$ on
$\tau=0$ and $\tau\to-\infty$ on $x=0$. This verifies the local
interpretation of the junction as physical infinity under the
stated assumptions. The same expansion gives
\begin{equation}
 q_{\rm bd}(B)\sim
 \frac{s(B_0)A_0}{2\sqrt{B_0-B}}\qquad(B\to B_0^-),
\end{equation}
which is integrable.

As $\rho_0\to(1/2)^-$, $B_0\to\infty$: on every fixed lower-edge
interval the condition becomes $\phi=0$, recovering the half-filled
boundary data. This is a local boundary-condition limit; it does
not justify interchanging the limits $B_0\to\infty$ and
$B\to\infty$. Above half filling, spin reversal sends
$\rho\to1-\rho$ and transforms the empty-interval event into full
occupation, so the observable and boundary data must both be
transformed. Equation~\eqref{new:finite-integral} formulates the
finite-magnetization extension; solving it and evaluating the rate
and frozen boundaries remain to be done.

\section{Numerical evaluation and consistency checks}
\label{app:figure-methods}

This appendix explains how the density profiles in
Fig.~\ref{fig:spacetime_densities} are evaluated and how sensitive
the reconstruction is to numerical resolution. We compute the
dressed charge and radial modes, sum the density and potential
expansions, and map the strip into spacetime. The frozen boundaries
are evaluated separately by quadrature of their explicit formulas.
These calculations evaluate the analytic construction; they do not
provide an independent solution of the original nonlinear
hydrodynamic boundary-value problem.

\subsection{Dressing and radial modes}

We use the scaled coordinates $b=B/\gamma$ and $y=\chi/\gamma$,
which remain fixed in the isotropic limit. For $\gamma>0$, write
$Z_\gamma(b)=Z(\gamma b)$ and $S_\gamma(b)=\pi/Z_\gamma(b)^2$.
All fields and radial modes below are written in $(b,y)$, with
$\phi=\Phi/R$. Wave numbers are multiplied by $\gamma$ relative
to the main text. Explicitly, the radial modes are related by
\[
 T_k^{\mathrm{scaled}}(b)
 =T_{k/\gamma}^{\mathrm{main}}(\gamma b).
\]
Below we write $T_k$ for the scaled mode. The angular expansion
coefficients are unchanged.

At each width, Gauss--Legendre quadrature replaces the centered
dressed-charge equation by a linear system. The same equation then
gives the endpoint value $Z_\gamma(b)$. A cubic spline of
$\log S_\gamma$ supplies the coefficient in the radial equation.
For each scaled wave number $k>0$, we solve
\[
 (S_\gamma T_k')'=k^2S_\gamma T_k,\qquad
 T_k(0)=1,\qquad
 T_k'(b_{\mathrm{tail}})+kT_k(b_{\mathrm{tail}})=0
\]
by adaptive boundary-value collocation, initialized with $e^{-kb}$;
primes denote $b$ derivatives. The outer endpoint
$b_{\mathrm{tail}}$ replaces infinity, and the last condition
approximates the decaying branch. Collocation enforces both
boundary conditions simultaneously, avoiding the growth of
unnormalized amplitudes during backward integration.

Table~\ref{tab:num-settings} collects the settings. The coefficient
mesh is concentrated near $b=0$ and extends to $b_{\mathrm{tail}}$.
The mapped strip grid covers a smaller width range and is finer
near $b=0$ and $y=1/2$.
\begin{table}[!htbp]
 \centering
 \caption{Numerical settings for the density profiles in
 Fig.~\ref{fig:spacetime_densities} and the separate Jacobian probe.
 Control variations are specified in the text.}
 \label{tab:num-settings}
 \begin{tabular}{@{}p{0.54\linewidth}p{0.40\linewidth}@{}}
 \toprule
 Quantity & Setting \\
 \midrule
 \multicolumn{2}{@{}l}{\textit{Profile defaults (Fig.~\ref{fig:spacetime_densities})}} \\
 Density and potential modes $(N_\rho,N_\phi)$ & $(240,480)$ \\
 Mapped strip samples $(N_b,N_y)$ & $(460,1121)$ \\
 Dressing quadrature order $N_{\rm q}$ & $160$ \\
 Width samples for the coefficient $S_\gamma$ & $641$ \\
 Radial cutoff $b_{\mathrm{tail}}$ & $12$ \\
 Collocation residual tolerance & $10^{-7}$ \\
 Frozen-boundary momentum samples & $2401$ on $0\leq p\leq12$ \\
 \midrule
 \multicolumn{2}{@{}l}{\textit{Jacobian probe}} \\
 Dressing quadrature order & $320$ \\
 Width mesh & $28$ logarithmic samples,\newline
 $2\times10^{-4}\leq b\leq0.4$ \\
 Shift samples & $128$ \\
 \bottomrule
 \end{tabular}
\end{table}

\subsection{Mode sums and the contact singularity}

The angular dependence is expanded in cosine modes
$\cos(k_m y)$ for the density, with $k_m=(2m+1)\pi$, and sine
modes $\sin(\kappa_n y)$ for the potential, with
$\kappa_n=(2n+1)\pi/2$; here $m,n=0,1,2,\ldots$.
These are the scaled expansions \eqref{eq:bulk-density-series}
and \eqref{eq:phi-series}. To avoid oscillations from truncating
the boundary step, we subtract the leading large-$k$ term:
\begin{equation}
 \delta T_k(b)\equiv T_k(b)-Z_\gamma(b)e^{-kb}.
 \label{eq:num-mode-subtraction}
\end{equation}
The factor $Z_\gamma$ appears because $T_k/Z_\gamma$ obeys an
equation without a first-derivative term and has leading large-$k$
decay $e^{-kb}$.
The residual $\delta T_k$ vanishes at $b=0$ because
$T_k(0)=Z_\gamma(0)=1$.

Replacing $T_k(b)$ by $e^{-kb}$ in the full expansions defines
harmonic reference fields $\rho_{\mathrm h},\phi_{\mathrm h}$.
They solve $(\partial_b^2+\partial_y^2)f=0$ with the same step and
respective horizontal boundary conditions. Their sums are explicit:
with $w=\exp[-\pi(b-\mathrm{i}y)/2]$,
\begin{equation}
 \begin{aligned}
 \rho_{\mathrm h}(b,y)
 &=\frac12-\frac2\pi\operatorname{Re}\arctan(w^2),\\
 \phi_{\mathrm h}(b,y)
 &=\frac2\pi\operatorname{Im}\left[
 \operatorname{arctanh}(we^{\mathrm{i}\pi/4})
 +\operatorname{arctanh}(we^{-\mathrm{i}\pi/4})\right].
 \end{aligned}
 \label{eq:num-harmonic-sums}
\end{equation}
For $b>0$, $|w|<1$, so the convergent power series fix the branches
of the inverse functions. Define
$a_m=-2(-1)^m/[\pi(2m+1)]$ and
$b_n=4\cos[(2n+1)\pi/4]/[\pi(2n+1)]$, consistently with
\eqref{eq:bn}. The finite-mode approximation is
\begin{align}
 \rho&\simeq\frac12+Z_\gamma(b)(\rho_{\mathrm h}-\tfrac12)
 +\sum_{m=0}^{N_\rho-1}
 a_m\delta T_{k_m}(b)\cos(k_m y),\notag\\
 \phi&\simeq Z_\gamma(b)\phi_{\mathrm h}
 +\sum_{n=0}^{N_\phi-1}
 b_n\delta T_{\kappa_n}(b)\sin(\kappa_n y).
 \label{eq:num-subtracted-fields}
\end{align}
Only the correction sums are truncated, at the counts in
Table~\ref{tab:num-settings}; the harmonic terms retain all modes.
We differentiate these same expressions to construct the spacetime map.
At the contact $(b,y)=(0,1/2)$, the harmonic sums contain the
angular step and its singular gradients described in
Appendix~\ref{app:global}. Under the regularity and derivative
assumptions stated there, these give the leading contact behavior
of the weighted problem. Since $Z_\gamma(0)=1$ and
$\delta T_k(0)=0$, the finite-mode approximation preserves this
behavior while approximating the remaining correction.

\subsection{Spacetime reconstruction}

The strip solution implements the continuation of
Appendix~\ref{app:cont} through the boundary step and reflection
$\rho(b,1-y)=1-\rho(b,y)$, including at negative $\Delta$.
No numerical contour deformation is required.
For the continued root density $\varrho_-$ at the left sea edge,
\eqref{eq:density-endpoint-matching} gives
$\rho_B+\ii\rho_\chi=2Z\varrho_-$.
Differentiating in $\chi$ at fixed $B$ and using
$\varepsilon_0=-\pi J\sin\gamma\,a_1$
from \eqref{eq:bethe-energy} converts the dressed velocity
\eqref{eq:char-velocities} to
\begin{equation}
 \frac{c_-}{J}=\frac{\sin\gamma}{2\gamma}
 \frac{\rho_{by}+\mathrm{i}\rho_{yy}}
      {\rho_b+\mathrm{i}\rho_y}.
 \label{eq:num-continued-velocity}
\end{equation}
Here subscripts denote $b,y$ derivatives, and
$c_+=\overline{c_-}$ on the real Euclidean branch.

Equations~\eqref{eq:bulk-parametric} and \eqref{eq:bulk-profiles}
assign $x/R$, $J\tau/R$ and
$\rho$ to each strip sample. The density is displayed directly on
this mapped grid; spatial and time reflection give the other
quadrants. At the prescribed spacetime points used in the checks
below, a local root solve in the spline-interpolated map finds the
strip coordinates. We interpolate $\rho-\rho_{\mathrm h}$ and
restore the harmonic part analytically.

The current follows from the same density modes through
\eqref{eq:bulk-profiles}:
\[
 \frac{j}{J}=\frac{\sin\gamma}{2\gamma}\,\rho_y.
\]
It vanishes in both frozen regions. The checks below do not include
a separate convergence test of this derivative.

The envelopes \eqref{eq:frozen} and \eqref{eq:sat-frozen} locate
the frozen regions, filled with $\rho=0$ or $1$. Their integrals
are evaluated by adaptive tanh--sinh quadrature after an exponential
change of variable maps the domain to a compact interval. The exact
contact point is appended to the sampled curves. These boundary
locations do not depend on the bulk mode cutoff.

\subsection{Isotropic limit}

Panel (d) of Fig.~\ref{fig:spacetime_densities} uses the
rational-kernel limit directly. At fixed $z=\lambda/\gamma$,
$b=B/\gamma$, and $y=\chi/\gamma$, the bare data become
\begin{equation}\label{eq:rational-limit}
 \begin{aligned}
 \gamma a_1(\gamma z)&\longrightarrow
       \frac{1}{2\pi(z^2+1/4)},&
 \gamma\mathcal K(\gamma z)&\longrightarrow
       \frac{1}{\pi(z^2+1)},\\
 v_0(\gamma z)&\longrightarrow
       \frac{Jz}{z^2+1/4},&
 v_F&\longrightarrow\frac{\pi J}{2}.
 \end{aligned}
\end{equation}
We compute $Z_0(b)$ with the limiting kernel, set
$S_0(b)=\pi/Z_0(b)^2$, and use the same scaled modes and settings
as above. The velocity formula \eqref{eq:num-continued-velocity}
reduces to
\[
 \frac{c_-}{J}=\frac12
 \frac{\rho_{by}+\mathrm{i}\rho_{yy}}
      {\rho_b+\mathrm{i}\rho_y}.
\]
The scaled boundary parameterization becomes
$y_0(p)=\tfrac12\tanh(p/2)$ for the vacuum branch and
$y_1(p)=1-y_0(p)$ for the saturated branch.

\subsection{Convergence and limitations}

\begin{figure}[!htbp]
 \centering
 \captionsetup{width=.96\linewidth}
 \includegraphics[width=.88\linewidth]{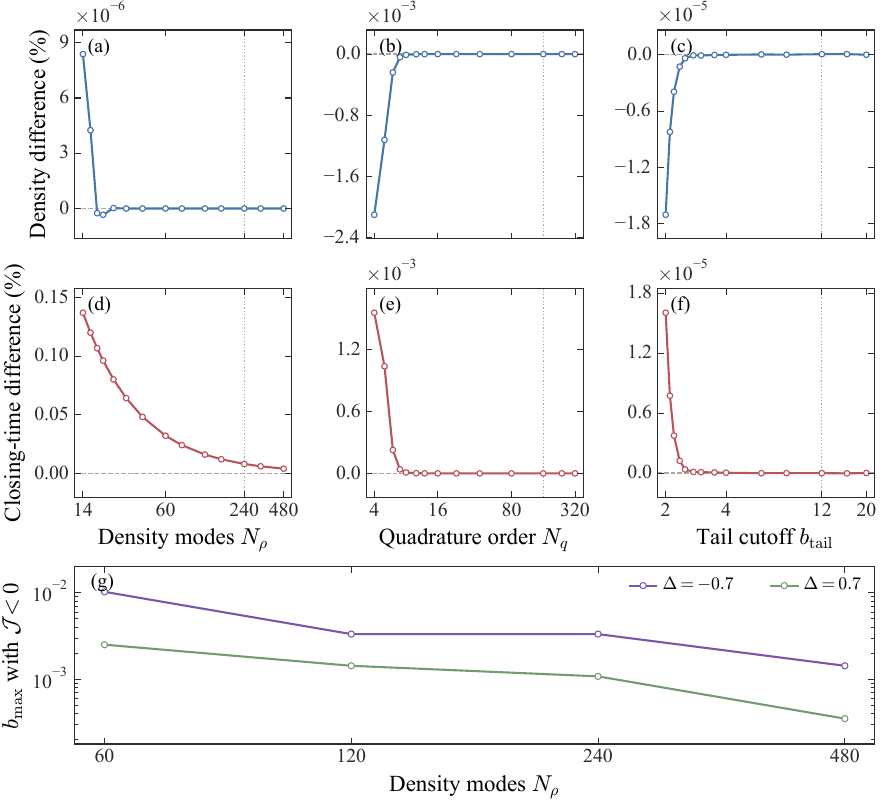}
 \caption{Convergence checks. At $\Delta=0.7$, panels (a)--(f) show
 signed percentage differences $100(Q-Q_{\rm ref})/Q_{\rm ref}$
 for the density at $(x/R,J\tau/R)=(0.6,-0.1)$ in (a)--(c) and
 closing time $t_c=J|\tau_c|/R$ in (d)--(f).
 Columns vary $N_\rho$, $N_{\rm q}$ and $b_{\mathrm{tail}}$;
 $N_\phi=2N_\rho$. Unvaried mode, map-grid, quadrature and cutoff
 settings use the profile defaults in Table~\ref{tab:num-settings}.
 References use each column's highest tested setting, except (d),
 which uses the interface formula. Dotted vertical and dashed
 horizontal lines mark defaults and zero, respectively.
 Panel (g) shows the largest sampled $b$ with $\mathcal J<0$,
 using direct differentiation at $\Delta=\pm0.7$, $N_{\rm q}=320$.}
 \label{fig:density-convergence}
\end{figure}

Figure~\ref{fig:density-convergence}(a)--(f) varies one numerical
control at a time at $\Delta=0.7$: the mode count, with
$N_\phi=2N_\rho$, the dressing quadrature order, and the scaled radial
cutoff. We distinguish checks of sampled densities, the closing
time, and the sign of the spacetime Jacobian.

\paragraph*{Sampled density.}
At $(x/R,J\tau/R)=(0.6,-0.1)$, the reference
$\rho_*\simeq0.2542905093$ is itself a finite-resolution value.
In the mode-count test, the density differs from the reference with
$N_\rho=480$ by less than $10^{-8}$ for the tested $N_\rho\geq20$.
Additional checks compare $N_{\rm q}=160$ with 320 and
$b_{\mathrm{tail}}=12$ with 20 at $\Delta=-0.7,0,0.7,1$, using
the rational kernel at $\Delta=1$. The mode counts are fixed,
and extending the tail preserves the interior coefficient mesh.
At the common liquid point $(x/R,J\tau/R)=(0.6,-0.7)$,
these changes alter the density by less than $3\times10^{-10}$.
All plotted liquid densities satisfy $0\leq\rho\leq1$ without clipping.

\paragraph*{Closing time.}
The closing-time magnitude $t_c=J|\tau_c|/R$ is obtained from the
leading terms of the map at $b=y=0$:
\begin{equation}
 t_c=\left.\frac{2\gamma}{\sin\gamma}
 \frac{\phi_{by}}{\rho_{byy}}\right|_{b=y=0}.
 \label{eq:num-closing-time}
\end{equation}
The prefactor tends to two at $\gamma=0$.
The derivatives are computed from \eqref{eq:num-subtracted-fields},
including the harmonic terms.
The third density derivative makes this a more sensitive
mode-cutoff test than the point density.
At $\Delta=0.7$, the separately evaluated interface formula gives
$t_c\simeq0.5197674014$.
The absolute discrepancy decreases from $4.2\times10^{-5}$ at
$N_\rho=240$ to $2.1\times10^{-5}$ at 480.
The quadrature and tail variations at the four anisotropies above
change $t_c$ by less than $9\times10^{-9}$.
Agreement between the bulk map and the interface formula checks
two evaluations of the same instanton. These sampled sensitivities
are not uniform error bounds for the full profile.

\paragraph*{Jacobian near the frozen boundaries.}
For an exact smooth solution with $H_{pp}>0$,
\eqref{eq:spacetime-jacobian} fixes the nonnegative sign of the
spacetime Jacobian.
For the Jacobian check we differentiate the finite mode expressions
directly. The residual produced by truncating the correction sums is
retained: imposing the exact strip equation on the truncated fields
would suppress part of the error being tested.
On the probe grid in Table~\ref{tab:num-settings}, we examine the
physical branch in
$0\leq x/R\leq1.8$, $-1.8\leq J\tau/R\leq0$.

The determinant
$\mathcal J=\det[\partial(x/R,J\tau/R)/\partial(b,y)]$
has the expected positive sign in the sampled interior
$0.02<\rho<0.98$ at all four plotted anisotropies, for
$N_\rho=60,120,240,480$.
Near the frozen edges, sign reversals remain at finite cutoff.
The largest sampled $b$ with $\mathcal J<0$ is nonincreasing with
$N_\rho$ in the tested refinement sequence.
From 60 to 480 density modes, this value decreases from
$2.5\times10^{-3}$ to $3.5\times10^{-4}$ at $\Delta=0.7$
and from $1.0\times10^{-2}$ to $1.4\times10^{-3}$ at
$\Delta=-0.7$ [panel (g)].
Interpolating the map introduces additional edge artifacts,
including at the free-fermion point. Those artifacts respond
nonmonotonically to refinement of the interpolation grid.
The contraction seen with direct differentiation suggests a
mode-truncation artifact. Such sign reversals cannot represent a
smooth exact solution on the branch $H_{pp}>0$. These finite-resolution
checks do not, however, establish global invertibility or exclude
degeneracy or failure of that branch near the frozen boundaries.

\clearpage
% Bibliography entries follow first citation, including the abstract.

\end{document}